\RequirePackage[T1]{fontenc}
\documentclass[10pt, conference]{IEEEtran}
\IEEEoverridecommandlockouts
\usepackage{amsmath,amssymb,amsfonts}
\usepackage{algorithmic}
\usepackage{graphicx}
\graphicspath{{figures/}}
\usepackage{textcomp}
\usepackage{xcolor}
\usepackage[sort]{cite}
\usepackage{xspace}
\usepackage{xparse}
\usepackage{csquotes}

\providecommand{\etAl}{ et~al.}
\makeatletter
\csdef{bib@short@9772383}{Kitchenham\etAl}
\csdef{bib@full@9772383}{Kitchenham, Barbara and Madeyski, Lech and Budgen, David}
\csdef{bib@year@9772383}{2023}
\csdef{bib@short@DBLP:conf/icse/QiuZYWMFDV23}{Qiu\etAl}
\csdef{bib@full@DBLP:conf/icse/QiuZYWMFDV23}{Huilian Sophie Qiu and Zihe H. Zhao and Tielin Katy Yu and Justin Wang and Alexander Ma and Hongbo Fang and Laura Dabbish and Bogdan Vasilescu}
\csdef{bib@year@DBLP:conf/icse/QiuZYWMFDV23}{2023}
\csdef{bib@short@DBLP:conf/icse/RahmanD13}{Rahman and Devanbu}
\csdef{bib@full@DBLP:conf/icse/RahmanD13}{Foyzur Rahman and Premkumar T. Devanbu}
\csdef{bib@year@DBLP:conf/icse/RahmanD13}{2013}
\csdef{bib@short@DBLP:conf/msr/DAmbrosLR10}{D'Ambros\etAl}
\csdef{bib@full@DBLP:conf/msr/DAmbrosLR10}{Marco D'Ambros and Michele Lanza and Romain Robbes}
\csdef{bib@year@DBLP:conf/msr/DAmbrosLR10}{2010}
\csdef{bib@short@keele2007guidelines}{Kitchenham and Charters}
\csdef{bib@full@keele2007guidelines}{Kitchenham, Barbara and Charters, Stuart}
\csdef{bib@year@keele2007guidelines}{2007}
\csdef{bib@short@ref:10.1145/3763087}{Sihler and Tichy}
\csdef{bib@full@ref:10.1145/3763087}{Sihler, Florian and Tichy, Matthias}
\csdef{bib@year@ref:10.1145/3763087}{2025}
\csdef{bib@short@ref:GiorgiCM022}{Giorgi\etAl}
\csdef{bib@full@ref:GiorgiCM022}{Federico M. Giorgi and Carmine Ceraolo and Daniele Mercatelli}
\csdef{bib@year@ref:GiorgiCM022}{2022}
\csdef{bib@short@ref:Vidoni021}{Vidoni}
\csdef{bib@full@ref:Vidoni021}{Melina Vidoni}
\csdef{bib@year@ref:Vidoni021}{2021}
\csdef{bib@short@ref:Vidoni022}{Vidoni}
\csdef{bib@full@ref:Vidoni022}{Vidoni, M.}
\csdef{bib@year@ref:Vidoni022}{2022}
\csdef{bib@short@ref:Wickham2019AdvancedR}{Wickham}
\csdef{bib@full@ref:Wickham2019AdvancedR}{Wickham, Hadley}
\csdef{bib@year@ref:Wickham2019AdvancedR}{2019}
\csdef{bib@short@ref:conf/csmr/ClaesMG14}{Claes\etAl}
\csdef{bib@full@ref:conf/csmr/ClaesMG14}{Ma{\"{e}}lick Claes and Tom Mens and Philippe Grosjean}
\csdef{bib@year@ref:conf/csmr/ClaesMG14}{2014}
\csdef{bib@short@ref:conf/csmr/GermanAH13}{Germ{\'{a}}n\etAl}
\csdef{bib@full@ref:conf/csmr/GermanAH13}{Daniel M. Germ{\'{a}}n and Bram Adams and Ahmed E. Hassan}
\csdef{bib@year@ref:conf/csmr/GermanAH13}{2013}
\csdef{bib@short@ref:conf/ecoop/MorandatHOV12}{Morandat\etAl}
\csdef{bib@full@ref:conf/ecoop/MorandatHOV12}{Flor{\'{e}}al Morandat and Brandon Hill and Leo Osvald and Jan Vitek}
\csdef{bib@year@ref:conf/ecoop/MorandatHOV12}{2012}
\csdef{bib@short@ref:conf/ecsa/AmorimMAC16}{Amorim\etAl}
\csdef{bib@full@ref:conf/ecsa/AmorimMAC16}{Simone da Silva Amorim and John D. McGregor and Eduardo Santana de Almeida and Christina von Flach G. Chavez}
\csdef{bib@year@ref:conf/ecsa/AmorimMAC16}{2016}
\csdef{bib@short@ref:conf/ecsa/DecanMC16}{Decan\etAl}
\csdef{bib@full@ref:conf/ecsa/DecanMC16}{Alexandre Decan and Tom Mens and Ma{\"{e}}lick Claes}
\csdef{bib@year@ref:conf/ecsa/DecanMC16}{2016}
\csdef{bib@short@ref:conf/ecsa/DecanMCG15}{Decan\etAl}
\csdef{bib@full@ref:conf/ecsa/DecanMCG15}{Alexandre Decan and Tom Mens and Ma{\"{e}}lick Claes and Philippe Grosjean}
\csdef{bib@year@ref:conf/ecsa/DecanMCG15}{2015}
\csdef{bib@short@ref:conf/ecsa/SerebrenikM15}{Serebrenik and Mens}
\csdef{bib@full@ref:conf/ecsa/SerebrenikM15}{Alexander Serebrenik and Tom Mens}
\csdef{bib@year@ref:conf/ecsa/SerebrenikM15}{2015}
\csdef{bib@short@ref:conf/esem/MalviyaThakurMZBB23}{Malviya{-}Thakur\etAl}
\csdef{bib@full@ref:conf/esem/MalviyaThakurMZBB23}{Addi Malviya{-}Thakur and Audris Mockus and Russell Zaretzki and Bogdan C. Bichescu and Randy V. Bradley}
\csdef{bib@year@ref:conf/esem/MalviyaThakurMZBB23}{2023}
\csdef{bib@short@ref:conf/icse/0001RNN14}{Dyer\etAl}
\csdef{bib@full@ref:conf/icse/0001RNN14}{Robert Dyer and Hridesh Rajan and Hoan Anh Nguyen and Tien N. Nguyen}
\csdef{bib@year@ref:conf/icse/0001RNN14}{2014}
\csdef{bib@short@ref:conf/icse/HejderupDG18}{Hejderup\etAl}
\csdef{bib@full@ref:conf/icse/HejderupDG18}{Joseph Hejderup and Arie van Deursen and Georgios Gousios}
\csdef{bib@year@ref:conf/icse/HejderupDG18}{2018}
\csdef{bib@short@ref:conf/icse/Vidoni21}{Vidoni}
\csdef{bib@full@ref:conf/icse/Vidoni21}{Melina Vidoni}
\csdef{bib@year@ref:conf/icse/Vidoni21}{2021}
\csdef{bib@short@ref:conf/icse/ZhongHWYYH25}{Zhong\etAl}
\csdef{bib@full@ref:conf/icse/ZhongHWYYH25}{Zhiqing Zhong and Shilin He and Haoxuan Wang and Boxi Yu and Haowen Yang and Pinjia He}
\csdef{bib@year@ref:conf/icse/ZhongHWYYH25}{2025}
\csdef{bib@short@ref:conf/icsm/ClaesMG14}{Claes\etAl}
\csdef{bib@full@ref:conf/icsm/ClaesMG14}{Ma{\"{e}}lick Claes and Tom Mens and Philippe Grosjean}
\csdef{bib@year@ref:conf/icsm/ClaesMG14}{2014}
\csdef{bib@short@ref:conf/iwpc/AvelinoPHV16}{Avelino\etAl}
\csdef{bib@full@ref:conf/iwpc/AvelinoPHV16}{Guilherme Avelino and Leonardo Passos and Andre Hora and Marco Tulio Valente}
\csdef{bib@year@ref:conf/iwpc/AvelinoPHV16}{2016}
\csdef{bib@short@ref:conf/iwpc/KumarIV22}{Kumar\etAl}
\csdef{bib@full@ref:conf/iwpc/KumarIV22}{Pranjay Kumar and Davin Ie and Melina Vidoni}
\csdef{bib@year@ref:conf/iwpc/KumarIV22}{2022}
\csdef{bib@short@ref:conf/iwpc/MarcilioBMCL019}{Marcilio\etAl}
\csdef{bib@full@ref:conf/iwpc/MarcilioBMCL019}{Diego Marcilio and Rodrigo Bonif{\'{a}}cio and Eduardo Monteiro and Edna Dias Canedo and Welder Pinheiro Luz and Gustavo Pinto}
\csdef{bib@year@ref:conf/iwpc/MarcilioBMCL019}{2019}
\csdef{bib@short@ref:conf/iwsc/ClaesMTG15}{Claes\etAl}
\csdef{bib@full@ref:conf/iwsc/ClaesMTG15}{Ma{\"{e}}lick Claes and Tom Mens and Narjisse Tabout and Philippe Grosjean}
\csdef{bib@year@ref:conf/iwsc/ClaesMTG15}{2015}
\csdef{bib@short@ref:conf/kbse/GuoXLHFL23}{Guo\etAl}
\csdef{bib@full@ref:conf/kbse/GuoXLHFL23}{Wenbo Guo and Zhengzi Xu and Chengwei Liu and Cheng Huang and Yong Fang and Yang Liu}
\csdef{bib@year@ref:conf/kbse/GuoXLHFL23}{2023}
\csdef{bib@short@ref:conf/kbse/LiWFZ23}{Li\etAl}
\csdef{bib@full@ref:conf/kbse/LiWFZ23}{Wenke Li and Feng Wu and Cai Fu and Fan Zhou}
\csdef{bib@year@ref:conf/kbse/LiWFZ23}{2023}
\csdef{bib@short@ref:conf/msr/0001PSTB19}{Dietrich\etAl}
\csdef{bib@full@ref:conf/msr/0001PSTB19}{Jens Dietrich and David J. Pearce and Jacob Stringer and Amjed Tahir and Kelly Blincoe}
\csdef{bib@year@ref:conf/msr/0001PSTB19}{2019}
\csdef{bib@short@ref:conf/msr/KikasGDP17}{Kikas\etAl}
\csdef{bib@full@ref:conf/msr/KikasGDP17}{Riivo Kikas and Georgios Gousios and Marlon Dumas and Dietmar Pfahl}
\csdef{bib@year@ref:conf/msr/KikasGDP17}{2017}
\csdef{bib@short@ref:conf/msr/PinckneyCGB23}{Pinckney\etAl}
\csdef{bib@full@ref:conf/msr/PinckneyCGB23}{Donald Pinckney and Federico Cassano and Arjun Guha and Jonathan Bell}
\csdef{bib@year@ref:conf/msr/PinckneyCGB23}{2023}
\csdef{bib@short@ref:conf/msr/SihlerPSTDD24}{Sihler\etAl}
\csdef{bib@full@ref:conf/msr/SihlerPSTDD24}{Florian Sihler and Lukas Pietzschmann and Raphael Straub and Matthias Tichy and Andor Diera and Abdelhalim Hafedh Dahou}
\csdef{bib@year@ref:conf/msr/SihlerPSTDD24}{2024}
\csdef{bib@short@ref:conf/msr/WitternSR16}{Wittern\etAl}
\csdef{bib@full@ref:conf/msr/WitternSR16}{Erik Wittern and Philippe Suter and Shriram Rajagopalan}
\csdef{bib@year@ref:conf/msr/WitternSR16}{2016}
\csdef{bib@short@ref:conf/pst/RuohonenHR21}{Ruohonen\etAl}
\csdef{bib@full@ref:conf/pst/RuohonenHR21}{Jukka Ruohonen and Kalle Hjerppe and Kalle Rindell}
\csdef{bib@year@ref:conf/pst/RuohonenHR21}{2021}
\csdef{bib@short@ref:conf/sbes/AmorimNMAC17}{Amorim\etAl}
\csdef{bib@full@ref:conf/sbes/AmorimNMAC17}{Simone da Silva Amorim and F{\'{e}}lix Simas De Souza Neto and John D. McGregor and Eduardo Santana de Almeida and Christina von Flach G. Chavez}
\csdef{bib@year@ref:conf/sbes/AmorimNMAC17}{2017}
\csdef{bib@short@ref:conf/sew/VoulgaropoulouSA12}{Voulgaropoulou\etAl}
\csdef{bib@full@ref:conf/sew/VoulgaropoulouSA12}{Sophia Voulgaropoulou and Georgios Spanos and Lefteris Angelis}
\csdef{bib@year@ref:conf/sew/VoulgaropoulouSA12}{2012}
\csdef{bib@short@ref:conf/sigsoft/BogartKHT16}{Bogart\etAl}
\csdef{bib@full@ref:conf/sigsoft/BogartKHT16}{Christopher Bogart and Christian K{\"{a}}stner and James D. Herbsleb and Ferdian Thung}
\csdef{bib@year@ref:conf/sigsoft/BogartKHT16}{2016}
\csdef{bib@short@ref:conf/sigsoft/ZhangSLZ22}{Zhang\etAl}
\csdef{bib@full@ref:conf/sigsoft/ZhangSLZ22}{Yuxia Zhang and Klaas{-}Jan Stol and Hui Liu and Minghui Zhou}
\csdef{bib@year@ref:conf/sigsoft/ZhangSLZ22}{2022}
\csdef{bib@short@ref:conf/splc/PlakidasSSIZ16}{Plakidas\etAl}
\csdef{bib@full@ref:conf/splc/PlakidasSSIZ16}{Konstantinos Plakidas and Srdjan Stevanetic and Daniel Schall and Tudor B. Ionescu and Uwe Zdun}
\csdef{bib@year@ref:conf/splc/PlakidasSSIZ16}{2016}
\csdef{bib@short@ref:conf/wcre/0001WD18}{Pinto\etAl}
\csdef{bib@full@ref:conf/wcre/0001WD18}{Gustavo Pinto and Igor Wiese and Luiz Felipe Dias}
\csdef{bib@year@ref:conf/wcre/0001WD18}{2018}
\csdef{bib@short@ref:conf/wcre/DecanMC17}{Decan\etAl}
\csdef{bib@full@ref:conf/wcre/DecanMC17}{Alexandre Decan and Tom Mens and Ma{\"{e}}lick Claes}
\csdef{bib@year@ref:conf/wcre/DecanMC17}{2017}
\csdef{bib@short@ref:conf/wcre/DecanMCG16}{Decan\etAl}
\csdef{bib@full@ref:conf/wcre/DecanMCG16}{Alexandre Decan and Tom Mens and Ma{\"{e}}lick Claes and Philippe Grosjean}
\csdef{bib@year@ref:conf/wcre/DecanMCG16}{2016}
\csdef{bib@short@ref:cran-policy}{Team}
\csdef{bib@full@ref:cran-policy}{{CRAN Team}}
\csdef{bib@year@ref:cran-policy}{2026}
\csdef{bib@short@ref:cran-stages}{Ruiz}
\csdef{bib@full@ref:cran-stages}{Edgar Ruiz}
\csdef{bib@year@ref:cran-stages}{2018}
\csdef{bib@short@ref:cran-team}{Team}
\csdef{bib@full@ref:cran-team}{{CRAN Team}}
\csdef{bib@year@ref:cran-team}{2026}
\csdef{bib@short@ref:jarl25}{Bacher}
\csdef{bib@full@ref:jarl25}{{\'{E}}tienne Bacher}
\csdef{bib@year@ref:jarl25}{2025}
\csdef{bib@short@ref:journals/ajs/Hornik12}{Hornik}
\csdef{bib@full@ref:journals/ajs/Hornik12}{Kurt Hornik}
\csdef{bib@year@ref:journals/ajs/Hornik12}{2012}
\csdef{bib@short@ref:journals/bioscience/DallasB25}{Dallas and Borregaard}
\csdef{bib@full@ref:journals/bioscience/DallasB25}{Tad A. Dallas and Michael Krabbe Borregaard}
\csdef{bib@year@ref:journals/bioscience/DallasB25}{2025}
\csdef{bib@short@ref:journals/corr/abs-2103-12793}{Trisovic\etAl}
\csdef{bib@full@ref:journals/corr/abs-2103-12793}{Ana Trisovic and Matthew K. Lau and Thomas F. J.{-}M. Pasquier and Merc{\`{e}} Crosas}
\csdef{bib@year@ref:journals/corr/abs-2103-12793}{2022}
\csdef{bib@short@ref:journals/cstat/TheusslLH11}{Theu{\ss}l\etAl}
\csdef{bib@full@ref:journals/cstat/TheusslLH11}{Stefan Theu{\ss}l and Uwe Ligges and Kurt Hornik}
\csdef{bib@year@ref:journals/cstat/TheusslLH11}{2011}
\csdef{bib@short@ref:journals/ese/AlfadelCS23}{Alfadel\etAl}
\csdef{bib@full@ref:journals/ese/AlfadelCS23}{Mahmoud Alfadel and Diego Elias Costa and Emad Shihab}
\csdef{bib@year@ref:journals/ese/AlfadelCS23}{2023}
\csdef{bib@short@ref:journals/ese/DecanMG19}{Decan\etAl}
\csdef{bib@full@ref:journals/ese/DecanMG19}{Alexandre Decan and Tom Mens and Philippe Grosjean}
\csdef{bib@year@ref:journals/ese/DecanMG19}{2018}
\csdef{bib@short@ref:journals/ese/JayasuriyaOHTDB25}{Jayasuriya\etAl}
\csdef{bib@full@ref:journals/ese/JayasuriyaOHTDB25}{Dhanushka Jayasuriya and Samuel Ou and Saakshi Hegde and Valerio Terragni and Jens Dietrich and Kelly Blincoe}
\csdef{bib@year@ref:journals/ese/JayasuriyaOHTDB25}{2025}
\csdef{bib@short@ref:journals/ese/OchoaDFV22}{Ochoa\etAl}
\csdef{bib@full@ref:journals/ese/OchoaDFV22}{Lina Ochoa and Thomas Degueule and Jean{-}R{\'{e}}my Falleri and Jurgen J. Vinju}
\csdef{bib@year@ref:journals/ese/OchoaDFV22}{2022}
\csdef{bib@short@ref:journals/ese/RunesonH09}{Runeson and H{\"o}st}
\csdef{bib@full@ref:journals/ese/RunesonH09}{Per Runeson and Martin H{\"o}st}
\csdef{bib@year@ref:journals/ese/RunesonH09}{2009}
\csdef{bib@short@ref:journals/ese/Soto-ValeroHMB21}{Soto{-}Valero\etAl}
\csdef{bib@full@ref:journals/ese/Soto-ValeroHMB21}{C{\'{e}}sar Soto{-}Valero and Nicolas Harrand and Martin Monperrus and Benoit Baudry}
\csdef{bib@year@ref:journals/ese/Soto-ValeroHMB21}{2021}
\csdef{bib@short@ref:journals/infsof/Jansen14}{Jansen}
\csdef{bib@full@ref:journals/infsof/Jansen14}{Slinger Jansen}
\csdef{bib@year@ref:journals/infsof/Jansen14}{2014}
\csdef{bib@short@ref:journals/jss/CantallopsAB20}{Cantallops\etAl}
\csdef{bib@full@ref:journals/jss/CantallopsAB20}{Mar{\c{c}}al Mora Cantallops and Salvador S{\'{a}}nchez{-}Alonso and Elena Garc{\'{\i}}a{-}Barriocanal}
\csdef{bib@year@ref:journals/jss/CantallopsAB20}{2020}
\csdef{bib@short@ref:journals/jss/KeshaniVP23}{Keshani\etAl}
\csdef{bib@full@ref:journals/jss/KeshaniVP23}{Mehdi Keshani and Simcha Vos and Sebastian Proksch}
\csdef{bib@year@ref:journals/jss/KeshaniVP23}{2023}
\csdef{bib@short@ref:journals/jss/Manikas16}{Manikas}
\csdef{bib@full@ref:journals/jss/Manikas16}{Konstantinos Manikas}
\csdef{bib@year@ref:journals/jss/Manikas16}{2016}
\csdef{bib@short@ref:journals/jss/ManikasH13}{Manikas and Hansen}
\csdef{bib@full@ref:journals/jss/ManikasH13}{Konstantinos Manikas and Klaus Marius Hansen}
\csdef{bib@year@ref:journals/jss/ManikasH13}{2013}
\csdef{bib@short@ref:journals/jss/PlakidasSZ17}{Plakidas\etAl}
\csdef{bib@full@ref:journals/jss/PlakidasSZ17}{Konstantinos Plakidas and Daniel Schall and Uwe Zdun}
\csdef{bib@year@ref:journals/jss/PlakidasSZ17}{2017}
\csdef{bib@short@ref:journals/jss/RaemaekersDV17}{Raemaekers\etAl}
\csdef{bib@full@ref:journals/jss/RaemaekersDV17}{Steven Raemaekers and Arie van Deursen and Joost Visser}
\csdef{bib@year@ref:journals/jss/RaemaekersDV17}{2017}
\csdef{bib@short@ref:journals/pacmpl/GoelDKKV21}{Goel\etAl}
\csdef{bib@full@ref:journals/pacmpl/GoelDKKV21}{Aviral Goel and Pierre Donat{-}Bouillud and Filip Krikava and Christoph M. Kirsch and Jan Vitek}
\csdef{bib@year@ref:journals/pacmpl/GoelDKKV21}{2021}
\csdef{bib@short@ref:journals/pacmse/FanZSL25}{Fan\etAl}
\csdef{bib@full@ref:journals/pacmse/FanZSL25}{Meng Fan and Yuxia Zhang and Klaas{-}Jan Stol and Hui Liu}
\csdef{bib@year@ref:journals/pacmse/FanZSL25}{2025}
\csdef{bib@short@ref:journals/pone/HuangL26}{Huang and Lou}
\csdef{bib@full@ref:journals/pone/HuangL26}{Huang, Tian-Yuan and Lou, Zhilan}
\csdef{bib@year@ref:journals/pone/HuangL26}{2026}
\csdef{bib@short@ref:journals/rjour/Fox09}{Fox}
\csdef{bib@full@ref:journals/rjour/Fox09}{John Fox}
\csdef{bib@year@ref:journals/rjour/Fox09}{2009}
\csdef{bib@short@ref:journals/rjour/Ooms13}{Ooms}
\csdef{bib@full@ref:journals/rjour/Ooms13}{Jeroen Ooms}
\csdef{bib@year@ref:journals/rjour/Ooms13}{2013}
\csdef{bib@short@ref:journals/rjour/YenCC22}{Yen\etAl}
\csdef{bib@full@ref:journals/rjour/YenCC22}{Chia{-}Yi Yen and Mia Huai{-}Wen Chang and Chung{-}hong Chan}
\csdef{bib@year@ref:journals/rjour/YenCC22}{2022}
\csdef{bib@short@ref:journals/smr/CantallopsSBA20}{Cantallops\etAl}
\csdef{bib@full@ref:journals/smr/CantallopsSBA20}{Mar{\c{c}}al Mora Cantallops and Miguel{-}{\'{A}}ngel Sicilia and Elena Garc{\'{\i}}a{-}Barriocanal and Salvador S{\'{a}}nchez{-}Alonso}
\csdef{bib@year@ref:journals/smr/CantallopsSBA20}{2020}
\csdef{bib@short@ref:journals/software/LanovazA19}{Lanovaz and Adams}
\csdef{bib@full@ref:journals/software/LanovazA19}{Marc J. Lanovaz and Bram Adams}
\csdef{bib@year@ref:journals/software/LanovazA19}{2019}
\csdef{bib@short@ref:journals/tosem/KongLBL25}{Kong\etAl}
\csdef{bib@full@ref:journals/tosem/KongLBL25}{Dezhen Kong and Jiakun Liu and Lingfeng Bao and David Lo}
\csdef{bib@year@ref:journals/tosem/KongLBL25}{2025}
\csdef{bib@short@ref:journals/tse/DecanM21}{Decan and Mens}
\csdef{bib@full@ref:journals/tse/DecanM21}{Alexandre Decan and Tom Mens}
\csdef{bib@year@ref:journals/tse/DecanM21}{2021}
\csdef{bib@short@ref:journals/tse/KitchenhamPPJHER02}{Kitchenham\etAl}
\csdef{bib@full@ref:journals/tse/KitchenhamPPJHER02}{Barbara A. Kitchenham and Shari Lawrence Pfleeger and Lesley Pickard and Peter W. Jones and David C. Hoaglin and Khaled El Emam and Jarrett Rosenberg}
\csdef{bib@year@ref:journals/tse/KitchenhamPPJHER02}{2002}
\csdef{bib@short@ref:magrittr22}{Bache\etAl}
\csdef{bib@full@ref:magrittr22}{Stefan Milton Bache and Hadley Wickham and Lionel Henry}
\csdef{bib@year@ref:magrittr22}{2022}
\csdef{bib@short@ref:r-contributors}{Foundation}
\csdef{bib@full@ref:r-contributors}{{R Foundation}}
\csdef{bib@year@ref:r-contributors}{2026}
\csdef{bib@short@ref:rep-package}{Sihler\etAl}
\csdef{bib@full@ref:rep-package}{Florian Sihler and Oliver Gerstl and Thomas Sch{\"o}ller and Julian Schubert and Ben Hermann and Matthias Tichy}
\csdef{bib@year@ref:rep-package}{2026}
\csdef{bib@short@ref:rexts}{Team}
\csdef{bib@full@ref:rexts}{{R Core Team}}
\csdef{bib@year@ref:rexts}{2025}
\makeatother

\makeatletter
\def\etAl{ \textsl{et~al.}}

\def\@citeauthor@short#1{\ifcsdef{bib@short@#1}{\csuse{bib@short@#1}\xspace}{\textsl{\color{red}Unknown:#1\xspace}}}
\def\@citeauthor@full#1{\ifcsdef{bib@full@#1}{\csuse{bib@full@#1}\xspace}{\textsl{\color{red}Unknown:#1\xspace}}}
\NewDocumentCommand{\citeauthor}{s m}{\IfBooleanTF{#1}{\@citeauthor@full{#2}}{\@citeauthor@short{#2}}}
\newcommand\citeyear[1]{\ifcsdef{bib@year@#1}{\csuse{bib@year@#1}}{\textsl{\color{red}Unknown:#1}}}

\usepackage[inline]{enumitem}
\newlist{inlist}{enumerate*}{1}
\setlist[inlist]{itemjoin={{, }},itemjoin*={{, and }},label=(\(\roman*\)),mode=boxed}
\newlist{rqs}{enumerate}{5}
\setlist[rqs]{leftmargin=*,label*={.\arabic*}}
\setlist[rqs,1]{label={RQ\arabic*}}

\usepackage{accsupp}\usepackage[detect-all]{siunitx}
\newcommand{\pvalAlpha}    {0.05}   \newcommand{\pvalAlphaOne} {0.01}   \newcommand{\pvalAlphaTwo} {0.001}  \ExplSyntaxOn
\NewDocumentCommand \getfieldpvalsig { m } {
  \fp_compare:nTF { \getfieldraw{#1} < \pvalAlphaTwo }
    { \BeginAccSupp{method=escape,ActualText={p**}}\text{\hyperref[def:pval-sig]{\ensuremath{p^{**}}}}\EndAccSupp{} }
    { \fp_compare:nTF { \getfieldraw{#1} < \pvalAlphaOne }
        { \BeginAccSupp{method=escape,ActualText={p*}}\text{\hyperref[def:pval-sig]{\ensuremath{p^{*}}}}\EndAccSupp{} }
        { \fp_compare:nTF { \getfieldraw{#1} < \pvalAlpha }
            { \BeginAccSupp{method=escape,ActualText={p}}\text{\hyperref[def:pval-sig]{\ensuremath{p}}}\EndAccSupp{} }
            { \mathrm{n.s.} }
        }
    }
}
\NewDocumentCommand \getfieldrsq { m } {
  \text{\hyperref[def:effectsize]{\ensuremath{R^2}}}
  {=}
  \getfieldnum[round-mode=places,round-precision=2,round-pad=false]{#1}
}
\ExplSyntaxOff
\usepackage[english]{datetime2}

\newcommand{\rfun}[3]{\href{https://rdrr.io/r/#1/#2.html}{\texttt{#3}}}
\newcommand{\npm}{\href{https://www.npmjs.com/}{npm}}
\newcommand{\pypi}{\href{https://pypi.org/}{PyPI}}

\newcommand{\jarl}{\href{https://github.com/etiennebacher/jarl}{\textit{jarl}}}
\newcommand{\tidyverse}{\href{https://www.tidyverse.org/}{\textit{tidyverse}}}
\newcommand{\positpbc}{\href{https://posit.co/}{Posit~PBC}}
\newcommand{\Rd}{\textit{Rd}}
\newcommand{\rpkg}[1]{\href{https://cran.r-project.org/package=#1}{\textit{#1}}}
\newcommand{\doublecolon}{{\ttfamily:\kern-.2em:}}
\newcommand{\triplecolon}{{\ttfamily:\kern-.2em:\kern-.2em:}}
\newcommand{\nullcoalesce}{{\ttfamily\%\kern-.65pt\raisebox{.85pt}{|}\kern-.22em\raisebox{.85pt}{|}\kern-.65pt\%}}
\newcommand{\ooSthree}{\href{https://adv-r.hadley.nz/s3.html}{\textit{S3}}}
\newcommand{\ooSfour}{\href{https://adv-r.hadley.nz/s4.html}{\textit{S4}}}
\newcommand{\ooRsix}{\href{https://adv-r.hadley.nz/r6.html}{\textit{R6}}}
\newcommand{\ooSseven}{\href{https://rconsortium.github.io/S7/}{\textit{S7}}}

\setlist[description]{font=\normalfont\space}

\usepackage{forest}
\usepackage{fontawesome}
\tikzset{
   Soft/.style={line join=round,line cap=round},
   All Soft/.style={every path/.append style={Soft}},
   Blob/.style={
      draw=black,
      circle,
      outer sep=2pt,
      minimum size=1.8em
   },
   Blobs/.style={
      every node/.append style={Blob}
   },
   Use/.style={Blob},
   RectRounding/.style={rounded corners=3pt},
   RawRect/.style={
      draw=black,
      rectangle,
      RectRounding,
      minimum size=1.8em,
      inner sep=5pt,
      fill=white,
   },
   Rect/.style={
      draw=black,
      rectangle,
      RectRounding,
      outer sep=2pt,
      minimum size=1.8em
   },
   Def/.style={Rect},
   Rects/.style={
      every node/.append style={Rect,minimum width=#1}
   },
   Rects/.default={1.5em},
   Link/.style={
      draw,
      Soft,
      rounded corners=2.5pt,
      -Kite
   },
   Links/.style={
      every path/.append style={Link}
   },
comm/.style={rectangle,draw=gray,text width=9mm,align=center,minimum height=5mm,font=\ttfamily,fill=white,fill opacity=1,drop shadow={fill=lightgray!50}},
   d/.style={comm,rounded corners=2pt}, u/.style={comm,rounded corners=2.5mm}, v/.style={comm,signal, signal to=east and west, gray, text=black, inner sep=-4pt, text width=5mm,fill=lightgray!22!white}, e/.style={comm,rounded corners=2.5mm,densely dotted,thick,fill=white}, F/.style={comm,draw=gray,rounded corners=2pt,fill=white,inner xsep=.5em},
   fc/.style={comm,double,rounded corners=2pt},
   w-back/.style={fill=white,inner sep=1pt},
   T/.style={font=\footnotesize\ttfamily,text=gray},
   code/.style={font=\ttfamily},
   dfidn/.style={
      circle,darkgray,fill opacity=.925,xshift=-1mm,yshift=.15mm,fill=white,draw,minimum size=1.8em,scale=.8,inner sep=-1pt
   },
   klabel/.style={font=\scriptsize\sffamily, inner sep=1pt,text=black,above,execute at begin node={\strut}},
   olabel/.style={midway,fill=white,fill opacity=.75,text opacity=1,rounded corners=2pt,inner sep=1pt,font=\tiny\sffamily},
   pos at/.style={above #1=-.5mm,yshift=-.4\baselineskip},
	Line-Of-Text/.style={
      fill=#1,
      draw=none,
      rounded corners=1.5pt,
      inner sep=1pt,
      minimum width=1cm,
      minimum height=6.5pt
   },
A/.style={Line-Of-Text=SoftTextGray!93!black},
   B/.style={},
   C/.style={Line-Of-Text=SoftGray!93!black},
	ActiveBlob/.style={
      Blob,
      draw=BaseGray, fill=BaseGray
   },
      graph-frame-style/.style={very thick,rounded corners=1.5pt,draw,black},
   graph-cd/.style={gray,font=\scriptsize,line cap=round}, 
   graph-cd-in/.style={graph-cd,{Kite[scale=.7]}-},
   graph-cd-out/.style={graph-cd,-{Kite[scale=.7]}}
}
\usepackage{tikz}
\usetikzlibrary{shadows,fit,arrows.meta,backgrounds}
\tikzset{
    Soft/.style={line join=round,line cap=round},
    RectRaw/.style={
        rounded corners=2pt,
        fill=white,
        draw=gray,
        text width=7cm,
        thick,
        align=left,
        execute at begin node=\vphantom{AI}, 
        execute at end node=\vphantom{AI},
        text width=,align=center
    },  
    DS/.style={
      RectRaw,
      drop shadow={shadow xshift=.33ex,shadow yshift=-.33ex,opacity=.25,fill=gray},
    },
    Rect/.append style={
        DS
    },
    Link/.style={
      draw,
      Soft,
      rounded corners=2.5pt,
      -Kite
   },
    DataRect/.style={
        Rect,
        fill=lightgray!20,
        rounded corners=10pt,
        minimum height=20pt
    }
}
\definecolor{BaseGray}{RGB}{66,66,66} 

\colorlet{SoftGray}{BaseGray!60}
\colorlet{BackGray}{BaseGray!2}
\colorlet{SoftTextGray}{BackGray!60!SoftGray}

\forestset{T/.style={for tree={font=\ttfamily,align=center,l sep=0pt,l sep-=5mm,child anchor=north}}}
\newsavebox\ArchitectureBox
\setbox\ArchitectureBox=\hbox{\tikz[baseline={([yshift=-2mm]current bounding box.center)},scale=1.35]{\draw[rounded corners=.5mm,fill=white,opacity=.8]
(0,0) -| ++(-6mm,8mm) -- ++(4mm,0) |- ++(2mm,-2mm) coordinate (@) -- cycle
([yshift=-1mm]@) -- ++(0,1mm) -- ++(-2mm,2mm) -- ++(-1mm,0);}}
\newsavebox\Parsing
\setbox\Parsing=\hbox{\scalebox{.5}{\begin{tikzpicture}
   \foreach[count=\i from 0] \Code in {
         {1/C,2/A,3/A},
         {.5/B,1/A,2/A,1/A,1/A},
         {.5/B,2/A,3/A},
         {1/A},
         {},
         {1/A,2/A,6/A},
         {1.5/A,1/A,2/A,.5/B,1/A},
      } {
         \def\XShift{5}
         \foreach \CW/\Style in \Code {
            \ifstrequal{\Style}{B}{\def\RandomSuffix{0}}{\def\RandomSuffix{(rand*0.4mm+0.75mm)}}
            \pgfmathsetmacro\w{3*\CW mm+\RandomSuffix}
            \path[\Style] ([yshift=-2.5mm-1cm,xshift=3.25mm+\XShift pt]0,-\i*0.28*10mm+1mm) rectangle ++(\w pt,-1.75mm);

            \pgfmathsetmacro{\XShift}{\XShift+\w pt+1mm}
            \xdef\XShift{\XShift}
         }
      }
\end{tikzpicture}}}

\newsavebox\FirstAst
\setbox\FirstAst=\hbox{\resizebox*!{1.25cm}{\begin{forest}
   for tree={Blob,edge={Soft,-}}
   [[[][,phantom]][[[][,phantom]][]]]
\end{forest}}}
\newsavebox\FirstAstDecorate
\setbox\FirstAstDecorate=\hbox{\resizebox*!{1.25cm}{\begin{forest}
   for tree={Blob,edge={Soft,-}}
   [[,shape=diamond[][,phantom]][[[,shape=trapezium][,phantom]][,shape=star]]]
\end{forest}}}
\newsavebox\DataFlow
\setbox\DataFlow=\hbox{\resizebox*!{1.25cm}{\color{lightgray!80!BaseGray}\begin{tikzpicture}[Link/.style={draw,line cap=round,gray,thick},comm/.append style={very thick}]
   \node[d] (0) at (0,0) {};
   \node[u,right=4mm] (1) at (0.east) {};
   \node[v,above=4mm] (2) at (0.north) {~~~~};
   \node[u,below=4mm] (3) at (0.south) {};
   \draw[Link,-Kite] (3) -- (0);
   \draw[Link,-Kite] (0) -- (1);
   \draw[Link,dotted] (1) to[bend right] (2);
\end{tikzpicture}}}
\newsavebox\ControlFlow
\setbox\ControlFlow=\hbox{\resizebox*!{1.25cm}{\color{lightgray!80!BaseGray}\begin{tikzpicture}[Link/.style={draw,line cap=round,gray,thick},comm/.append style={very thick}]
   \node[d] (0) at (0,0) {};
   \node[d,below left=4mm] (1) at (0.south) {};
   \node[d,below right=4mm] (2) at (0.south) {};
   \path (1.south) -- (2.south) coordinate[midway] (@);
   \node[u,below=4mm] (3) at (@.south) {};
   \draw[Link,-Kite] (0) -- (1);
   \draw[Link,-Kite] (0) -- (2);
   \draw[Link,-Kite] (1.south) -- (3);
   \draw[Link,-Kite] (2.south) -- (3);
\end{tikzpicture}}}
\newsavebox\Fuzzing
\setbox\Fuzzing=\hbox{\resizebox*!{1.25cm}{\color{lightgray!80!BaseGray}\begin{tikzpicture}[Link/.style={draw,line cap=round,gray,thick},comm/.append style={very thick}]
   \node[d] (0) at (0,0) {};
   \node[d,below left=4mm] (1) at (0.south) {};
   \node[d,below right=4mm] (2) at (0.south) {};
   \path (1.south) -- (2.south) coordinate[midway] (@);
   \node[u,below=4mm] (3) at (@.south) {};
   \draw[Link,-Kite] (0) -- (1);
   \draw[Link,-Kite] (0) -- (2);
   \draw[Link,-Kite] (1.south) -- (3);
   \draw[Link,-Kite] (2.south) -- (3);
\end{tikzpicture}}}
\setbox\Fuzzing=\hbox{\resizebox*!{1.25cm}{\color{lightgray!80!BaseGray}\begin{tikzpicture}[Link/.style={draw,line cap=round,gray,thick},comm/.append style={very thick}]
   \node[opacity=.5] at (-.15,-.1) {\usebox\Fuzzing};
   \node[opacity=.5] at (.15,.1) {\usebox\Fuzzing};
   \node at (0,0) {\usebox\Fuzzing};
\end{tikzpicture}}}
\newsavebox\Execute
\setbox\Execute=\hbox{\resizebox*!{1.25cm}{\color{lightgray!80!BaseGray}\begin{tikzpicture}[Link/.style={draw,line cap=round,gray,thick},m/.style={draw=black,very thick,fill=lightgray!50!white},comm/.append style={very thick}]
   \draw[lightgray,Circle-Circle] (0,0) to[out=0,in=180] ++(2mm,2mm) -- ++(3mm,0) to[out=0,in=180] ++(4mm,-2mm);
   \draw[lightgray,Circle-Circle] (0,0) to[out=0,in=180] ++(2mm,2mm) to[out=0,in=180] ++(4mm,-4mm) -- ++(3mm,0);
   \draw[lightgray,Circle-Circle] (0,0) to[out=0,in=180] ++(2mm,-8mm) to[out=0,in=180] ++(2mm,6mm) -- ++(5mm,1mm);
   \draw[lightgray,Circle-Circle] (0,-2mm) -- ++(9mm,-5mm);
   \draw[black,Circle-Circle] (0,-1mm) to[out=0,in=180] ++(2mm,1mm) -- ++(1mm,-3mm) -- ++(2mm,2mm) to[out=0,in=180] ++(4mm,-2mm);
\end{tikzpicture}}}
\newsavebox\UserStudy
\setbox\UserStudy=\hbox{\resizebox*!{1.25cm}{\color{lightgray!80!BaseGray}\begin{tikzpicture}[Link/.style={draw,line cap=round,gray,thick},m/.style={draw=black,very thick,fill=lightgray!50!white},comm/.append style={very thick}]
   \node at(0,0) {\strut~\faUsers~\strut};
\end{tikzpicture}}}

\newsavebox\CodeFile
\begin{lrbox}{\CodeFile}
\scalebox{1.45}{\begin{tikzpicture}
   \draw[rounded corners=1.5pt,fill=white] (0,0) |- ++(.6,-.8) [sharp corners] -- ++(0,.6) -- ++(-.2,.2) coordinate (@rl) [rounded corners=2pt] -- cycle (@rl) |- ++(.2,-.2);
   \draw[thick,line cap=round,lightgray] (.1,-.1) -- ++(.2,0)
(.1,-.15) -- ++(.1,0) ++(.05,0) -- ++(.1,0)
      (.125,-.2) -- ++(.15,0)++(.05,0)--++(.025,0)
      (.1,-.25) -- ++(.3,0)
      (.125,-.3) --++(.2,0)++(.05,0)--++(.05,0)
      (.125,-.35) --++(.15,0)++(.05,0)--++(.1,0)
      (.15,-.4)--++(.2,0)
      (.15,-.4)--++(.1,0)++(.05,0)--++(.05,0)
      (.125,-.45)--++(.05,0)
      (.1,-.5)--++(.066,0)++(.05,0)--++(.15,0)
      (.1,-.6)--++(.15,0)++(.05,0)--++(.15,0)
      (.1,-.65)--++(.2,0)
      (.1,-.7)--++(.1,0)++(.05,0)--++(.15,0)
   ;
\end{tikzpicture}}
\end{lrbox}
\newsavebox\SingleCodeFile
\setbox\SingleCodeFile=\hbox{\usebox\CodeFile}
\begin{lrbox}{\CodeFile}
\tikzset{o/.style={outer sep=0pt,inner sep=0pt},line cap=round,Rect/.style={draw,rectangle,rounded corners=3pt,inner sep=4pt,outer sep=1mm},draw=gray,every path/.append style={thick}}
\begin{tikzpicture}
   \node[o] (@) at (0,0) {\usebox\CodeFile};
   \pgfonlayer{background}
   \pgfinterruptboundingbox
   \scope[transparency group,opacity=.4]
   \node[o,rotate around={-28:(@.south east)},anchor=south east] at(@.south east) {\usebox\CodeFile};
   \node[o,rotate around={-12:(@.south east)},anchor=south east] at(@.south east) {\usebox\CodeFile};
   \endscope
   \endpgfinterruptboundingbox
   \endpgfonlayer
\end{tikzpicture}
\end{lrbox}

\newsavebox\MultiCodeFile
\begin{lrbox}{\MultiCodeFile}
\tikzset{o/.style={outer sep=0pt,inner sep=0pt},line cap=round,Rect/.style={draw,rectangle,rounded corners=3pt,inner sep=4pt,outer sep=1mm},draw=gray,every path/.append style={thick}}
\begin{tikzpicture}
   \node[o] (@) at (0,0) {\usebox\SingleCodeFile};
   \pgfonlayer{background}
   \pgfinterruptboundingbox
   \scope[transparency group,opacity=.4]
   \node[o,rotate around={28:(@.south west)},anchor=south east] at(@.south east) {\usebox\SingleCodeFile};
   \node[o,rotate around={12:(@.south west)},anchor=south east] at(@.south east) {\usebox\SingleCodeFile};
   \node[o,rotate around={-28:(@.south east)},anchor=south east] at(@.south east) {\usebox\SingleCodeFile};
   \node[o,rotate around={-12:(@.south east)},anchor=south east] at(@.south east) {\usebox\SingleCodeFile};
   \endscope
   \endpgfinterruptboundingbox
   \endpgfonlayer
\end{tikzpicture}
\end{lrbox}

\long\def\MakeSBwTikz#1#2{\expandafter\newsavebox\csname#1\endcsname\relax
   \begin{lrbox}{\csname#1\endcsname}
   \def\XShift{3.5mm}\def\YShift{0mm}\begin{tikzpicture}[every line/.append style={thick},All Soft, br/.style={fill=white,draw=black,drop shadow={fill=lightgray!50},minimum width=2.5cm,minimum height=1.5cm,signal,signal from=west,signal to=east,signal pointer angle=125,rounded corners=2pt},k/.style={below,font=\footnotesize,xshift=-.33mm,color=darkgray},m/.style={above,font=\scriptsize,xshift=-.33mm,color=gray},BaseGray,Link/.style={draw=SoftGray,line width=1.5pt,line cap=round,line join=round,-}]\relax
      \coordinate (@) at (0,0);
      #2;
   \end{tikzpicture}
   \end{lrbox}
}

\MakeSBwTikz{BoxDataflowCore}{\node[br,right=\XShift] (@) at (@.east) {};
   \coordinate (@dataflow) at (@.north east);
   \node (dataflow) at (@) {\usebox\DataFlow};
}
\MakeSBwTikz{BoxControlFlowCore}{\node[br,right=\XShift] (@) at (@.east) {};
   \coordinate (@controlflow) at (@.north east);
   \node (controlflow) at (@) {\,\usebox\ControlFlow};
}
\MakeSBwTikz{BoxFuzzing}{\node[br,right=\XShift] (@) at (@.east) {};
   \node (semvis) at (@) {\usebox\Fuzzing};
}
\MakeSBwTikz{BoxExecute}{\node[br,right=\XShift] (@) at (@.east) {};
   \node (execute) at (@) {\usebox\Execute};
}
\MakeSBwTikz{BoxUserStudy}{\node[br,right=\XShift] (@) at (@.east) {};
   \node (us) at (@) {\usebox\UserStudy};
}
\MakeSBwTikz{BoxDfaComplete}{\node[br,right=\XShift] (@) at (@.east) {};
   \node (r-conv) at (@) {\usebox\Parsing};
   \node[br,right=\XShift] (@) at (@.east) {};
   \node (first-ast) at (@) {\usebox\FirstAst};
   \node[br,right=\XShift] (@) at (@.east) {};
   \node (dataflow) at (@) {\usebox\DataFlow};
}
 \usepackage{nth}

\def\footurl#1#2#3{\footnote{\href{#1}{#2} (archived, \DTMdate{#3})}}

\usepackage{setspace}
\usepackage[hidelinks]{hyperref}
\usepackage{orcidlink}
\hypersetup{pdftitle={Mostly Stable: On the Health and Evolution of the 28 Year Old R Ecosystem},
   pdfauthor={Florian Sihler, Oliver Gerstl, Thomas Sch\"oller, Julian Schubert, Ben Hermann, Matthias Tichy},
   pdfkeywords={Ecosystem Analysis, R, Ecosystem Health}}
\usepackage[capitalise]{cleveref}
\usepackage{microtype}
\crefname{rqsi}{}{}
\Crefname{rqsi}{}{}

\colorlet{RBase}{cyan}
\colorlet{CranPkg}{purple}
\colorlet{CranMostDownloaded}{purple!50!yellow}

\usepackage{wrapfig}
\usepackage{caption,subcaption}

\usepackage[markup,noprint]{lib/dataprovenance/dataprovenance}
\makeatletter
\patchcmd\dataprov@imgwrap{[\height][2pt]}{[\dimexpr\height-2pt\relax][2pt]}{}{\errmessage{image patch failed}}
\makeatother
\begin{provenance}
  \Data[pkg-downloads.js:63]{files-in/count:failed-to-process}{94}
  \Data[uncalled-funcs.js:213]{files-out/count:function-calls}{224326004}
  \Data[tex.ts:inspectTex]{queries/count:package-meta}{10}
  \Data[tex.ts:inspectTex]{queries/count:version-meta}{22}
  \Data[tex.ts:inspectTex]{queries/count:function}{32}
  \Data[tex.ts:inspectTex]{queries/count:constant}{10}
  \Data[tex.ts:inspectTex]{queries/count:total}{74}
  \Data[tex.ts:inspectTex]{files-out/count:package-meta.json}{23765}
  \Data[tex.ts:inspectTex]{files-out/count:version-meta.json}{165496}
  \Data[tex.ts:inspectTex]{files-out/count:fn.json}{14222353}
  \Data[tex.ts:inspectTex]{files-out/count:const.json}{1974184}
  \Data[tex.ts:inspectTex]{files-out/size:total-bytes}{56100823400}
  \Data[timings.Rmd:macros]{timing/time:total-sum}{1095159154.00}
  \DataImage[downloads.Rmd:dist-total]{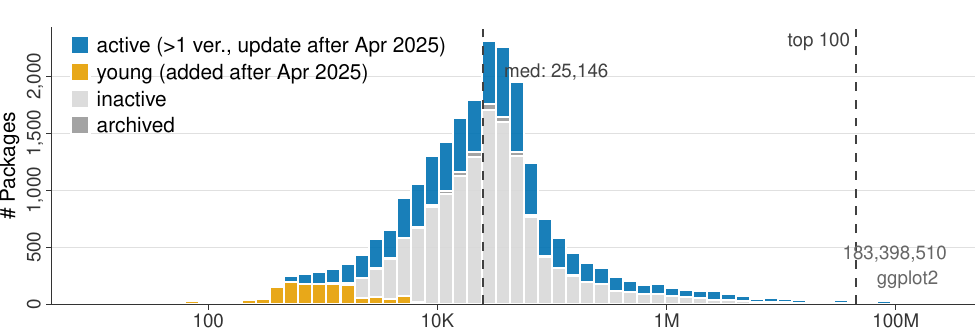}{downloads-distribution.pdf}
  \DataImage[downloads.Rmd:plot-new-vs-update]{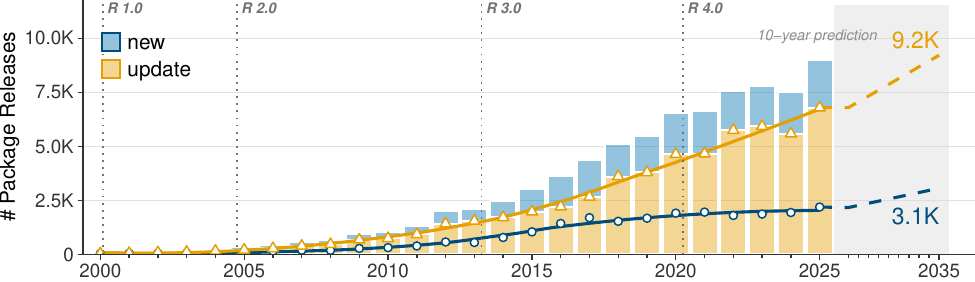}{new-vs-update.pdf}
  \Data[downloads.Rmd:macros]{downloads/n-active-pkgs}{8135}
  \Data[downloads.Rmd:macros]{downloads/n-inactive-pkgs}{13769}
  \Data[downloads.Rmd:macros]{downloads/n-total-pkgs}{23719}
  \Data[downloads.Rmd:macros]{downloads/median-dl}{25146}
  \Data[downloads.Rmd:macros]{downloads/max-dl-pkg}{ggplot2}
  \Data[downloads.Rmd:macros]{downloads/max-dl}{183398510}
  \Data[downloads.Rmd:macros]{downloads/pred-new-pkgs-year-2035}{3056}
  \Data[downloads.Rmd:macros]{downloads/pred-update-pkgs-year-2035}{9212}
  \Data[downloads.Rmd:macros]{downloads/final-new-pkgs-2025}{2188}
  \Data[downloads.Rmd:macros]{downloads/final-update-pkgs-2025}{6787}
  \Data[downloads.Rmd:macros]{downloads/est-total-pkgs-2035}{48932}
  \DataImage[semantic-changes.Rmd:fig5-paper]{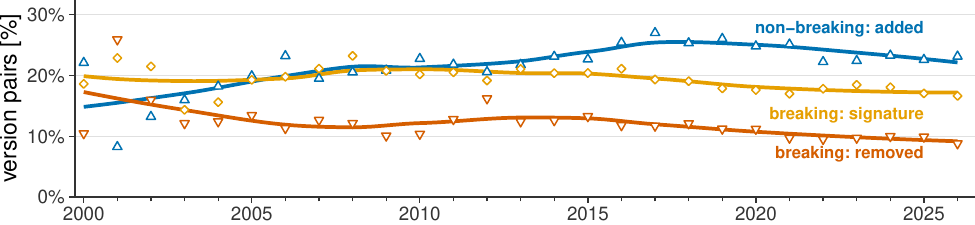}{semantic-summary.pdf}
  \Data[semantic-changes.Rmd:macros]{semantic/n-pairs-total}{138503}
  \Data[semantic-changes.Rmd:macros]{semantic/pct-pairs-breaking}{0.296}
  \Data[semantic-changes.Rmd:macros]{semantic/n-functions-removed}{88914}
  \Data[semantic-changes.Rmd:macros]{semantic/n-functions-added}{304833}
  \Data[semantic-changes.Rmd:macros]{semantic/n-functions-sig}{112122}
  \Data[semantic-changes.Rmd:macros]{semantic/pct-breaking-major}{0.548}
  \Data[semantic-changes.Rmd:macros]{semantic/pct-breaking-minor}{0.379}
  \Data[semantic-changes.Rmd:macros]{semantic/pct-breaking-patch}{0.234}
  \DataImage[versions.Rmd:semver-time]{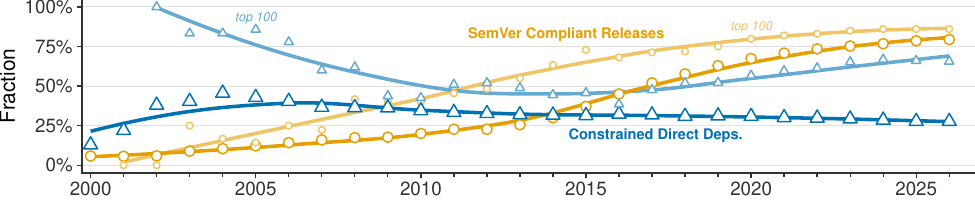}{semver-time.pdf}
  \Data[versions.Rmd:macros]{semver/n-packages}{23765}
  \Data[versions.Rmd:macros]{semver/median-releases-per-pkg}{4}
  \Data[versions.Rmd:macros]{semver/max-releases-per-pkg}{223}
  \Data[versions.Rmd:macros]{semver/pkgs-fully-strict-compliant}{15779}
  \Data[versions.Rmd:macros]{files-out/version:base-min}{0.90.0}
  \Data[versions.Rmd:macros]{files-out/version:base-max}{4.5.3}
  \Data[versions.Rmd:macros]{files-out/version:base-count}{124}
  \Data[sizes.Rmd:size-time-current-by-year]{sizes/time-median-ms}{276}
  \DataImage[sizes.Rmd:size-time-current-by-year]{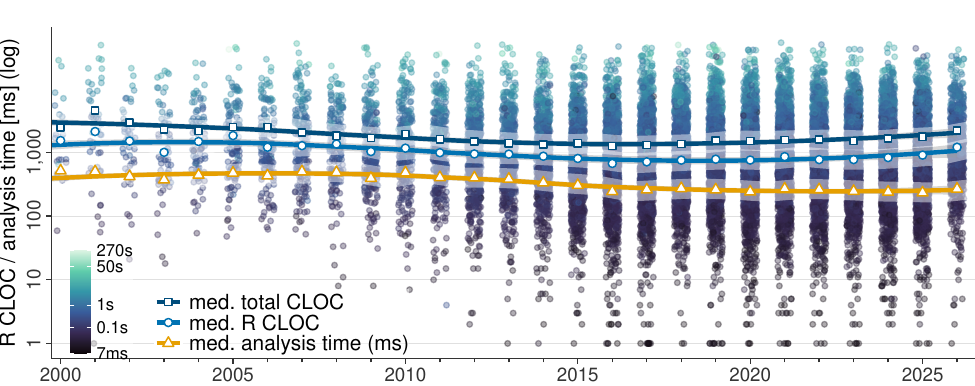}{size-time-current-by-year.pdf}
  \Data[sizes.Rmd:macros]{sizes-all/total-cloc-median}{2929}
  \Data[sizes.Rmd:macros]{sizes-all/r-cloc-median}{1485}
  \DataImage[changelogs.Rmd:changes-time]{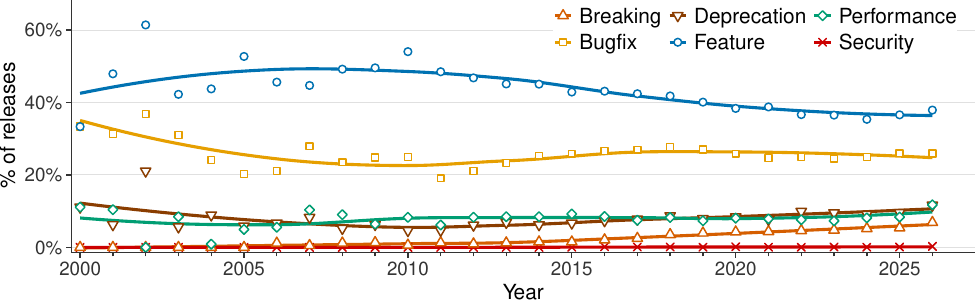}{changelog-trends.pdf}
  \Data[changelogs.Rmd:macros]{changelog/n-releases-with-notes}{115202}
  \Data[changelogs.Rmd:macros]{changelog/n-packages-with-notes}{12624}
  \Data[changelogs.Rmd:macros]{changelog/n-security}{97}
  \Data[changelogs.Rmd:macros]{changelog/pct-security}{0.001}
  \Data[changelogs.Rmd:macros]{changelog/n-pkgs-security}{87}
  \Data[changelogs.Rmd:macros]{changelog/n-security-pkgs-top100}{10}
  \Data[changelogs.Rmd:macros]{changelog/pct-top100-disclosed-break}{0.175}
  \Data[changelogs.Rmd:macros]{changelog/pct-breaking}{0.036}
  \Data[changelogs.Rmd:macros]{changelog/pct-deprecation}{0.077}
  \Data[dead-code.Rmd:macros]{dead/uncalled-current-mean}{11}
  \Data[dead-code.Rmd:macros]{dead/uncalled-current-median}{4}
  \Data[dead-code.Rmd:macros]{dead/trend:pct-uncalled-slope-yr}{-0.0007}
  \Data[dead-code.Rmd:macros]{dead/trend:pct-uncalled-r2}{0.434725165842688}
  \Data[dead-code.Rmd:macros]{dead/dormancy-pct-always-dead}{0.646}
  \Data[dead-code.Rmd:macros]{dead/dormancy-pct-resolved}{0.239}
  \Data[dead-code.Rmd:macros]{dead/dormancy-pct-removed}{0.115}
  \Data[sizes.Rmd:macros]{sizes-current/df-fdefs-mean}{75}
  \Data[sizes.Rmd:macros]{sizes-current/df-fdefs-median}{29}
  \Data[sizes.Rmd:macros]{sizes-current/df-calls-mean}{3340}
  \Data[sizes.Rmd:macros]{sizes-current/df-calls-median}{1284}
  \Data[sizes.Rmd:macros]{sizes-current/vignettes-count-mean}{4}
  \Data[sizes.Rmd:macros]{sizes-current/vignettes-count-median}{2}
  \Data[dependencies.Rmd:macros]{deps/guard-at-least-pct}{0.308}
  \Data[lang-features.Rmd:most-used-features-macros]{lang-features/ns-access-usage-pkgs-pct}{0.659}
  \Data[lang-features.Rmd:most-used-features-macros]{lang-features/paste0-usage-pkgs-pct}{0.544}
  \Data[lang-features.Rmd:most-used-features-macros]{lang-features/underscore-id-usage-pkgs-pct}{0.411}
  \Data[lang-features.Rmd:most-used-features-macros]{lang-features/backticks-usage-pkgs-pct}{0.251}
  \Data[lang-features.Rmd:most-used-features-macros]{lang-features/anyNA-usage-pkgs-pct}{0.075}
  \Data[lang-features.Rmd:most-used-features-macros]{lang-features/|>-usage-pkgs-pct}{0.077}
  \Data[lang-features.Rmd:most-used-features-macros]{lang-features/version-1.x-feature-usage-pkgs-pct}{0.964}
  \Data[lang-features.Rmd:most-used-features-macros]{lang-features/version-2.x-feature-usage-pkgs-pct}{0.835}
  \Data[lang-features.Rmd:most-used-features-macros]{lang-features/version-3.x-feature-usage-pkgs-pct}{0.285}
  \Data[lang-features.Rmd:most-used-features-macros]{lang-features/version-4.x-feature-usage-pkgs-pct}{0.118}
  \Data[lang-features.Rmd:unused-features-macros]{lang-features/unused-features-count}{144}
  \Data[lang-features.Rmd:unused-features-macros]{lang-features/version-4.x-unused-features-count}{20}
  \Data[lang-features.Rmd:most-stagnant-features-macros]{lang-features/ns-int-acc-usage-pkgs-pct}{0.008}
  \DataImage[lang-features.Rmd:features-over-time-figure]{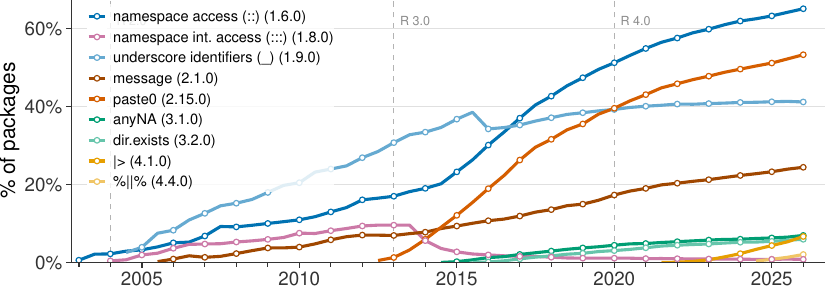}{lang-features-over-time.pdf}
  \DataImage[lang-features.Rmd:feature-migration-over-time-figure]{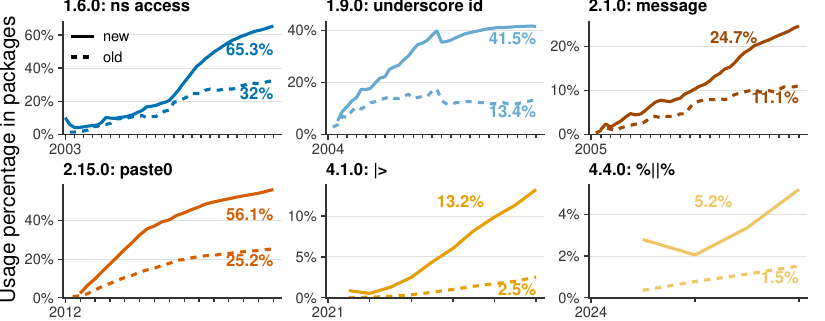}{lang-feature-migration-over-time.pdf}
  \DataImage[dependencies.Rmd:deps-time]{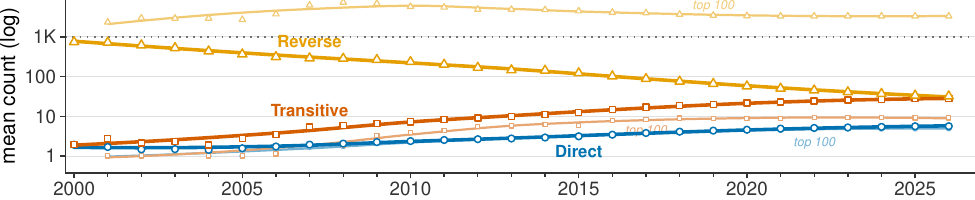}{dep-count-time.pdf}
  \Data[dependencies.Rmd:macros]{files-out/date:packages-earliest}{1998-01-27}
  \Data[dependencies.Rmd:macros]{files-out/date:packages-latest}{2026-04-04}
  \Data[analysis.qmd:write-macros]{slr/n-papers-screened-r1}{133}
  \Data[analysis.qmd:write-macros]{slr/n-papers-included-r1}{27}
  \Data[analysis.qmd:write-macros]{slr/n-papers-golden}{12}
  \Data[analysis.qmd:write-macros]{slr/n-papers-screened-r2}{1883}
  \Data[analysis.qmd:write-macros]{slr/n-papers-included-r2}{35}
  \Data[analysis.qmd:write-macros]{slr/n-papers-screened-r3}{1074}
  \Data[analysis.qmd:write-macros]{slr/n-papers-included-r3}{17}
  \Data[analysis.qmd:write-macros]{slr/n-papers-cumulative}{91}
  \Data[analysis.qmd:write-macros]{slr/n-papers-total}{76}
  \Data[analysis.qmd:write-macros]{slr/year-min}{2009}
  \Data[analysis.qmd:write-macros]{slr/year-max}{2026}
  \Data[analysis.qmd:write-macros]{slr/type-count-meta}{48}
  \Data[analysis.qmd:write-macros]{slr/type-count-meta-social}{45}
  \Data[semantic-changes.Rmd:macros]{semantic/pct-pairs-breaking-top1pct}{0.268}
  \Data[sizes.Rmd:size-time-current-by-year]{sizes/time-top1pct-median-ms}{426}
  \Data[sizes.Rmd:macros]{sizes-top1pct/total-cloc-median}{6946}
  \Data[dead-code.Rmd:macros]{dead/pct-uncalled-current-median}{0.1094}
  \DataImage[semantic-changes.Rmd:fig5-paper]{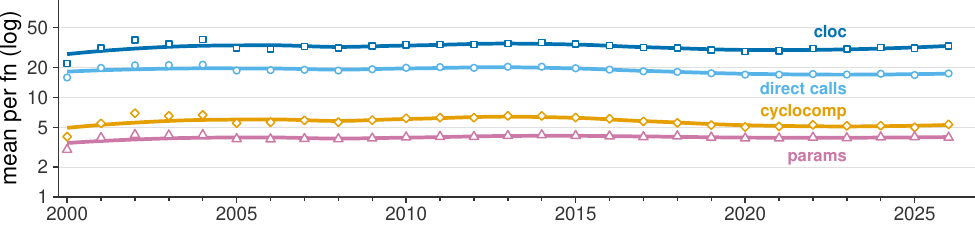}{semantic-complexity.pdf}
  \Data[semantic-changes.Rmd:fig5-paper]{semantic/fn-mean-ncalls-latest}{16.8}
  \Data[semantic-changes.Rmd:fig5-paper]{semantic/fn-mean-npar-latest}{4.0}
  \Data[authors.Rmd:packages-per-maintainer]{authors/pct-single-maintainer}{0.6843}
  \Data[authors.Rmd:packages-per-maintainer]{authors/pct-pkgs-top10-maintainers}{0.0202}
  \Data[authors.Rmd:packages-per-maintainer]{authors/pct-pkgs-top50-maintainers}{0.0590}
  \Data[authors.Rmd:truck-factor]{authors/truck-factor-50pct}{14}
  \Data[authors.Rmd:truck-factor]{authors/truck-factor-25pct}{5}
  \Data[authors.Rmd:macros]{authors/pct-ever-changed-maintainer}{0.2351}
  \DataImage[authors.Rmd:fig-paper]{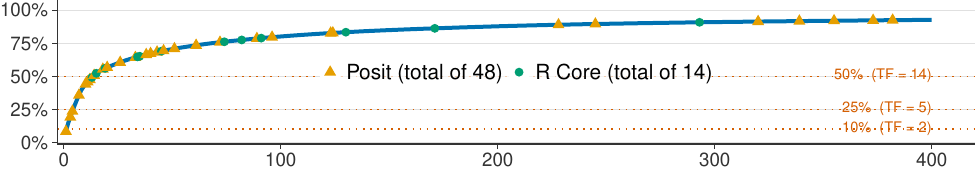}{authors-overview.pdf}
  \Data[authors.Rmd:macros]{authors/n-unique-maintainers}{12648}
  \Data[authors.Rmd:macros]{authors/n-packages-snapshot}{23765}
  \Data[authors.Rmd:macros]{authors/pct-orcid-latest}{0.3732}
  \Data[authors.Rmd:macros]{authors/median-n-authors}{2.0}
  \Data[authors.Rmd:company-domains]{authors/n-pkgs-top-org-1}{217}
  \Data[authors.Rmd:company-domains]{authors/n-pkgs-top-org-2}{186}
  \Data[sizes.Rmd:process-metrics]{process/churn-abs-median}{22}
  \Data[sizes.Rmd:process-metrics]{process/churn-abs-p95}{901}
  \Data[sizes.Rmd:process-metrics]{process/release-interval-median}{105}
  \Data[sizes.Rmd:process-metrics]{process/release-count-median}{4.0}
  \Data[dead-code.Rmd:macros]{dead/trend:pct-uncalled-pval}{1.101387766264582e-03}
  \Data[semantic-changes.Rmd:fig5-paper]{semantic/fn-cx-median}{5.7}
  \Data[semantic-changes.Rmd:fig5-paper]{semantic/fn-cloc-median}{32}
  \Data[authors.Rmd:long-active-maintainers]{authors/n-long-active-maintainers}{901}
  \Data[authors.Rmd:long-active-maintainers]{authors/pct-long-active-maintainers}{0.1405}
  \Data[authors.Rmd:long-active-maintainers]{authors/median-active-years}{3.0}
  \Data[versions.Rmd:macros]{semver/trend-strict-pval}{2.330964089735675e-14}
  \Data[versions.Rmd:macros]{semver/trend-constr-pval}{7.598751534524189e-09}
  \Data[authors.Rmd:org-risk]{authors/pct-dl-posit}{0.3419}
  \Data[sizes.Rmd:doc-coverage]{doc/pct-fully-documented}{0.602}
  \Data[tests.Rmd:deprecated-calls]{deprecated/pct-pkgs-with-dep}{0.163}
  \Data[tests.Rmd:lint-rules]{lint/correctness-violations}{619855}
  \Data[tests.Rmd:macros]{tests/pct-pkg-with-tests}{0.4358}
  \Data[tests.Rmd:macros]{tests/median-export-coverage}{0.5000}
  \Data[tests.Rmd:lint-rules]{lint/pct-pkg-with-violations}{0.8849}
  \Data[tests.Rmd:lint-rules]{lint/total-violations}{1243633}
  \Data[tests.Rmd:macros]{tests/n-all-pkgs}{23765}
  \Data[tests.Rmd:macros]{tests/n-neither}{9470}
  \Data[tests.Rmd:macros]{tests/pct-vignette-only}{0.1657}
  \Data[tests.Rmd:macros]{tests/pct-break-no-test}{0.5284}
  \DataImage[tests.Rmd:paper-tests-figure]{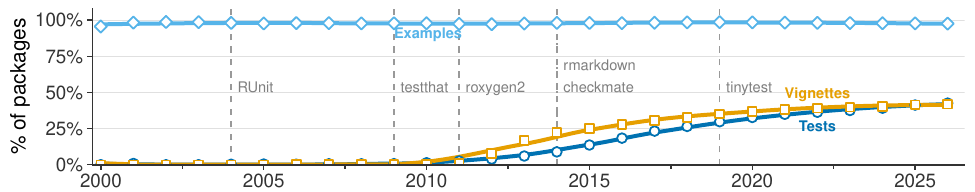}{tests-overview.pdf}
  \Data[versions.Rmd:macros]{semver/trend-strict-r2}{0.956999604220898}
  \Data[versions.Rmd:macros]{semver/trend-constr-r2}{0.847797445971609}
  \DataImage[fcalls.Rmd:paper-security-figure]{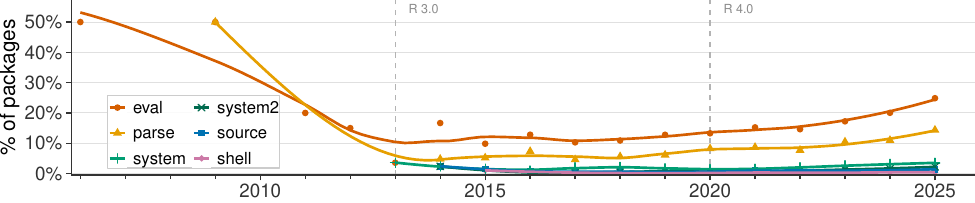}{security-sensitive-calls.pdf}
  \Data[fcalls.Rmd:latest]{security/n-pkgs-eval}{4842}
  \Data[fcalls.Rmd:latest]{security/n-pkgs-any}{5716}
  \Data[fcalls.Rmd:latest]{security/pct-pkgs-any}{0.2439}
  \Data[authors.Rmd:company-domains]{authors/top-org-name-1}{Posit~PBC}
  \Data[authors.Rmd:company-domains]{authors/top-org-name-2}{the R Project}
  \Data[function-attributes.Rmd:oop-system-macros]{function-attributes/s3-oop-usage-pkgs-pct}{0.5737}
  \Data[function-attributes.Rmd:oop-system-macros]{function-attributes/s4-oop-usage-pkgs-pct}{0.1958}
  \Data[function-attributes.Rmd:function-attributes-macros]{function-attributes/non-standard-eval-functions-pkgs-pct}{0.364}
  \Data[fcalls.Rmd:call-depth]{graph/depth-max-median}{2}
  \Data[fcalls.Rmd:call-depth]{graph/depth-max-p95}{6}
  \Data[fcalls.Rmd:cohesion-coupling-hub]{graph/cohesion-connected-median}{0.7407}
  \Data[fcalls.Rmd:cohesion-coupling-hub]{graph/coupling-cross-share-median}{0.6745}
  \Data[changelogs.Rmd:macros]{changelog/pct-eco-disclosed-break}{0.038}
  \Data[tests.Rmd:deprecated-calls]{deprecated/pct-fns-with-dep}{0.0558}
  \Data[semantic-changes.Rmd:breaking-cx-stats]{semantic/cx-breaking-mean}{8.5}
  \Data[semantic-changes.Rmd:breaking-cx-stats]{semantic/cx-stable-mean}{4.8}
  \Data[tests.Rmd:lint-trend]{lint/trend-dir}{falling}
  \Data[fcalls.Rmd:paper-security-figure]{security/pct-pkgs-any-top100}{0.5700}
  \Data[tests.Rmd:macros]{tests/pct-top100-with-tests}{0.8800}
  \Data[tests.Rmd:macros]{tests/pct-top100-with-vignettes}{0.5700}
  \Data[tests.Rmd:macros]{tests/pct-with-examples}{0.9777}
  \Data[tests.Rmd:time-adoption]{tests/sparse-data-before}{2015}
  \Data[downloads.Rmd:macros]{downloads/n-distinct-task-views}{49}
  \Data[downloads.Rmd:macros]{downloads/pct-pkgs-in-task-views}{0.2093}
  \Data[downloads.Rmd:macros]{downloads/pct-pkgs-with-repo}{0.5122}
  \Data[tests.Rmd:lint-rules]{lint/pct-top100-with-violations}{1.0000}
  \Data[ai-disclosure.Rmd:macros]{ai/n-pkgs-disclosing}{135}
  \Data[ai-disclosure.Rmd:macros]{ai/pct-pkgs-disclosing}{0.0057}
  \Data[analysis.qmd:write-macros]{slr/papers-2009}{1}
  \Data[analysis.qmd:write-macros]{slr/papers-2010}{1}
  \Data[analysis.qmd:write-macros]{slr/papers-2011}{1}
  \Data[analysis.qmd:write-macros]{slr/papers-2012}{3}
  \Data[analysis.qmd:write-macros]{slr/papers-2013}{1}
  \Data[analysis.qmd:write-macros]{slr/papers-2014}{2}
  \Data[analysis.qmd:write-macros]{slr/papers-2015}{4}
  \Data[analysis.qmd:write-macros]{slr/papers-2016}{6}
  \Data[analysis.qmd:write-macros]{slr/papers-2017}{4}
  \Data[analysis.qmd:write-macros]{slr/papers-2018}{6}
  \Data[analysis.qmd:write-macros]{slr/papers-2019}{6}
  \Data[analysis.qmd:write-macros]{slr/papers-2020}{4}
  \Data[analysis.qmd:write-macros]{slr/papers-2021}{8}
  \Data[analysis.qmd:write-macros]{slr/papers-2022}{12}
  \Data[analysis.qmd:write-macros]{slr/papers-2023}{7}
  \Data[analysis.qmd:write-macros]{slr/papers-2024}{4}
  \Data[analysis.qmd:write-macros]{slr/papers-2025}{4}
  \Data[analysis.qmd:write-macros]{slr/papers-2026}{2}
  \Data[analysis.qmd:write-macros]{slr/year-peak}{2022}
  \Data[analysis.qmd:write-macros]{slr/year-peak-count}{12}
  \Data[dependencies.Rmd:macros]{history/year-span}{28}
  \Data[ecosystem-trends.Rmd:growth]{growth/lin-r2-since-2016}{0.998}
  \Data[ecosystem-trends.Rmd:growth]{growth/exp-r2-since-2016}{0.980}
  \Data[ecosystem-trends.Rmd:stale]{stale/pct-2y}{0.433}
  \Data[ecosystem-trends.Rmd:pkg-growth]{pkgsize/growth-median-5y}{1.72}
  \Data[ecosystem-trends.Rmd:pkg-growth]{pkgsize/growth-median-top100}{4.87}
  \Data[authors.Rmd:elephant-factor]{authors/elephant-factor-50pct}{5}
  \Data[authors.Rmd:elephant-factor]{authors/elephant-factor-n-personal}{2}
\end{provenance}

\colorlet{SparkAccent}{purple!55!blue!65!black}\newcommand\PubSpark{\begingroup\raisebox{0pt}[.75\height][0pt]{\tikz[baseline=0pt,x=.8mm,y=.2mm,inner sep=0pt]{\edef\SparkFrom{\getfieldraw{slr/year-min}}\edef\SparkTo{\getfieldraw{slr/year-max}}\edef\SparkPeak{\getfieldraw{slr/year-peak}}\edef\SparkPeakN{\getfieldraw{slr/year-peak-count}}\foreach \y [count=\i from 0] in {\SparkFrom,...,\SparkTo}{\edef\v{\getfieldraw{slr/papers-\y}}\ifnum\y=\SparkPeak\relax\def\SparkC{SparkAccent}\else\def\SparkC{SparkAccent!40}\fi
    \fill[\SparkC,rounded corners=.15pt] (\i,0) rectangle ++(.7,\v);}\pgfmathtruncatemacro\SparkN{\SparkTo-\SparkFrom}\pgfmathsetmacro\SparkPx{\SparkPeak-\SparkFrom+.35}\draw[black!35,line width=.25pt] (-.3,0) -- (\SparkN+1,0);\node[anchor=base east,font=\fontsize{5pt}{5pt}\selectfont] at (-.6,0) {\getfield{slr/year-min}};\node[anchor=base west,font=\fontsize{5pt}{5pt}\selectfont] at (\SparkN+1.3,0) {\getfield{slr/year-max}};\node[anchor=south,text=SparkAccent,font=\sffamily\bfseries\fontsize{4pt}{4pt}\selectfont] at (\SparkPx,\SparkPeakN+1) {\getfield{slr/year-peak-count}};}}\endgroup}

\newcommand*\ExclI  {\DataProvTooltip{E1}{Exclusion criterion E1: not peer-reviewed}}
\newcommand*\ExclII {\DataProvTooltip{E2}{Exclusion criterion E2: not in English}}
\newcommand*\ExclIII{\DataProvTooltip{E3}{Exclusion criterion E3: not accessible}}
\newcommand*\ExclIV {\DataProvTooltip{E4}{Exclusion criterion E4: published before 1997}}
\newcommand*\InclI  {\DataProvTooltip{I1}{Inclusion criterion I1: the publication targets the R ecosystem}}
\newcommand*\InclII {\DataProvTooltip{I2}{Inclusion criterion I2: empirically analyzes aspects of the R ecosystem}}
 \DataProvNewAcronym{Comprehensive R Archive Network}{\MakeUppercase{cran}}{cran}
\DataProvNewAcronym{Large Language Model}{LLM}{llm}
\DataProvNewAcronym{Artificial Intelligence}{AI}{ai}
\DataProvNewAcronym{screened publications}{pub}{ScreenedPub}
\DataProvNewAcronym{systematic literature review}{SLR}{SLR}
\DataProvNewAcronym{Local Polynomial Regression Fitting}{LOESS}{loess}
\DataProvNewAcronym{code lines of code}{cloc}{cloc}
\DataProvNewAcronym{semantic versioning (spec 2.0.0)}{SemVer}{semver}
\DataProvNewAcronym{Application Programming Interface}{API}{api}
\DataProvNewAcronym{Object-Oriented Programming}{OOP}{oop}
\DataProvNewAcronym{Non-Standard Evaluation}{NSE}{nse}
\DataProvNewAcronym{Foreign Function Interface}{FFI}{ffi}

\makeatletter
\newcommand\annotpdf[2]{\ensuremath{\pdfmarkupcomment[markup=Underline,opacity=\dataprov@opacity@cur,color=\dataprov@color,author={\dataprov@author},subject={\dataprov@subject},date={D:19700101000000+00'00'}]{\mbox{#2}}{#1}}}
\newcommand\fieldwrap[3]{\ifstrempty{#1}{\annotpdf{#3}{#2}}{\dataprov@wrap{#1}{#2}{#3}}}
\makeatother

\newsavebox\EmbedImgBox

\usepackage{tcolorbox}
\usepackage{needspace}
\tcbuselibrary{skins,breakable}
\newtcolorbox{statement}{enhanced jigsaw,
    breakable,
    toprule at break=0pt,
    bottomrule at break=0pt,
    colback=lightgray!5!white,
    colframe=cyan!75!purple!80!black,
    boxrule=0.75pt,
    leftrule=2pt,
    arc=2pt,
    boxsep=2pt,
    fontupper=\normalfont,
    left*=0pt,grow to left by=6.5pt,grow to right by=2pt,right=0pt,top=1pt,bottom=1pt,
before skip=4pt,after skip=4pt,
}

\newcounter{findingcounter}
\def\thefindingcounter{\Alph{findingcounter}}
\crefname{findingcounter}{Finding}{Findings}
\Crefname{findingcounter}{Finding}{Findings}
\newenvironment{finding}{
\begin{statement}
\refstepcounter{findingcounter}\textbf{Finding~\thefindingcounter.}
}{\end{statement}}

\newtcolorbox{takeawaybox}{enhanced jigsaw,
    breakable,
    toprule at break=0pt,
    bottomrule at break=0pt,
    colback=purple!6!white,
    colframe=purple!55!blue!65!black,
    boxrule=0.75pt,
    leftrule=2pt,
    arc=2pt,
    boxsep=2pt,
    fontupper=\normalfont,
    left*=0pt,grow to left by=6.5pt,grow to right by=2pt,right=0pt,top=0pt,bottom=0pt,
    before skip=3pt plus 10pt minus 1pt,after skip=3pt plus 10pt minus 1pt,
}
\newcounter{takeawaycounter}
\def\thetakeawaycounter{\arabic{takeawaycounter}}
\crefname{takeawaycounter}{Takeaway}{Takeaways}
\Crefname{takeawaycounter}{Takeaway}{Takeaways}
\newenvironment{takeaway}{
\begin{takeawaybox}
\refstepcounter{takeawaycounter}\textbf{Actionable Takeaway~\thetakeawaycounter:}
}{\end{takeawaybox}}

\usepackage{multicol}
\usepackage{booktabs}
\usepackage{longtable}
\usepackage{colortbl}
 
\begin{document}

\title{Mostly Stable: On the Health and Evolution of the 28~Year Old R Ecosystem
}

\newcommand\AuthorBlock[4]{\IEEEauthorblockN{\makebox[.33\textwidth]{#1\,\orcidlink{#2}}}\IEEEauthorblockA{#3\\ #4}}
\author{\AuthorBlock{Florian Sihler}{0000-0001-7195-7801}
      {\textit{Ulm University}, Germany}{florian.sihler@uni-ulm.de}
\and
   \AuthorBlock{Oliver Gerstl}{0009-0007-5612-0780}
      {\textit{Ulm University}, Germany}{oliver.gerstl@uni-ulm.de}
\and
   \AuthorBlock{Thomas Sch\"oller}{0009-0008-9002-7472}
      {\textit{Ulm University}, Germany}{thomas.schoeller@uni-ulm.de}
\and
   \AuthorBlock{Julian Schubert}{0009-0007-1284-8008}
      {\textit{Ulm University}, Germany}{julian.schubert@uni-ulm.de}
\and
   \AuthorBlock{Ben Hermann}{0000-0001-9848-2017}
      {\textit{University of Stuttgart}, Germany}{ben.hermann@iste.uni-stuttgart.de}
\and
   \AuthorBlock{Matthias Tichy}{0000-0002-9067-3748}
      {\textit{Ulm University}, Germany}{matthias.tichy@uni-ulm.de}}

\maketitle

\begin{abstract}
Data analysis is an important part of modern research, supported by growing ecosystems of languages, tools, and libraries that enable researchers of all backgrounds to analyze and derive insights from data.  
Among these, the R~ecosystem, with its Comprehensive R Archive Network~(\cran) in particular, has emerged as an integral
and frequently used system for data analysis, with a unique culture of package development and curation including human review and strict quality gates. Yet, R itself is often criticized for its idiosyncratic, dynamic design that makes it difficult to analyze, while potentially endangering the reproducibility, security, and validity of the research depending on it.
In this paper, we present the first large-scale semantic analysis of the evolution of all R packages on \cran{} from \getfielddateym{files-out/date:packages-earliest} to \getfielddateym{files-out/date:packages-latest} using their data-, call-, and control-flow graphs together with metadata to assess its health in terms of sustainability, quality, evolvability, and discoverability. 

We find R to be an ecosystem that is mostly stable, policy-driven, and unusually well-curated, growing in breadth while median package size, complexity, and call-graph depth remain flat, and feature adoption stays slow.
However, there is a structural debt accumulating with dependency graphs deepening while fewer releases constrain dependencies. Breaking~API changes appear undisclosed in minor and patch versions, \getfieldpercentapprox{tests/pct-break-no-test} of the packages with such a change ship no test suite, and packages cluster around a few central dependencies. The packages by just \getfieldnum{authors/truck-factor-50pct}~maintainers account for half of all downloads, and the ecosystem is backed by only a couple of infrastructure volunteers. This leaves the ecosystem fragile, aggravated by a persistent use of security-sensitive and deprecated functions.
From these results, we derive five actionable takeaways for package authors, ecosystem maintainers, and researchers.
\end{abstract}

 \newcommand\TightPar{-1}\AddToHook{env/table/begin}{\def\TightPar{0}}
\AddToHook{para/begin}[tight]{\looseness=\TightPar}
\section{Introduction}\label{sec:introduction}

Empirical data analysis supports nearly every field of research.
Researchers rely on established data-analysis languages and their package ecosystems to conduct, reproduce, and reuse analyses.
Next to Python, R is one of the most widely used programming languages for data science~\cite{ref:GiorgiCM022}, offering a large variety of packages for data cleaning, transformation, visualization, and modeling.
While R is often criticized by software engineers for its non-standard design and dynamic nature, it has a large and active user base of domain experts and self-taught practitioners~\cite{ref:conf/wcre/0001WD18}, who rely on its ecosystem for their research.
R's primary source of packages is the Comprehensive R Archive Network~(\cran), which was launched back in~1997, making it one of the oldest package ecosystems~\cite{ref:journals/smr/CantallopsSBA20}.
Data analyses relying on these packages ultimately depend on the quality, trustworthiness, and continued maintenance of the underlying ecosystem.
The long-term health of \cran{} therefore bears directly on the reliability of the science built upon it.

We define \textbf{ecosystem health} as the long-term capacity of a package ecosystem to deliver reliable, maintained, and discoverable software to its users. We operationalize it, adapting prior work~\cite{ref:journals/infsof/Jansen14,ref:conf/sbes/AmorimNMAC17,ref:conf/ecsa/AmorimMAC16,ref:conf/ecsa/SerebrenikM15,ref:journals/jss/Manikas16}, as a composite of \textit{sustainability} (download-weighted truck factor, maintainer concentration, archival of inactive packages), \textit{quality} (tests, code smells, dead code, complexity, security-sensitive calls), \textit{evolvability} (dependency depth and coupling, version constraints, \semver{} compliance, undisclosed breaking changes, response to deprecations), and \textit{discoverability} (documentation, citation metadata, and Task Views).
We further call the ecosystem \textit{stable} when its median package size, complexity, and language feature use change slowly. Please note that stability alone does not guarantee health.
If the R~ecosystem is healthy, then data analyses can be reused and built upon with confidence. If it is not, the reliability and reusability of the resulting data analyses are put at risk.

With the advent of generative \ai{} and large language models~(\llm s), creating data analysis scripts has become easier. These techniques, however, depend on the quality and stability of the underlying ecosystem to generate correct scripts.
Yet the failures that matter most to data analysts---those that silently break analyses, endanger reproducibility, reusability, or security in the context of sensitive data---fall outside what any automated check or human reviewer currently flags.
In this work, we present the first large-scale semantic analysis of the \cran{} ecosystem, covering data-, call-, and control-flow information across its complete history from \getfielddateym{files-out/date:packages-earliest} to \getfielddateym{files-out/date:packages-latest}.
Additionally, \cran{} is distinctive among package ecosystems. Unlike \npm{} or \pypi{}, it enforces human reviews of package submissions with strict quality gates~\cite{ref:cran-policy}, yet its user base consists predominantly of domain experts and self-taught practitioners rather than professional software engineers~\cite{ref:conf/wcre/0001WD18}.
Prior studies of \cran{} mostly analyze metadata~(\cref{sec:related}) and do not track breaking \api{} changes, uncalled functions, or security-sensitive calls over time.
Our work is guided by the following research questions:

\begin{rqs}
   \item \label{rq:change}\label{rq:first}\textit{How has the R~ecosystem \textbf{changed} over time?}
We find steady growth in number of packages with stable median package size and complexity, rising \semver{} compliance but declining version constraints, and a generally conservative adoption of new language features~(\cref{sec:findings}).
   \item \label{rq:health}\textit{How \textbf{healthy} is the R~ecosystem?}
We find a mostly stable and well discoverable ecosystem whose sustainability, quality, and evolvability are only partially fragile. Packages maintained by just \getfieldnum{authors/truck-factor-50pct}~maintainers account for \qty{50}{\percent} of all downloads, breaking changes go largely undisclosed, most packages with breaking changes lack tests, and security-sensitive functions are used relatively persistently~(\cref{sec:findings}).
\item \label{rq:differ}\label{rq:last}\textit{How does the R~ecosystem \textbf{differ} from other ecosystems?}
   Compared to other ecosystems, \cran{} is one of the smallest and combines human review with archiving packages failing its checks, while maintainer concentration and undisclosed breaking changes are also observed in other ecosystems~(\cref{sec:discussion}).
\end{rqs}

To address these research questions, we use a two-step static-analysis approach. We first run \getfieldnum{queries/count:total}~queries over the dataflow, control-flow, and call-graph information, and the metadata of each package version~(\cref{subsec:execution}), then aggregate this data and conduct a detailed manual inspection of the results.
This covers growth, code quality, dependencies, versioning, and language features across the full \cran{} history.

Next to answering the three research questions, this work contributes: 
(\(1\))~a survey of \getfieldnum{slr/n-papers-total}~papers on \cran{} research,
(\(2\))~a reusable pipeline and dataset of all \getfieldnum{files-out/count:version-meta.json}~versions and \getfieldnum{files-out/count:package-meta.json}~packages on \cran{}, and (\(3\))~five actionable takeaways for package authors, ecosystem maintainers, and researchers.

 \section{State of the Art in R Ecosystem Research}\label{sec:related}

\begin{figure}[!thb]
\centering
\begin{tikzpicture}
   \node[DataRect,inner ysep=0pt,minimum width=1.5cm,above right,yshift=3.5mm,font=\footnotesize\sffamily] (acm-dl) at(current bounding box.north west) {ACM~DL};
   \node[DataRect,inner ysep=0pt,minimum width=1.5cm,above=.66mm,font=\footnotesize\sffamily] (ieee) at(acm-dl.north) {IEEE};
   \path (acm-dl.north east) -- (ieee.south east) coordinate[midway] (@acm-ieee);
   \node[Rect,right=5mm,align=center] (@r1) at(@acm-ieee.east) {\getfieldnum{slr/n-papers-screened-r1} \textcolor{gray}{\footnotesize\ScreenedPub}\\\footnotesize\textbf{\faCaretRight~\getfieldnum{slr/n-papers-included-r1}} (+\getfieldnum{slr/n-papers-golden})};
   \node[below=-.33mm,gray,font=\scriptsize\sffamily] at(@r1.south) {Round 1};
   \draw[Link] (acm-dl.east) -- ++(2mm,0) |- (@r1.west);
   \draw[Link] (ieee.east) -- ++(2mm,0) |- (@r1.west);
\node[Rect,right=8mm,align=center] (@r2) at(@r1.east) {\getfieldnum{slr/n-papers-screened-r2} \textcolor{gray}{\footnotesize\ScreenedPub}\\\footnotesize \textbf{\faCaretRight~\getfieldnum{slr/n-papers-included-r2}}};
   \node[below=-.33mm,gray,font=\scriptsize\sffamily] at(@r2.south) {Round 2};
   \draw[Link] (@r1.east) to[edge node={
      node[above,gray,font=\tiny\sffamily] {Snowball}
      node[below,gray,font=\tiny\sffamily] {for-\&back}
   }] (@r2.west);
\node[Rect,right=8mm,align=center] (@r3) at(@r2.east) {\getfieldnum{slr/n-papers-screened-r3} \textcolor{gray}{\footnotesize\ScreenedPub}\\\footnotesize \textbf{\faCaretRight~\getfieldnum{slr/n-papers-included-r3}}};
   \node[below=-.33mm,gray,font=\scriptsize\sffamily] at(@r3.south) {Round 3};
   \draw[Link] (@r2.east) to[edge node={
      node[above,gray,font=\tiny\sffamily] {Snowball}
      node[below,gray,font=\tiny\sffamily] {for-\&back}
   }] (@r3.west);
\node[below=-.65mm,font=\footnotesize\sffamily] at(current bounding box.south) {\faCaretRight~\getfieldnum{\Sum{slr/n-papers-screened-r1,slr/n-papers-golden,slr/n-papers-screened-r2,slr/n-papers-screened-r3}} labeled, \getfieldnum{slr/n-papers-cumulative} selected (title\,\&\,abstract), \getfieldnum{slr/n-papers-total} extracted (full text)};
\end{tikzpicture}\vspace*{-.33\baselineskip}
\caption[Overview of the systematic screening process]{Overview of the systematic screening process.}
\label{fig:slr-overview}
\end{figure}
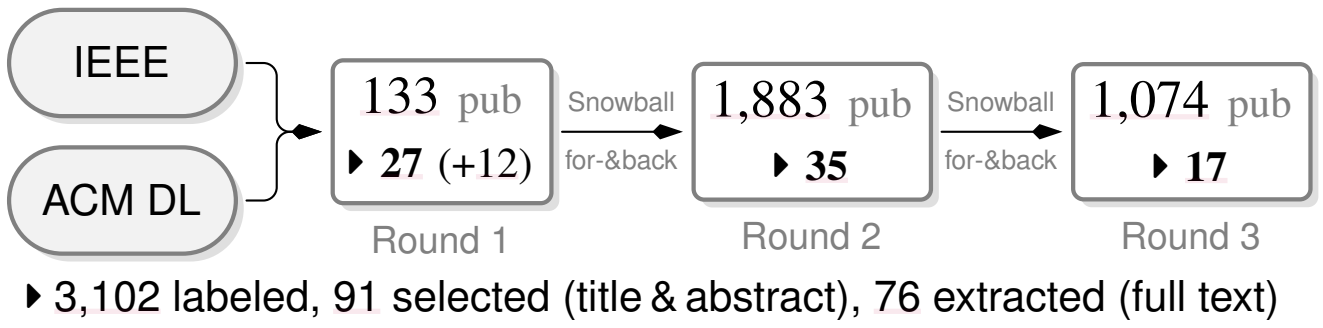

To contextualize our study, we systematically analyzed the state of the art in R~ecosystem research following the established guidelines~\cite{9772383,keele2007guidelines}, querying the \textit{ACM Digital Library} and \textit{IEEE Xplore} alongside a golden sample. Together with the snowballing, our golden sample also covers the R~Journal, EMSE, and other community venues. Two researchers independently labeled the data to include every peer-reviewed~(\ExclI), English~(\ExclII), and accessible~(\ExclIII) publication since 1997~(\ExclIV), that empirically targets~(\InclI) and studies aspects of the R~package ecosystem~(\InclII).
Following two forward-and-backward snowballing rounds and full-text screening~(\cref{fig:slr-overview}), we obtained \getfieldnum{slr/n-papers-total}~publications (\getfield{slr/year-min}--\getfield{slr/year-max}), with a peak of \getfield{slr/year-peak-count} in \getfield{slr/year-peak} (publications per year: \PubSpark). The full protocol is in the research artifact~\cite{ref:rep-package}.

Although there are many studies analyzing \cran{}, the majority~(\getfieldpercentapproxof{slr/type-count-meta-social}{slr/n-papers-total}) of publications restricts its analysis to \textit{metadata}, focusing on analyzing the declared package dependencies, authors, and download numbers~\cite{ref:conf/csmr/GermanAH13,ref:conf/csmr/ClaesMG14,ref:conf/splc/PlakidasSSIZ16,ref:journals/jss/PlakidasSZ17,ref:journals/jss/CantallopsAB20,ref:journals/smr/CantallopsSBA20,ref:journals/pone/HuangL26}, or \textit{social} aspects by analyzing mailing-lists and conducting surveys~\cite{ref:journals/rjour/Fox09,ref:journals/software/LanovazA19,ref:conf/esem/MalviyaThakurMZBB23}. Metadata analysis is supported by the quarterly reports published by R Core Members as part of the \enquote{Changes on CRAN} series.\footurl{https://web.archive.org/web/20260516195011/https://journal.r-project.org/news/}{https://journal.r-project.org/news/}{2026-05-16} 
These studies indicate steady growth of \cran{} centered on a small core of widely adopted libraries and a limited contributor base~\cite{ref:conf/csmr/GermanAH13,ref:journals/jss/PlakidasSZ17,ref:journals/jss/CantallopsAB20,DBLP:conf/icse/QiuZYWMFDV23}. Cross-ecosystem comparisons show that \cran{} packages have fewer and more stable dependencies than \npm{} or \pypi{}. However, breaking updates still cascade to dependents and how authors handle them varies across ecosystems~\cite{ref:conf/ecsa/DecanMCG15,ref:conf/wcre/DecanMCG16,ref:conf/ecsa/DecanMC16,ref:conf/wcre/DecanMC17,ref:journals/ese/DecanMG19,ref:conf/sigsoft/BogartKHT16}. The few code-level analyses show that R's dynamic features challenge static reasoning~\cite{ref:conf/msr/SihlerPSTDD24,ref:conf/ecoop/MorandatHOV12,ref:journals/pacmpl/GoelDKKV21}, while code clones prove less problematic than expected~\cite{ref:conf/iwsc/ClaesMTG15}, style conventions gradually mature~\cite{ref:journals/rjour/YenCC22}, and most research code fails on its first execution~\cite{ref:journals/corr/abs-2103-12793}.

The existing body of work often covers outdated data and neither analyzes any semantic properties beyond the names of used functions and the general package anatomy, nor transitive properties beyond dependencies. By semantic properties, we mean non-trivial program behavior beyond text, syntax, or metadata, as obtained from dataflow, control-flow, and call-graph analyses. No prior study applies dataflow analysis to the full release history of the R~ecosystem, which leaves two gaps. First, metadata cannot show which functions are called, which language features are used, which calls are security-sensitive, or which changes break the \api{}. Answering this requires dataflow analysis. Second, without the full release history, trends such as the slow adoption of new language features or the use of security-sensitive calls over time remain invisible. Where relevant, we combine and extend these findings with our own data throughout \cref{sec:findings}. In particular, the growth and contributor-base studies relate to \cref{find:scale-stability,find:maintainer-concentration}, the dependency and breaking-change studies to \cref{find:versioning-risk,find:incremental-undisclosed}, and the work on code style to \cref{find:incremental-undisclosed,find:feature-adoption}, while \cref{find:callgraph-concentration} has only partial counterparts in the literature.

Beyond R, ecosystem analysis is a broad field spanning many languages and registries~\cite{ref:journals/jss/ManikasH13,ref:journals/jss/Manikas16,ref:conf/ecsa/SerebrenikM15}.
Prior work has examined dependency networks~\cite{ref:conf/msr/KikasGDP17,ref:conf/msr/WitternSR16}, versioning practices~\cite{ref:conf/msr/0001PSTB19,ref:journals/tse/DecanM21,ref:conf/msr/PinckneyCGB23,ref:conf/kbse/LiWFZ23}, breaking changes~\cite{ref:journals/ese/OchoaDFV22,ref:journals/jss/RaemaekersDV17,ref:journals/ese/JayasuriyaOHTDB25,ref:journals/jss/KeshaniVP23}, language feature usage~\cite{ref:conf/icse/0001RNN14}, static analysis violations~\cite{ref:conf/iwpc/MarcilioBMCL019}, ecosystem-level call graphs~\cite{ref:conf/icse/HejderupDG18}, and more~\cite{ref:journals/jss/ManikasH13,ref:journals/jss/Manikas16}.
Work on Python, another dynamic language used for data science, covers the deprecation of packages and security issues~\cite{ref:conf/icse/ZhongHWYYH25,ref:journals/ese/AlfadelCS23,ref:conf/kbse/GuoXLHFL23,ref:conf/pst/RuohonenHR21}. We contrast \cran{} with these ecosystems in \cref{sec:discussion-rq3}.
Papers from the R~community describe \cran{}'s growth as slightly sub-exponential~\cite{ref:journals/ajs/Hornik12}, point to the lack of dependency versioning and approaches from other communities~\cite{ref:journals/rjour/Ooms13}, and call for software engineering research on R~\cite{ref:Vidoni021}. We quantify the first two, finding linear growth since 2016 and eroding version constraints.

 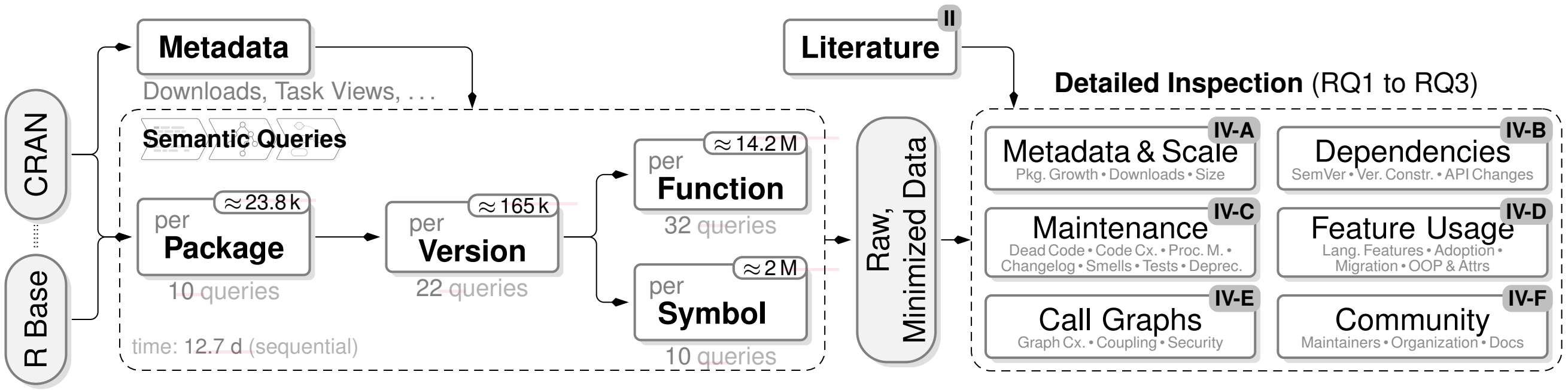
\begin{figure*}
\centering\sffamily
\def\per#1{\textcolor{gray}{\footnotesize\strut\rlap{\kern-1mm\relax per}}\\[-2pt]{\fontseries{sb}\selectfont#1}}
\newsavebox\SemQueryBox
\savebox\SemQueryBox{\footnotesize\textbf{Semantic Queries}}
\newcommand{\PrintSubToc}[1]{\strut\\[-1.5pt]{\tiny\linespread{0.845}\selectfont\color{gray!90}\gdef\PSsep{}\foreach \PSdisp/\PSref in {#1}{\PSsep\hyperref[\PSref]{\PSdisp}\gdef\PSsep{\,\textbullet{}\allowbreak\,}}\endgraf\vspace*{-2.3\baselineskip}}}
\scalebox{.95}{\begin{tikzpicture}[MRect/.style={Rect,minimum width=2cm,align=left}]
   \node[DataRect,minimum width=1.5cm,rotate=90] (cran) {CRAN};
   \coordinate (@) at([yshift=-1.1cm]cran.west);
   \node[DataRect,minimum width=1.5cm,rotate=90] (r-base) at(@) {R Base};
   \draw[densely dotted,double] (cran.west) -- (r-base.east);

   \node[MRect,right=.75cm] (per-package) at(current bounding box.east) {\per{Package}};
   \node[MRect,right=.75cm] (per-version) at(per-package.east) {\per{Version}};
   \node[MRect,above right=.25cm,xshift=.5cm] (per-function) at(per-version.east) {\per{Function}};
   \node[MRect,below right=.25cm,xshift=.5cm] (per-constant) at(per-version.east) {\per{Symbol~~~}};

   \node[MRect,above=1mm] (metada) at(per-package.north|-current bounding box.north) {\textbf{Metadata}};
   \node[below right=0mm,yshift=1mm,gray,font=\footnotesize] at(metada.south west) {Downloads, Task Views,\rlap{~\ldots}};

   \foreach \elem/\amount/\qs in {per-package/\getfieldnumapprox{files-out/count:package-meta.json}/\getfieldnum{queries/count:package-meta},
         per-version/\getfieldnumapprox{files-out/count:version-meta.json}/\getfieldnum{queries/count:version-meta},
         per-function/\getfieldnumapprox{files-out/count:fn.json}/\getfieldnum{queries/count:function},
         per-constant/\getfieldnumapprox[round-precision=1]{files-out/count:const.json}/\getfieldnum{queries/count:constant}} {
      \node[RectRaw,left,rounded corners=3pt,minimum height=6pt,font=\scriptsize,inner sep=1pt,yshift=-1.1mm,xshift=-.575mm] at(\elem.north east) {\kern2pt\amount\kern2pt};
      \node[below=-1.35mm,gray,font=\footnotesize] at(\elem.south) {\kern2pt\relax\qs\kern2pt\textcolor{gray!60}{\footnotesize\strut queries}\kern2pt};
   }
   \node[rounded corners=6.5pt,densely dashed,draw,fit={(per-package)(per-version)(per-function)(per-constant)},inner ysep=8pt,inner xsep=4pt] (workbox) {};

   \node[DataRect,below=3mm,rotate around={90:(workbox.east)}] (td) at(workbox.east) {Raw,\\\;Minimized Data\;};
   \draw[Link] (workbox.east) -- (td.north);
   \scope[every node/.append style={Rect,align=center,text width=2.9cm,minimum width=2.5cm,minimum height=7.25mm,inner ysep=.65pt}]
      \node[right=5mm,minimum width=3.1cm,text width=2.9cm,yshift=9.5mm] (query-meta) at(workbox.center-|current bounding box.east) {\hyperref[subsec:findings-metadata-scale]{Metadata\,\&\,Scale}\PrintSubToc{Pkg.\,Growth/sec:growth, Downloads/sec:download-distribution, Size/sec:pkg-size}};
      \node[right=1.25mm] (query-semver) at(query-meta.east) {\hyperref[subsec:findings-versioning-semver]{Dependencies}\PrintSubToc{SemVer/sec:versioning-consistency, Ver.\,Constr./sec:version-locking, API\,Changes/sec:api-changes}}; \node[below=.79mm,minimum width=3.1cm,text width=2.9cm,minimum height=7.95mm] (query-dead-code) at(query-meta.south) {\hyperref[subsec:findings-dead-code-revival]{Maintenance}\PrintSubToc{Dead\,Code/sec:dead-code-revival, Code\,Cx./sec:code-complexity, Proc.\,M./sec:process-metrics, Changelog/sec:changelogs, Smells/sec:smells, Tests/sec:testing, Deprec./sec:deprecated-calls}};
      \node[below=.79mm,minimum height=7.95mm] (query-r-features) at(query-semver.south) {\hyperref[subsec:findings-r-features]{Feature Usage}\PrintSubToc{Lang.\,Features/sec:lang-feature-usage, Adoption/sec:lang-feature-adoption, Migration/sec:lang-feature-migration, OOP\,\&\,Attrs/sec:oop-attributes}};
      \node[below=.79mm,minimum width=3.1cm,text width=2.9cm] (query-call-graphs) at(query-dead-code.south) {\hyperref[subsec:findings-graphs-io]{Call Graphs}\PrintSubToc{Graph\,Cx./sec:call-complexity, Coupling/sec:coupling, Security/sec:security-calls}};
      \node[below=.79mm] (query-author-evolution) at(query-dead-code.south-|query-r-features) {\hyperref[subsec:findings-developer-author]{Community}\PrintSubToc{Maintainers/sec:maintainer-concentration, Organization/sec:organizations, Docs/sec:documentation}};
   \endscope

   \foreach \elem/\nam in {query-meta/\ref{subsec:findings-metadata-scale},
      query-dead-code/\ref{subsec:findings-dead-code-revival},
      query-semver/\ref{subsec:findings-versioning-semver},
      query-r-features/\ref{subsec:findings-r-features},
      query-call-graphs/\ref{subsec:findings-graphs-io},
      query-author-evolution/\ref{subsec:findings-developer-author}} {
      \node[left,fill=lightgray,rounded corners=3pt,minimum height=6pt,font=\scriptsize\bfseries,inner sep=2pt,yshift=-3pt] at(\elem.north east) {\nam};
   }
   \coordinate (@northbuf) at(workbox.north-|query-meta.north);
   \coordinate (@southbuf) at(workbox.south-|query-call-graphs.south);

   \node[rounded corners=6.5pt,densely dashed,draw,fit={(query-meta)(query-dead-code)(query-semver)(query-r-features)(query-call-graphs)(query-author-evolution)(@northbuf)(@southbuf)},inner ysep=0pt,inner xsep=2.75pt] (analysisbox) {};

   \node[below right=1.5mm,yshift=.33mm] (wb-label) at(workbox.north west) {\usebox\SemQueryBox};
   \pgfonlayer{background}
   \node[right=-.25mm] (@) at(wb-label.west) {\resizebox{\wd\SemQueryBox}!{\usebox\BoxDfaComplete}};
   \node[above right=.25mm, font=\scriptsize, gray!60] at(workbox.south west) {time: \textcolor{gray}{\getfieldauto{ms}{timing/time:total-sum}} (sequential)};
   \fill[white,opacity=.5] (@.south west) rectangle (@.north east);
   \endpgfonlayer
   \draw[Link] (cran.south) -- ++(3mm,0) |- (metada);
   \draw[Link] (metada.east) -| (workbox.north);
   \draw[Link] (cran.south) -- ++(3mm,0) |- (per-package);
   \draw[Link] (r-base.south) -- ++(3mm,0) |- (per-package);
   \draw[Link] (per-package.east) -- (per-version.west);
   \draw[Link] (per-version.east) -- ++(3.75mm,0) |- (per-function.west);
   \draw[Link] (per-version.east) -- ++(3.75mm,0) |- (per-constant.west);
   \draw[Link] (td) -- (analysisbox);
   \node[above,font=\small] at(analysisbox.north) {\textbf{Detailed Inspection} (\cref{rq:change,rq:health,rq:differ})};
   \node[MRect,left=1mm] (lita) at(analysisbox.north west|-metada.east) {\textbf{Literature}};
   \draw[Link] (lita.east) -| ([xshift=5mm]analysisbox.north west);
   \node[left,fill=lightgray,rounded corners=3pt,minimum height=6pt,font=\scriptsize\bfseries,inner sep=2pt,yshift=-.5mm] at(lita.north east) {\ref{sec:related}};
\end{tikzpicture}}
\caption{Our analysis workflow: \textit{Data Extraction} and \textit{Detailed Inspection} (Cx.~= Complexity, Proc.\,M.~= Process Metrics).}\label{fig:overview}
\end{figure*}
 \section{Methodology}\label{sec:methodology}

We follow the systematic approach by~\citeauthor{ref:Vidoni022}~\cite{ref:Vidoni022}, which splits the process of mining and analyzing software repositories into three main phases: planning~(\ref{subsec:planning}), execution~(\ref{subsec:execution}), and results~(\ref{subsec:results}).
We summarize the main steps in \cref{fig:overview}.

\subsection{Planning} \label{subsec:planning}

We obtain the packages from \cran, the primary and central repository for R~packages.
To analyze the evolution of the R package ecosystem, we download the raw sources of all versions of all packages available on \cran{} as of~\getfielddate{files-out/date:packages-latest}.
This snapshot comprises \getfieldnum{files-out/count:package-meta.json} unique packages with a combined total of \getfieldnum{files-out/count:version-meta.json} package versions, representing a continuous development history spanning approximately 28~years. To also include the \enquote{R base} packages, we download and extract the source code of all \getfieldnum{files-out/version:base-count} R~releases from~\getfield{files-out/version:base-min}\footnote{We had to remove earlier releases due to R's development prior to~\getfield{files-out/version:base-min}.} to~\getfield{files-out/version:base-max}. Since \cran{} archives packages that are not updated when they become incompatible with new minor R~releases as part of their policy~\cite{ref:cran-policy}, we take extra care to include all published versions, regardless of their archival status.
Besides the packages from \cran, we obtain additional metadata. This encompasses package download numbers from the RStudio \cran{}~mirror\footurl{https://web.archive.org/web/20260308042616/http://cran-logs.rstudio.com/}{http://cran-logs.rstudio.com/}{2026-03-08} which is the de-facto standard mirror in the R~ecosystem, providing data since~2013, and the Task Views associated with each package.\footurl{https://web.archive.org/web/20260415113320/https://cran.r-project.org/web/views/}{https://cran.r-project.org/web/views/}{2026-04-15} Task Views categorize packages by their purpose and domain in a community-driven process.
To embed and contextualize our findings, we use the results from our \SLR{} conducted as part of \cref{sec:related}.

Every automated step ran on the same system and we provide a research package with all scripts and tools~\cite{ref:rep-package}.
Also, the research package contains an identical, anonymous version of this PDF with data-provenance annotations linking all results to their calculation steps.

\subsection{Execution} \label{subsec:execution}

For the analysis, we build on flowR~\cite{ref:10.1145/3763087}, an open-source static analysis framework for R, to extract data- and control-flow information from all package versions in our dataset. Using the extracted semantic information together with the historical package metadata, we define a collection of \getfieldnum{queries/count:total}~queries to analyze and extract information about each package, each package version, as well as each function and constant definition in the ecosystem (see~\cref{fig:overview}).
For these, we extract metadata, code properties such as complexity, and semantic information such as the call graph, with the full query list and our data schema available as part of our research artifact~\cite{ref:rep-package}.
For reproducibility and portability, we package the analysis as a Docker image that bundles all required R packages, Node.js, and the \jarl{} linter~\cite{ref:jarl25}. In total, we obtain \getfieldauto{bytes}{files-out/size:total-bytes} of raw, minimized JSON from our queries, which we then aggregate, analyze, and visualize to answer our research questions~\cref{rq:change,rq:health,rq:differ} as explained alongside our findings in \cref{sec:findings}.

\subsection{Results} \label{subsec:results}

We had to exclude \getfieldnum{files-in/count:failed-to-process}~packages~(\getfieldpercentapproxof[round-precision=1]{files-in/count:failed-to-process}{files-out/count:package-meta.json}) from all analyses, as they contained no analyzable R~code.
These packages contain either only datasets or C++-headers for R's~\ffi{} such as \href{https://web.archive.org/web/20260426100842/https://cran.r-project.org/web/packages/abc.data/index.html}{\textit{abc.data}} and \href{https://web.archive.org/web/20260312011909/https://cran.r-project.org/web/packages/RcppDate/index.html}{\textit{RcppDate}}.

We analyze the extracted data primarily by tracking its evolution over time, considering either all package versions current at each point in time (\textit{historic} view) or all versions released up to it (\textit{evolutionary} view), and project future scenarios with \loess-based extrapolation. When reporting the share of packages with some property over time (e.g., test-suite adoption or security-sensitive calls), we use the \textit{historic} view as a year-end snapshot reflecting the then-current state of the ecosystem at that time.
We also contrast all packages with the top-100 by downloads, reflecting R's previously identified concentration around a few widely used libraries~\cite{ref:journals/pone/HuangL26,ref:conf/splc/PlakidasSSIZ16}. The means and the top-100 packages tend to show the same trends (only the mean analysis time is dominated by outliers). We favor breadth over depth for a complete picture of the ecosystem's health, and validate each analysis manually.

Where we report temporal trends, we fit an ordinary least-squares regression to the annual aggregates and assess significance via the two-sided \(t\)-test on the year coefficient~\cite{ref:journals/tse/KitchenhamPPJHER02}.
Results are annotated\phantomsection\label{def:pval-sig} as \(p\) for \(p < \pvalAlpha\), \(p^*\) for \(p < \pvalAlphaOne\), and \(p^{**}\) for \(p < \pvalAlphaTwo\).
We report \(R^2\)\phantomsection\label{def:effectsize} as the proportion of annual variance the trend explains, with values near~0 indicating a noisy trend and near~1 a tight monotone one.
We use a Bonferroni correction for multiple comparisons, and report the adjusted \(p\)-values.

 \section{Findings}\label{sec:findings}

We report our findings for \cref{rq:first}--\cref{rq:last} across all six categories outlined in \cref{fig:overview}:
   the metadata~(\textit{\ref{subsec:findings-metadata-scale}}),
   dependencies~(\textit{\ref{subsec:findings-versioning-semver}}),
   maintenance~(\textit{\ref{subsec:findings-dead-code-revival}}),
   feature usage~(\textit{\ref{subsec:findings-r-features}}),
   call graphs~(\textit{\ref{subsec:findings-graphs-io}}), and
   community~(\textit{\ref{subsec:findings-developer-author}})
 of \cran{} and its packages, with a focus on the evolution of the ecosystem over time. Metadata, size, and maintainers address sustainability, quality, and discoverability. Maintenance and security-sensitive calls address quality. Dependencies, breaking changes, coupling, and deprecated features address evolvability~(\cref{sec:introduction}). Of the findings, \cref{find:scale-stability} confirms previous results with newer data~\cite{ref:conf/csmr/GermanAH13,ref:conf/splc/PlakidasSSIZ16} but also refutes two earlier results~(\cref{tab:related-findings}). \Cref{find:versioning-risk}~\cite{ref:journals/ese/DecanMG19,ref:conf/msr/KikasGDP17}, \cref{find:callgraph-concentration}~\cite{ref:journals/pacmpl/GoelDKKV21}, and \cref{find:maintainer-concentration}~\cite{ref:conf/splc/PlakidasSSIZ16,ref:journals/jss/PlakidasSZ17} partly confirm prior work, while all others are new or only contextualize it.

\begin{figure}
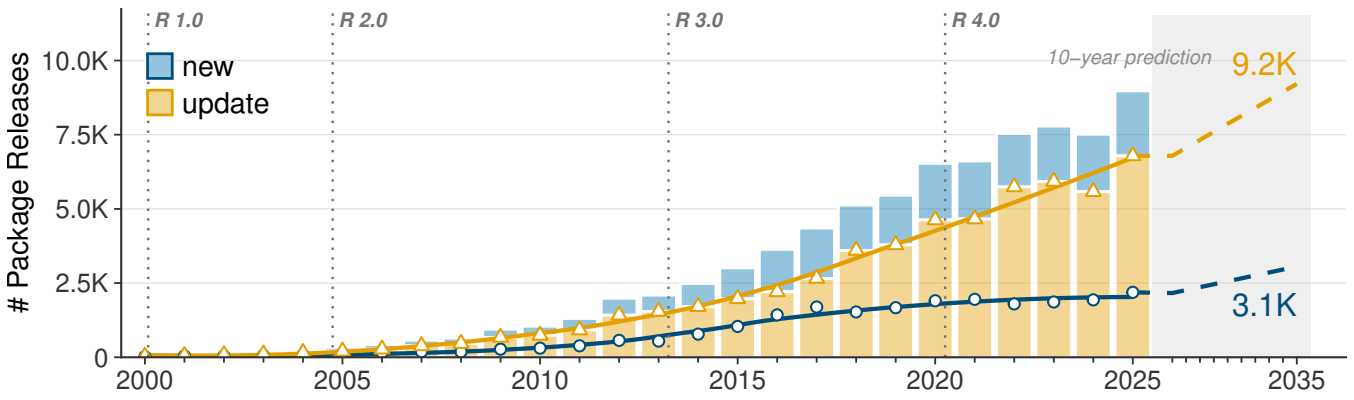

   \centering
   \getfieldimage[width=\linewidth]{figures/new-vs-update}
   \caption{New packages and updates per year, with \loess{} projection.}
   \label{fig:new-vs-update}
\end{figure}

\subsection{Metadata and Processing Scale}\label{subsec:findings-metadata-scale}

\cran{} is a generally compact and conservative ecosystem.
With just \getfieldnum{files-out/count:package-meta.json}~packages as of~\getfielddateym{files-out/date:packages-latest},
it falls far behind in package count, compared to the \fieldwrap{}{\autonum{4002157}}{Number obtained from https://www.npmjs.com/} packages available on npm or the \fieldwrap{}{\autonum{796436}}{Number obtained from https://pypi.org/stats/} packages on PyPI.
On 2017 data, \citeauthor{ref:journals/ese/DecanMG19}~\cite{ref:journals/ese/DecanMG19} found \cran{} to be one of the smallest of seven package ecosystems, with a mostly constant ratio of transitive to direct dependencies, whereas this ratio rose until 2019 in later data~\cite{ref:journals/smr/CantallopsSBA20}.
This largely reflects \cran{}'s firm policies~\cite{ref:cran-policy}, including human review of new and failing submissions, feedback and correction cycles, and reverse dependency checks~\cite{ref:cran-policy,ref:cran-stages}, whose manual, volunteer-driven effort naturally limits ecosystem growth~\cite{ref:journals/cstat/TheusslLH11}.

\subsubsection{Ecosystem Growth}\label{sec:growth}Although submitting to \cran{} includes human review, \cref{fig:new-vs-update} indicates a steady increase in both new submissions and updates to existing packages,
with \getfieldnum{downloads/final-new-pkgs-2025} new packages and \getfieldnum{downloads/final-update-pkgs-2025} package updates in 2025~alone.
In contrast to the exponential growth reported until 2017~\cite{ref:journals/ese/DecanMG19}, the cumulative number of packages has grown linearly since 2016 (\(R^2{=}\getfieldnum{growth/lin-r2-since-2016}\) against \getfieldnum{growth/exp-r2-since-2016} for an exponential fit). Extrapolating these trends suggests that by 2035, the ecosystem could grow to \getfieldnumapprox{downloads/est-total-pkgs-2035} packages (+\,\getfieldpercentincreaseof{files-out/count:package-meta.json}{downloads/est-total-pkgs-2035}), requiring the review of \getfieldnumapprox[round-precision=2]{downloads/pred-new-pkgs-year-2035} new packages and \getfieldnumapprox[round-precision=2]{downloads/pred-update-pkgs-year-2035} updates in that year alone. This is a lower bound, as it excludes rejected submissions.

\begin{figure}
   \centering
   \getfieldimage[width=\linewidth]{figures/downloads-distribution}
   \caption[Histogram of total package downloads]{Package downloads as of \getfielddateym{files-out/date:packages-latest} (log x-scale).} \label{fig:downloads-distribution}
\end{figure}

\subsubsection{Download Distribution and Stability}\label{sec:download-distribution}
We analyze the popularity of all \getfieldnum{files-out/count:package-meta.json} packages by total downloads recorded on the RStudio \cran{} mirror~(\cref{fig:downloads-distribution}). The ecosystem is highly skewed, with a small fraction of old, but still actively maintained packages accounting for the majority of downloads~\cite{ref:journals/pone/HuangL26}. The most downloaded package, \textit{\getfield{downloads/max-dl-pkg}} dominates the ecosystem with \getfieldnumapprox{downloads/max-dl} total downloads, while the median is only at \getfieldnumapprox{downloads/median-dl} total downloads as of~\getfielddateym{files-out/date:packages-latest}.

\getfieldpercentof{downloads/n-active-pkgs}{downloads/n-total-pkgs} of packages have been updated in the last year, which is close to the \qty{34.4}{\percent} of packages that \citeauthor{ref:journals/ese/DecanMG19}~\cite{ref:journals/ese/DecanMG19} report as updated in 2016, whereas CPAN and Cargo reach \qty{15.9}{\percent} and \qty{53.1}{\percent}.
Packages requiring an update to stay compatible with new R~releases are archived by the \cran{} maintainers following their policies~\cite{ref:cran-policy}. This indicates a large body of \getfieldpercentof{downloads/n-inactive-pkgs}{downloads/n-total-pkgs} (neither new nor archived, without an update in the last year) packages that remain compatible with current R~releases without needing an update. Some of them may nevertheless be abandoned rather than designed to stay compatible. This does not support the explanation that rolling releases force regular updates~\cite{ref:journals/ese/DecanMG19}. \getfieldpercent{stale/pct-2y} of the packages on \cran{} have not been updated for two years, whereas a 2013~study found more than \qty{95}{\percent} updated within two years~\cite{ref:conf/csmr/GermanAH13}. 

\begin{figure}
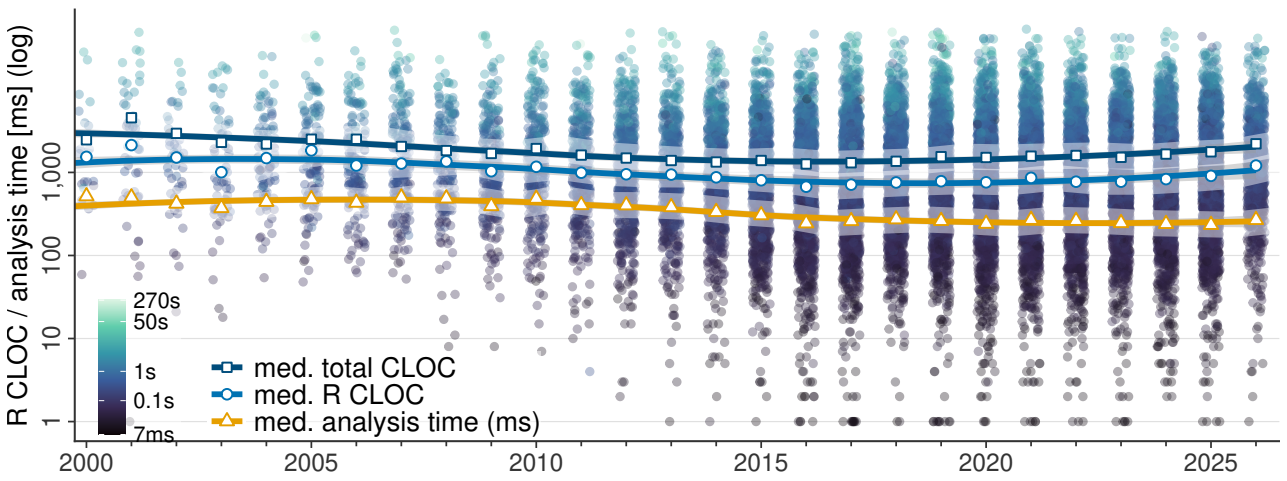

   \centering
   \getfieldimage[width=.95\linewidth]{figures/size-time-current-by-year}
   \caption{Median R~\cloc{}, total~\cloc{}, and analysis time (log y-scale).}
   \label{fig:size-time-current-by-year}
\end{figure}

\subsubsection{Package Size and Analysis Time}\label{sec:pkg-size}
Although the ecosystem keeps growing~(\cref{sec:growth}), the median package stays stable in size, with the median R~\cloc{} holding around~\getfieldnum{sizes-all/r-cloc-median} and the median total~\cloc{} (including vignettes and C/C\texttt{++}/Fortran code) around~\getfieldnum{sizes-all/total-cloc-median}~(cf.~\cref{fig:size-time-current-by-year}).\footnote{We count code lines (\cloc{}) with the \texttt{cloc} tool, which skips blank lines and comments. R~\cloc{} covers \texttt{.R}, \texttt{.Rmd}, and \texttt{.qmd} files.} Packages with five years of releases grow by a median factor of \getfieldnum{pkgsize/growth-median-5y} (\getfieldnum{pkgsize/growth-median-top100} for the top-100), so the flat median reflects newly released small packages, while individual packages keep growing, unlike the stable packages reported by \citeauthor{ref:conf/csmr/GermanAH13}~\cite{ref:conf/csmr/GermanAH13}.
The dataflow-graph analysis time is likewise stable, at a median of \getfieldauto{ms}{sizes/time-median-ms} per package version.
Because this time integrates several structural aspects such as control-flow branching, scoping, and call-graph density, rather than size alone~\cite{ref:10.1145/3763087}, its stability shows that package complexity has not grown independently of size.

Focusing on the \num{100}~most downloaded packages, we find larger packages, with a median total~\cloc{} of \getfieldnum{sizes-top1pct/total-cloc-median}~(+\,\getfieldpercentincreaseof{sizes-all/total-cloc-median}{sizes-top1pct/total-cloc-median} over the ecosystem median), and higher median analysis times of~\getfieldauto{ms}{sizes/time-top1pct-median-ms}~(+\,\getfieldpercentincreaseof{sizes/time-median-ms}{sizes/time-top1pct-median-ms} over the ecosystem median) per package version, which is in line with the central role of the few core packages that dominate downloads~\cite{ref:journals/pone/HuangL26}.

\begin{finding}\label{find:scale-stability}
   For sustainability and quality, across \getfieldnum{files-out/count:package-meta.json}~packages, the R~ecosystem grows steadily in package count while the median package size (R~\cloc{}: \getfieldnum{sizes-all/r-cloc-median}) and complexity remain stable. Usage concentrates on a small core of old, actively maintained packages, while \cran{}'s archival policy keeps the inactive tail in check.
\end{finding}

\begin{figure}
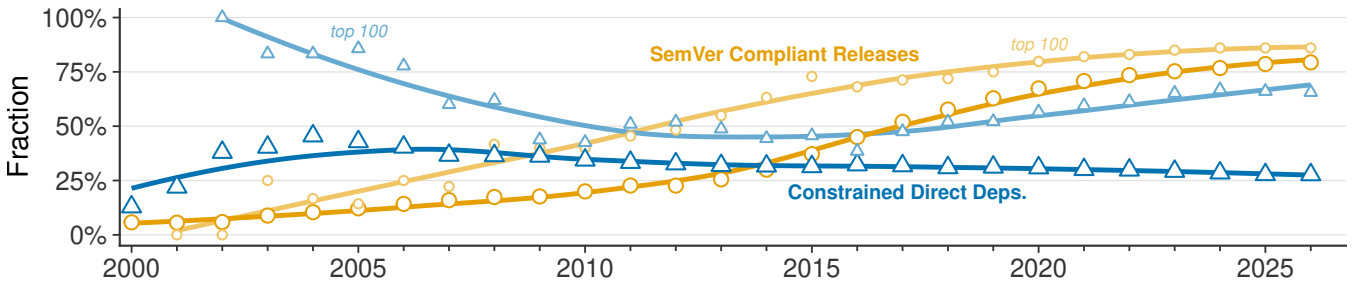

   \centering
   \getfieldimage[width=\linewidth]{figures/semver-time}
   \par \caption{\semver{}-compliant and constrained releases over time.}\label{fig:semver-time}
\end{figure}

\subsection{Dependencies and Versioning Practices} \label{subsec:findings-versioning-semver}

Dependencies and versioning practices of package ecosystems are well-studied~\cite{ref:conf/msr/0001PSTB19,ref:journals/tse/DecanM21,ref:conf/msr/PinckneyCGB23,ref:conf/kbse/LiWFZ23,ref:journals/ese/OchoaDFV22,ref:journals/jss/RaemaekersDV17,ref:journals/ese/JayasuriyaOHTDB25,ref:journals/jss/KeshaniVP23}, including \cran{}~\cite{ref:conf/ecsa/DecanMC16,ref:conf/wcre/DecanMC17,ref:journals/ese/DecanMG19,ref:conf/splc/PlakidasSSIZ16,ref:journals/jss/PlakidasSZ17,ref:journals/jss/CantallopsAB20,ref:journals/smr/CantallopsSBA20}. Yet, prior work covers only a few years of the history or ignores \api{}-level changes.
As of today, packages on \cran{} tend to accumulate only a few releases, with a median of~\getfieldnum{semver/median-releases-per-pkg} and a maximum of~\getfieldnum{semver/max-releases-per-pkg} releases, reflecting the ecosystem's conservative update cadence.

\subsubsection{Versioning Consistency}\label{sec:versioning-consistency}
R's versioning practices do \textit{not} follow semantic versioning\footurl{https://web.archive.org/web/20260515235240/https://semver.org/spec/v2.0.0.html}{semver.org/spec/v2.0.0.html}{2026-05-15} (\semver), but a more relaxed versioning scheme~\cite{ref:cran-policy}.
Yet, the ecosystem is steadily moving toward more \semver-compliant release versions (\(\getfieldpvalsig{semver/trend-strict-pval}, \getfieldrsq{semver/trend-strict-r2}\)).
For \getfieldpercentof{semver/pkgs-fully-strict-compliant}{semver/n-packages} of packages, all releases are fully compliant with the syntactic specification, while more and more new releases are compliant as well, as shown in~\cref{fig:semver-time}. \cran{} does not prescribe \semver{}, so we only check the syntax of version numbers and cannot infer whether maintainers intend \semver{}.

\subsubsection{Version Constraints}\label{sec:version-locking}
\begin{figure}
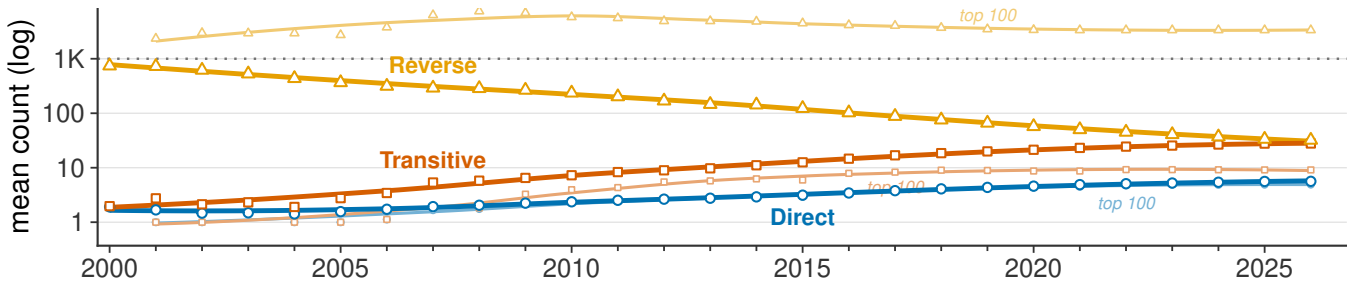

   \centering
   \getfieldimage[width=\linewidth]{figures/dep-count-time}
   \par \caption{Mean dependency counts per package (log y-scale).}\label{fig:dep-count-time}
\end{figure}

Despite more and more packages using \semver-compliant version formats,
\cref{fig:semver-time} reveals a \emph{declining} share of releases carrying version constraints (lower bounds) on their dependencies (\(\getfieldpvalsig{semver/trend-constr-pval}, \getfieldrsq{semver/trend-constr-r2}\)), leaving an increasing fraction of the dependency graph unconstrained at install time (\cref{fig:dep-count-time}). Only \getfieldpercent{deps/guard-at-least-pct} of dependencies have a bound. Given R's lack of native lockfile support~\cite{ref:journals/rjour/Ooms13}, this risks silent breakages from unconstrained transitive dependencies, especially when most real-world R scripts appear to carry no or only insufficient versioning information~\cite{ref:conf/msr/SihlerPSTDD24}.
The \num{100}~most downloaded packages reverse this trend, increasing their use of version constraints, which suggests that more popular packages are more aware of best practices or the risks of unconstrained dependencies.

\subsubsection{Public \texorpdfstring{\api{}}{API} Changes}\label{sec:api-changes}

\begin{figure}
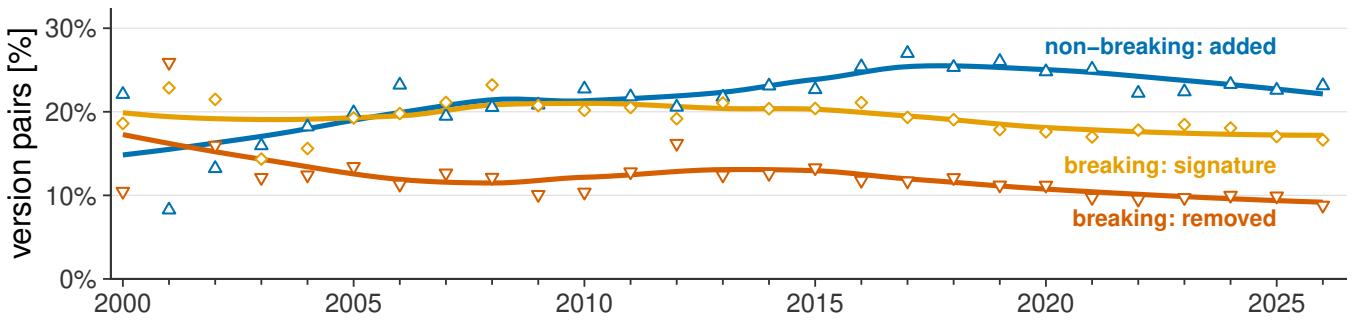

   \centering
   \getfieldimage[width=\linewidth]{figures/semantic-summary}
   \par \caption{Version pairs per year by their strongest \api{} change. Pairs with only behavioral or no \api{} changes are not shown.}\label{fig:semantic-summary}
\end{figure}

Analyzing the public \api{} across \getfieldnumapprox{semantic/n-pairs-total}~consecutive version pairs, \getfieldpercent{semantic/pct-pairs-breaking} contain at least one breaking change. We classify a change as breaking when a public function has its public signature changed, for example, if it is removed, a required parameter is removed or added, or a positional parameter shifts position. We exclude new optional parameters as they are non-breaking in~R.
Across all pairs we find \getfieldnumapprox{semantic/n-functions-removed}~function removals, \getfieldnumapprox{semantic/n-functions-added}~additions, and \getfieldnumapprox{semantic/n-functions-sig}~breaking signature changes, as illustrated in~\cref{fig:semantic-summary}. 
While we additionally tracked functions where flowR~\cite{ref:10.1145/3763087} detected a change in statically-observable properties such as being higher-order or exhibiting known non-determinism, these changes are not necessarily breaking from an \api{} perspective and are therefore not included in the above counts.
We also find that the \num{100}~most downloaded packages have only a slightly lower share of breaking changes, with \getfieldpercent{semantic/pct-pairs-breaking-top1pct} of updates containing at least one breaking change.
Correlating the public \api{} changes with the respective versioning scheme, we find that \getfieldpercent{semantic/pct-breaking-patch} of patch releases and \getfieldpercent{semantic/pct-breaking-minor} of minor releases already contain at least one breaking change, compared to \getfieldpercent{semantic/pct-breaking-major} of major releases. 

As to be expected, the changes shift with package age. Young packages break their \api{} more, 
while mature packages shift toward additions and \api-stable releases.

\begin{finding}\label{find:versioning-risk}
   For evolvability, growing transitive dependency graphs combined with declining use of version constraints on dependencies pose a rising risk of silent breakage for an otherwise conservative and stable ecosystem.
   Around \getfieldpercent{semantic/pct-breaking-patch} of patch releases and \getfieldpercent{semantic/pct-breaking-minor} of minor releases carry at least one breaking \api{} change, leaving downstream consumers exposed to silent failures that human review cannot prevent. \end{finding}

\subsection{Code Maintenance and Quality} \label{subsec:findings-dead-code-revival}

To analyze the longer-term quality trends of the ecosystem, we analyze uncalled functions~(\ref{sec:dead-code-revival}), complexity~(\ref{sec:code-complexity}), process metrics~(\ref{sec:process-metrics}), changelogs~(\ref{sec:changelogs}), code smells~(\ref{sec:smells}), testing~(\ref{sec:testing}), and deprecated \api{}s~(\ref{sec:deprecated-calls}).
As R's dynamic features can hide calls from a static analysis, call-graph counts are lower bounds on actual function use~(\cref{sec:threats}). We checked samples manually to verify that the static analysis misses no significant call flows.

\subsubsection{Uncalled Functions}\label{sec:dead-code-revival}
We find a high average of \getfieldnum{dead/uncalled-current-mean}~functions per package that are neither exported nor called anywhere within the package, biased by a couple of severe outliers shown by a median of~\getfieldnum{dead/uncalled-current-median} (representing a median of \getfieldpercentapprox{dead/pct-uncalled-current-median}~of all defined functions) per package.
These private functions ship with the package, but no exported function calls them, which we see as a sign of missing care (we excluded functions called only from tests).

In R, the \triplecolon{} operator and runtime redefinitions could in principle reach any function, but \cran{}'s policies discourage this and we find no widespread use~(cf. \ref{subsec:findings-r-features}, \cite{ref:conf/msr/SihlerPSTDD24}).

The number of uncalled functions tends to grow proportionally with the codebase.
The uncalled-function share drifts by only \getfieldpercent{dead/trend:pct-uncalled-slope-yr} per year (\(\getfieldpvalsig{dead/trend:pct-uncalled-pval}\), \(\getfieldrsq{dead/trend:pct-uncalled-r2}\)) as the ecosystem grows~(\cref{sec:growth}).
Only \getfieldpercent{dead/dormancy-pct-resolved} of uncalled definitions are ever called later, \getfieldpercent{dead/dormancy-pct-removed} are removed, and \getfieldpercent{dead/dormancy-pct-always-dead} stay dormant to this day.

\begin{figure}
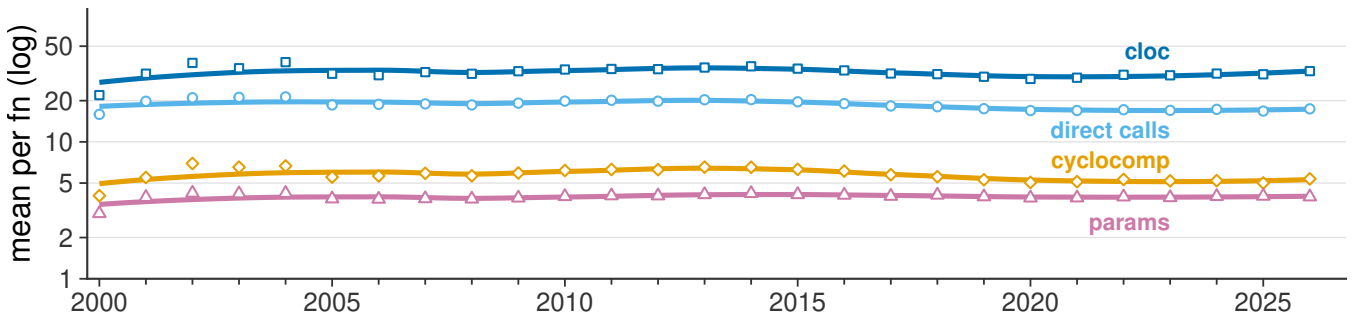

  \centering
  \getfieldimage[width=\linewidth]{figures/semantic-complexity}
  \caption{Mean function-level properties over time (log scale).} \label{fig:semantic-complexity}
\end{figure}

\subsubsection{Code Complexity}\label{sec:code-complexity}
Across the history of all releases, the median yearly average cyclomatic complexity per function is \getfieldnum{semantic/fn-cx-median} at a median of just \getfieldnum{semantic/fn-cloc-median} lines of code and a mean parameter count of \getfieldnum{semantic/fn-mean-npar-latest}.
Both complexity and source lines stay essentially the same over the observation window~(\cref{fig:semantic-complexity}), while parameter counts drift very slightly upward. 
Given that package updates collectively added \getfieldnumapprox{\K{semantic/n-functions-added}-\K{semantic/n-functions-removed}} more functions than they removed, we hypothesize this reflects the gradual shift toward more modular, single-purpose function design encouraged by \tidyverse{} conventions~\cite{ref:journals/rjour/YenCC22}.
Functions involved in breaking signature changes~(\ref{sec:api-changes}) tend to be consistently more complex than stable ones with a mean cyclomatic complexity of \getfieldnum{semantic/cx-breaking-mean} (vs. \getfieldnum{semantic/cx-stable-mean}).

\subsubsection{Process Metrics}\label{sec:process-metrics}

Following \citeauthor{DBLP:conf/icse/RahmanD13}~\cite{DBLP:conf/icse/RahmanD13} and \citeauthor{DBLP:conf/msr/DAmbrosLR10}~\cite{DBLP:conf/msr/DAmbrosLR10}, we compute process metrics from the release history, at release instead of commit granularity because \cran{} provides source tarballs rather than commit histories, and just \getfieldpercentapprox{downloads/pct-pkgs-with-repo} link a source repository as part of their package description. Hence, these metrics describe the changes that reach users and depend on each package's release habits.
The typical package ships \getfieldnum{process/release-count-median}~releases at a median interval of \getfieldnum{process/release-interval-median}~days, with a median churn of just \getfieldnum{process/churn-abs-median}~R lines per release (even the 95th percentile is only \getfieldnum{process/churn-abs-p95}~lines), a pattern that fits the incremental, conservative maintenance culture \cran{}'s review model encourages.

\begin{figure}
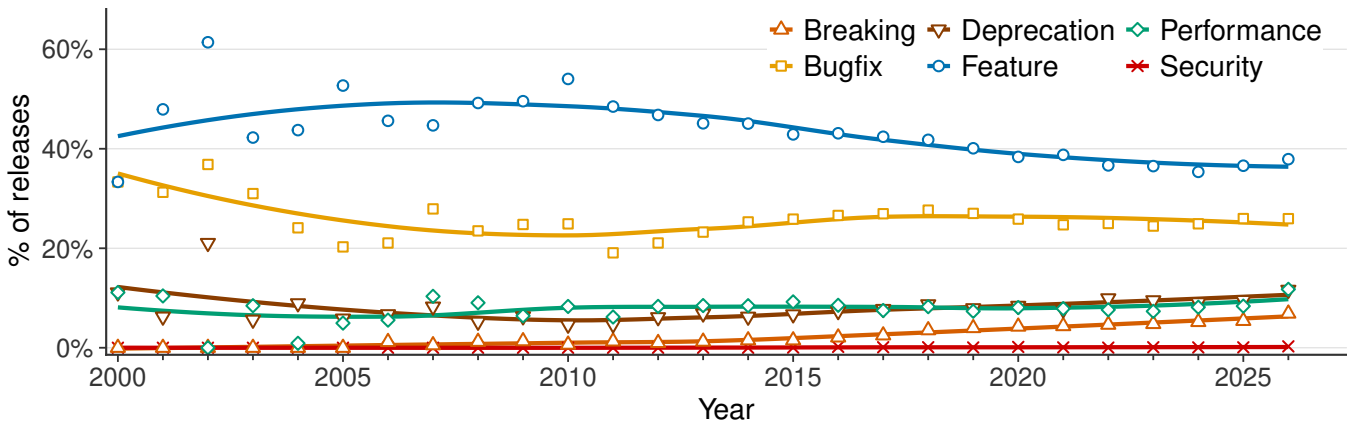

   \centering
   \getfieldimage[width=\linewidth]{figures/changelog-trends}
   \caption{Reported change categories in changelogs per year.}
   \label{fig:changelog-trends}
\end{figure}

\subsubsection{Changelogs}\label{sec:changelogs}
We classify \getfieldnumapprox{changelog/n-releases-with-notes}~changelog entries across \getfieldnum{changelog/n-packages-with-notes}~packages~(\cref{fig:changelog-trends}) using a keyword-based rule classifier cross-checked manually and against a Naive Bayes model~\cite{ref:rep-package}, which also lists a manual spot check of the rare categories. As the rules match only unambiguous phrases, the self-reported shares are lower bounds.
Only \getfieldpercent{changelog/pct-breaking} of releases self-report a breaking change, more than 8~times fewer than our \api{}-level analysis detects~(\getfieldpercent{semantic/pct-pairs-breaking}), and deprecations appear in just \getfieldpercent{changelog/pct-deprecation} of releases.
Reported security fixes are rare~(\getfieldpercent{changelog/pct-security}), concentrated in \getfieldnum{changelog/n-pkgs-security}~packages, of which \getfieldnum{changelog/n-security-pkgs-top100} are among the 100 most-downloaded.
Of releases in the top-100 most-downloaded packages that carry a detected \api{} breaking change, \getfieldpercent{changelog/pct-top100-disclosed-break}~self-report it in their changelog, more than four times the ecosystem-wide rate of \getfieldpercent{changelog/pct-eco-disclosed-break} among detected-breaking releases. 

\subsubsection{Code Smells}\label{sec:smells}

Prior work identifies R~code smells including code style inconsistencies~\cite{ref:journals/rjour/YenCC22} and dynamic-dispatch overuse~\cite{ref:conf/msr/SihlerPSTDD24}. Running \jarl{}~\cite{ref:jarl25} across all current package versions finds \getfieldpercent{lint/pct-pkg-with-violations} of packages carry at least one violation, with \getfieldnumapprox{lint/correctness-violations} of \getfieldnumapprox{lint/total-violations}~total findings being correctness-critical rather than stylistic.
The violation rate has been \getfield{lint/trend-dir} slightly over time but without a clear signal. Among the top-100 most downloaded packages, \getfieldpercent{lint/pct-top100-with-violations} carry at least one violation, above the ecosystem-wide rate.

\begin{figure}
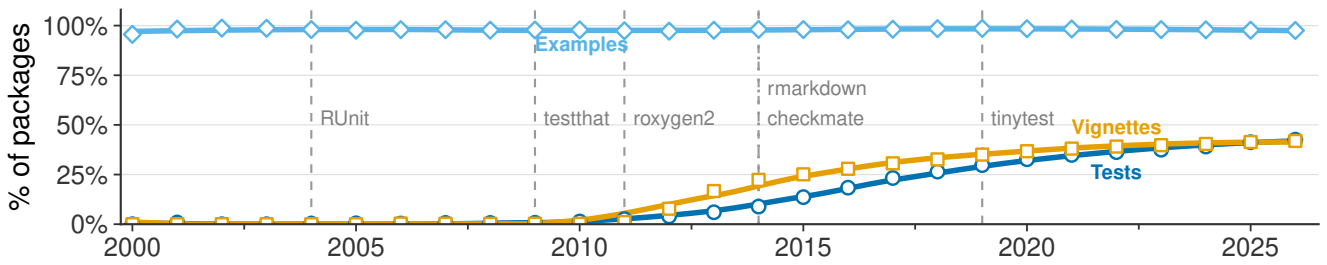

   \centering
   \getfieldimage[width=\linewidth]{figures/tests-overview}
   \caption{Test, example, and vignette adoption (dashed: package debuts).}
   \label{fig:tests-overview}
\end{figure}

\subsubsection{Testing}\label{sec:testing}
Every \cran{} package must pass \enquote{R CMD check}~\cite{ref:rexts}, a collection of checks curated by the \cran{} maintainers, but test suites are optional, mirroring how scientific-software developers frequently skip tests beyond the minimum~\cite{ref:conf/wcre/0001WD18}.
Overall, \getfieldpercent{tests/pct-pkg-with-tests} of packages carry a test suite in their latest version (mostly using \rpkg{testthat}), a further \getfieldpercent{tests/pct-vignette-only} ship only vignettes, long-form narrative documents bundled with a package that guide users through typical workflows, and the remaining \getfieldpercentof{tests/n-neither}{tests/n-all-pkgs} provide neither~(\cref{fig:tests-overview}). Across all packages, \getfieldpercent{tests/pct-with-examples} include at least one documented and runnable example, the only quality signal present in a package that ships neither tests nor vignettes. Prior work on the unit tests of R~packages likewise reports low test coverage and quality~\cite{ref:conf/icse/Vidoni21}. \cran{} mandates documentation for every exported function~\cite{ref:cran-policy}, but runnable example blocks are strongly recommended rather than strictly required, so the share falls short of \qty{100}{\percent}. 

Coverage wise, even among tested packages, the median test suite calls \getfieldpercent{tests/median-export-coverage} of the package's exported functions, and \getfieldpercent{tests/pct-break-no-test} of the packages with a breaking change have no test suite.
The most downloaded packages are tested more thoroughly. \getfieldpercent{tests/pct-top100-with-tests} of the top-100 carry tests and \getfieldpercent{tests/pct-top100-with-vignettes} ship vignettes.
Missing tests matter for research code, where an undisclosed \api{} break can silently change a computed result without raising an error.

These figures are lower bounds, as we only detect known test frameworks such as \rpkg{testthat}. Hence, trend data before \getfield{tests/sparse-data-before} rests on a smaller package population and a lower vignette base rate, as standardized packages only started to be released around~2014.

\subsubsection{Deprecated Calls}\label{sec:deprecated-calls}
Considering the latest version of each package, \getfieldpercent{deprecated/pct-pkgs-with-dep} of current \cran{} packages call at least one function that is either deprecated or superseded in its source package (\getfieldpercentapprox{deprecated/pct-fns-with-dep} of all analyzed functions).
Deprecated functions carry runtime warnings and signal planned removal, while superseded functions are explicitly marked as stable but no longer actively developed, so callers face no immediate breakage but accumulate maintenance debt as newer alternatives settle in.
Neither status triggers a failure under \enquote{R CMD check}, which is why such call sites can persist across many releases.

\begin{finding}\label{find:incremental-undisclosed}
   For quality and evolvability, most releases are small and incremental (median churn of \getfieldnum{process/churn-abs-median}~R lines at a median cadence of \getfieldnum{process/release-interval-median}~days). Yet self-reported breaking changes (\getfieldpercent{changelog/pct-breaking}) are far outnumbered by the breaking changes our \api{} analysis finds~(\getfieldpercent{semantic/pct-pairs-breaking}), leaving downstream consumers with undocumented compatibility risk.
   Of the packages that ever carried a detected breaking \api{} change, \getfieldpercent{tests/pct-break-no-test} have no test suite in their latest version, so such changes surface in neither the changelog nor a test that would document it for downstream consumers.
\end{finding}

\subsection{Use of R~Language Features} \label{subsec:findings-r-features}

Inspired by prior work on R~code styles~\cite{ref:journals/rjour/YenCC22}, we analyze the use of all syntactic features introduced since R~1.0.0. We manually extracted all syntactic and \api{}-level changes from the R releases alongside their version changelogs, focusing on newly introduced functions, operators, and syntax constructs. We supported this analysis with flowR~\cite{ref:10.1145/3763087}, and a second author spot-checked the results. We detect function-level features via the call graph and syntactic changes via flowR's AST.

\subsubsection{Language Feature Usage}\label{sec:lang-feature-usage}

The most used new R~language feature across the latest package versions is the namespace access operator \doublecolon{} (in \getfieldpercentapprox{lang-features/ns-access-usage-pkgs-pct} of all packages), followed by \texttt{paste0} (in \getfieldpercentapprox{lang-features/paste0-usage-pkgs-pct}), identifiers with underscores (in \getfieldpercentapprox{lang-features/underscore-id-usage-pkgs-pct}), and identifiers surrounded by backticks (in \getfieldpercentapprox{lang-features/backticks-usage-pkgs-pct}).
For the more recent R~versions 3.x and~4.x, the most used features are the pipe~\texttt{|>} operator (in \getfieldpercentapprox{lang-features/|>-usage-pkgs-pct} of packages) and \texttt{anyNA} (in \getfieldpercentapprox{lang-features/anyNA-usage-pkgs-pct}).
Generally, language features introduced by R~versions 1.x or~2.x are much more prevalent across packages (in \getfieldpercentapprox{lang-features/version-1.x-feature-usage-pkgs-pct} and \getfieldpercentapprox{lang-features/version-2.x-feature-usage-pkgs-pct} of packages) compared to features introduced by newer R~versions 3.x or~4.x (in \getfieldpercentapprox{lang-features/version-3.x-feature-usage-pkgs-pct} and \getfieldpercentapprox{lang-features/version-4.x-feature-usage-pkgs-pct}).

In total, \getfieldnum{lang-features/unused-features-count}~language features introduced since R~1.1.0 are not used by any current package release. We manually verified these features, and only \getfieldnum{lang-features/version-4.x-unused-features-count} of them were introduced with R~4.x, so most are not simply too new to have been adopted.
Features that had been used in the past include \texttt{Sys.putenv} and \texttt{La.eigen}, both now defunct, illustrating how \cran{}'s deprecation policy actively prunes the feature set over time.

\subsubsection{Adoption of Language Features}\label{sec:lang-feature-adoption}

\begin{figure}
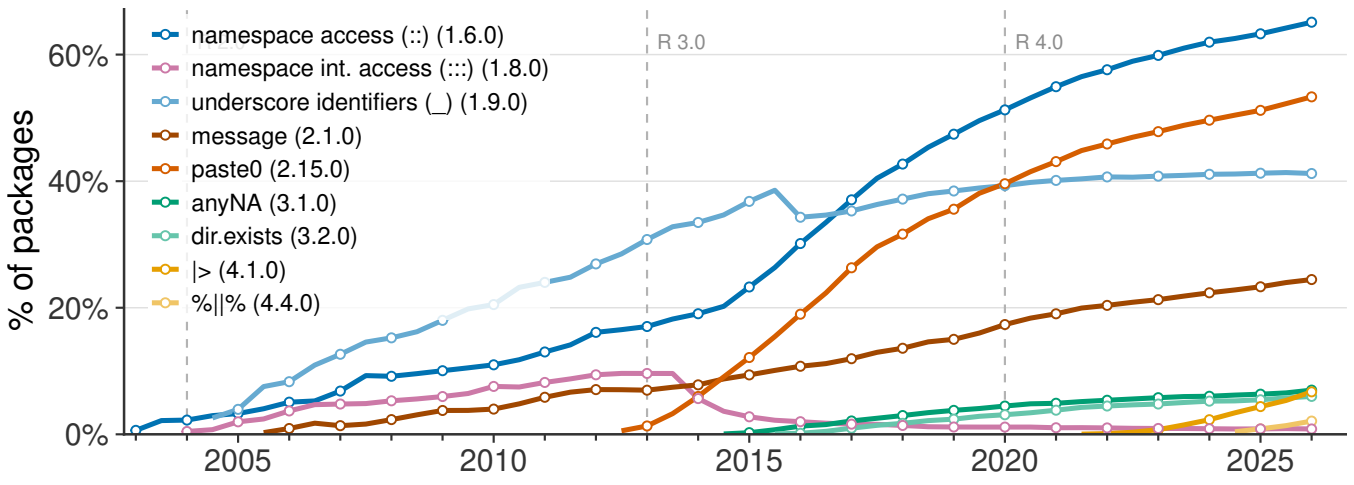

   \centering
   \getfieldimage[width=\linewidth]{figures/lang-features-over-time}
   \caption{Usage of selected R language features over time.}\label{fig:lang-features-time}
\end{figure}

\cref{fig:lang-features-time} shows how many packages use the two most used new language features per major R~version alongside the internal namespace access operator~\triplecolon{} as an example of a feature in steep decline.
Namespace access via \doublecolon{} and \texttt{paste0} rose sharply in use between 2013 and 2015, while identifiers with underscores and the \texttt{message} function gained adoption more gradually.
Because R~versions 3.x added fewer new syntactic language features, feature usage from those versions increases only very gently over time.
Although the pipe \texttt{|>} operator is a relatively new syntax element in~R, it has risen quickly in use, likely because the \href{https://web.archive.org/web/20250101000000/https://cran.r-project.org/web/packages/magrittr/index.html}{\textit{magrittr}} pipe \texttt{\%>\%}~\cite{ref:magrittr22} was already very popular before that, establishing a simple, functional way to compose data transformations.
Similarly, the usage of the null coalescing operator \nullcoalesce{} introduced in~4.4.0 starts to see increased use, likely because the \rpkg{rlang}~package had provided an equivalent for years before it entered the language, lowering the adoption barrier for the native version.

After the internal namespace access operator \triplecolon{} has been discouraged by \cran{} in mid 2013~\cite{ref:cran-policy}, its usage has strongly decreased to just \getfieldpercentapprox{lang-features/ns-int-acc-usage-pkgs-pct} of all packages in the latest versions.

\subsubsection{Feature Migration in Old and New Packages}\label{sec:lang-feature-migration}

\begin{figure}
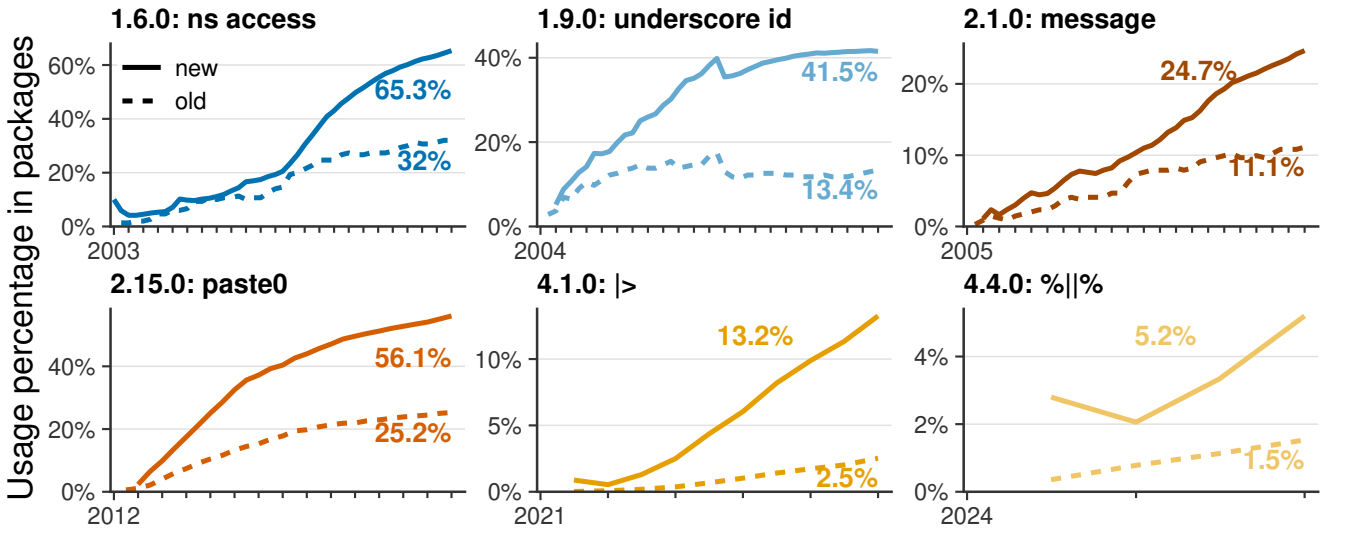

   \centering
   \getfieldimage[width=\linewidth]{figures/lang-feature-migration-over-time}
   \caption{Feature adoption in \textit{old} vs. \textit{new} packages.}
   \label{fig:lang-feature-migration}
\end{figure}

\cref{fig:lang-feature-migration} shows the usage percentage of some of the most used new language features, separated into packages that existed before (\textit{old}) and those that were published after (\textit{new}) the feature release.
Across all versions, established packages adopt new features at a much lower rate than newly published packages. Hence, language features rarely get back-ported once a package is established.
Particularly, features introduced in 4.x are rarely adopted by packages that pre-date them.
In contrast, new packages adopt \nullcoalesce{} from their first version rather than migrating, so its share in new packages does not start at~\qty{0}{\percent}. 

\subsubsection{Object-Oriented Systems and Function Attributes}\label{sec:oop-attributes}

Besides language features, we tag every package function with semantic attributes covering object-oriented system use and security-relevant behavior.
In contrast to many other languages with support for object-oriented programming~(\oop), R~supports various, only partially interoperable, \oop{} systems, including \ooSthree{}, \ooSfour{}, \ooRsix{}, and the newer \ooSseven{}~\cite{ref:Wickham2019AdvancedR}.

\ooSthree{}~dominates (\getfieldpercentapprox{function-attributes/s3-oop-usage-pkgs-pct} of packages), well ahead of \ooSfour{}~(\getfieldpercentapprox{function-attributes/s4-oop-usage-pkgs-pct}), while \ooRsix{} and the newer \ooSseven{} have not yet seen wide adoption.
Given that these \oop{} systems tend to rely on non-standard evaluation~(\nse) semantics, we also track this and identify potentially problematic uses of \nse{} in \getfieldpercent{function-attributes/non-standard-eval-functions-pkgs-pct}~of packages.
These attributes are also used as additional signals in our call-graph and security analyses~(\cref{sec:security-calls}).

\begin{finding}\label{find:feature-adoption}
   For evolvability, the ecosystem is conservative at the language level, as the adoption of new R~language features is slow. R~features of 1.x and~2.x appear in \getfieldpercentapprox{lang-features/version-1.x-feature-usage-pkgs-pct} and \getfieldpercentapprox{lang-features/version-2.x-feature-usage-pkgs-pct} of packages, while 3.x and~4.x features reach only~\getfieldpercentapprox{lang-features/version-3.x-feature-usage-pkgs-pct} and~\getfieldpercentapprox{lang-features/version-4.x-feature-usage-pkgs-pct}. Established packages rarely back-port new features.
The exception is \cran{}'s policy. When \cran{} actively discourages a feature (e.g.,~\triplecolon{}), adoption reverses quickly and ecosystem-wide, indicating a stable, conservative culture that tries to follow the guidance of the review process.
   Even though R supports many \oop{} systems, \ooSthree{}~dominates, ahead of \ooSfour{}, while \ooRsix{} and \ooSseven{}~are rarely used.
\end{finding}

\subsection{Call Graph Structure and Patterns} \label{subsec:findings-graphs-io}

We analyze all \getfieldnumapprox{files-out/count:function-calls}~static call sites of all versions. By building a transitive, version-aware call graph, we can identify the ecosystem's structural properties and how they evolve.
Most packages are compact and shallowly connected, while a few hub packages concentrate inbound and security-sensitive calls.

\subsubsection{Complexity and Structural Metrics}\label{sec:call-complexity}

The median package defines \getfieldnum{sizes-current/df-fdefs-median}~functions and contains \getfieldnum{sizes-current/df-calls-median}~static call sites. However, the distribution is highly skewed. A small number of packages with thousands of functions and tens of thousands of call sites pull the mean (\getfieldnum{sizes-current/df-fdefs-mean} definitions and \getfieldnum{sizes-current/df-calls-mean} calls) well above the median, while the majority consist of a compact set of functions. At the function level, the mean out-degree (direct outgoing calls per function) is \getfieldnum{semantic/fn-mean-ncalls-latest}, with more complex functions calling more distinct callees~(cf. \cref{sec:code-complexity}), indicating that branching and fan-out grow together rather than functions acting as self-contained units.

\subsubsection{Cohesion, Coupling, and Transitive Reach}\label{sec:coupling}
Reconstructing the \emph{transitive} intra-package call graph by following call edges from each function to every function it reaches within its own package, shows that the ecosystem's compactness extends to call depth.
In the median package the longest call chain runs only \getfieldnum{graph/depth-max-median} calls deep, \getfieldnum{graph/depth-max-p95} at the 95th percentile, so even large packages stay shallow.

Cohesion is similarly modest. In the median package only \getfieldpercent{graph/cohesion-connected-median} of functions are connected to the larger call graph at all. The rest are independently invoked helpers, reflecting R's script-like style. Coupling, in contrast, points outward.
In the median package, \getfieldpercent{graph/coupling-cross-share-median} of the call sites cross a package boundary, delegating behavior to a shared infrastructure layer.
A fault or compromise in one of these hubs therefore propagates through thousands of dependents. 

\subsubsection{Security-Sensitive Calls}\label{sec:security-calls}

The call graph analysis also exposes two security-relevant patterns that matter especially in data science, where packages routinely read, transform, and write either sensitive data, which is often subject to privacy regulations, or proprietary data, which is often subject to intellectual-property restrictions.
First, dynamic and system-level calls (e.g., \rfun{base}{eval}{eval} and \rfun{base}{system}{system}~\cite{ref:Wickham2019AdvancedR}) limit what any static analyzer can certify. A package that passes \enquote{R CMD check} may still generate code or shell out to read and exfiltrate data at runtime, silently undermining the reproducibility an analysis rests on. An unguarded use of such calls, for example, in a Shiny app, can allow data exfiltration or code execution, affecting everyone using the app. While \cran{}'s human-review gate guards against malicious attacks, given that its reviewers are usually domain experts rather than security specialists, \cran{} is potentially open to the same supply-chain vulnerabilities as other package ecosystems, including stolen package maintainer identities.

Around \getfieldpercentapproxof{security/n-pkgs-eval}{files-out/count:package-meta.json} of packages use \rfun{base}{eval}{eval}, which allows for the dynamic execution of arbitrary code in their latest version, and \getfieldpercentapproxof{security/n-pkgs-any}{files-out/count:package-meta.json}~of packages carry at least one call to any of the security-sensitive functions which we collected from manually reviewing the R~sources, as well as from discussions with R~experts.
The distribution is highly skewed and concentrated in highly complex packages, which complements the security analyses of Python packages~\cite{ref:journals/ese/AlfadelCS23,ref:conf/pst/RuohonenHR21}.

\begin{figure}
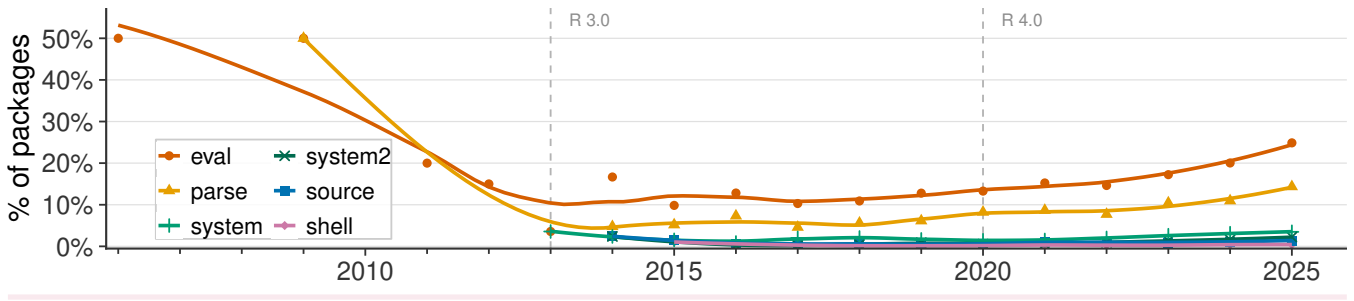

   \centering
   \getfieldimage[width=\linewidth]{figures/security-sensitive-calls}
   \caption{Security-sensitive call types per year.}
   \label{fig:security-sensitive-calls}
\end{figure}

\Cref{fig:security-sensitive-calls} shows how the prevalence of most tracked security-sensitive call types has grown over time, with \rfun{base}{eval}{eval} dominating throughout. The concentration is even more pronounced among the most popular packages: \getfieldpercent{security/pct-pkgs-any-top100} of the 100 most downloaded packages carry at least one security-sensitive call, compared to \getfieldpercentapprox{security/pct-pkgs-any} across all packages.
Some of these reflect deliberate and benign abstractions. Packages such as \href{https://web.archive.org/web/20240222074232/https://cran.r-project.org/web/packages/gert/index.html}{\textit{gert}} or \href{https://web.archive.org/web/20240229015859/http://cran.r-project.org/web/packages/git2r/index.html}{\textit{git2r}} provide idiomatic R interfaces to system-level tools such as Git. The risk may be further amplified by \llm{}-assisted code generation. 
Packages such as \href{https://web.archive.org/web/20250111141118/https://cran.r-project.org/web/packages/ellmer/index.html}{\textit{ellmer}} allow \llm s to invoke arbitrary R~code within a session. Only \getfieldnum{ai/n-pkgs-disclosing}~packages (\getfieldpercent{ai/pct-pkgs-disclosing} of all) self-disclose \llm{} involvement in their metadata. 

\begin{finding}\label{find:callgraph-concentration}
   For quality and evolvability, across \getfieldnumapprox{files-out/count:function-calls}~static call sites, \cran{}'s call graphs are shallow (median max depth: \getfieldnum{graph/depth-max-median}~calls), with most packages compact and loosely cohesive. Yet a few packages concentrate function counts, call density, and security-sensitive calls (which affect \getfieldpercent{security/pct-pkgs-any-top100} in the top-100), compounded by the \getfieldnumapprox{semantic/n-functions-sig}~breaking signature changes and \getfieldnumapprox{semantic/n-functions-removed}~function removals our \api{} analysis detects.
   Cross-package coupling is asymmetric: a handful of infrastructure packages absorb the majority of inbound calls, so a fault in one hub can propagate to its dependents.
\end{finding}

\subsection{Community and Author Evolution} \label{subsec:findings-developer-author}

Despite a growing contributor base, \cran{}'s maintenance stays concentrated in a small active core that sustains the high-impact packages most R~users depend on.
Prior work~\cite{ref:conf/splc/PlakidasSSIZ16,ref:journals/jss/PlakidasSZ17,ref:journals/pacmse/FanZSL25} identified a small active contributor base. We build on these results and quantify the risk with a download-weighted truck factor and extend the analysis to the community composition.

\begin{figure}
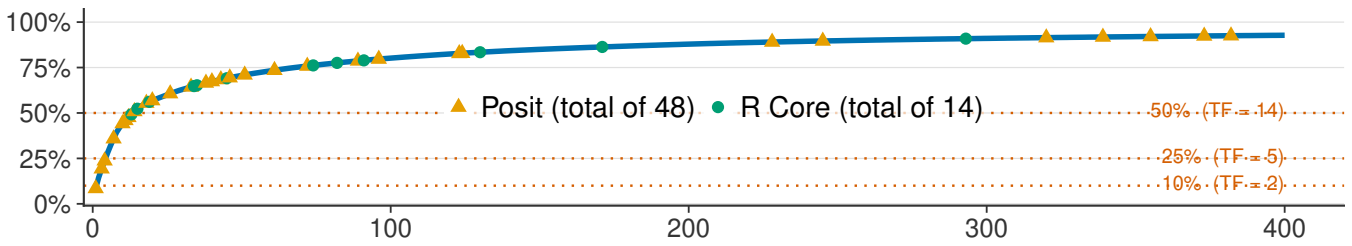

   \centering
   \getfieldimage[width=\linewidth]{figures/authors-overview}
   \caption[Download-weighted truck factor.]{Cumulative download share of the top-\(N\) maintainers.}
   \label{fig:authors-overview}
\end{figure}

\subsubsection{Maintainer Concentration and Churn}\label{sec:maintainer-concentration}

The ecosystem is maintained by \getfieldnum{authors/n-unique-maintainers}~unique maintainer identities (identified by their e-mail address, so a changed address counts twice), each responsible for an unequal share of packages.
A large majority of maintainers (\getfieldpercent{authors/pct-single-maintainer}) maintain exactly one package, while the top ten cover \getfieldpercentapprox{authors/pct-pkgs-top10-maintainers} of all packages and the top fifty cover \getfieldpercentapprox{authors/pct-pkgs-top50-maintainers}. This strongly skewed distribution is consistent with the prior work~\cite{ref:conf/csmr/GermanAH13,ref:journals/pone/HuangL26}.

Our \emph{download-weighted truck factor}, which adapts the truck factor of~\citeauthor{ref:conf/iwpc/AvelinoPHV16}~\cite{ref:conf/iwpc/AvelinoPHV16}, considers the fewest maintainers whose departure would account for a given share of total downloads and stands at \getfieldnum{authors/truck-factor-50pct}~for the \qty{50}{\percent} threshold (\getfieldnum{authors/truck-factor-25pct}~for \qty{25}{\percent}), as shown in \cref{fig:authors-overview}.
This count includes current and former \positpbc{} (formerly~RStudio) and R~Core affiliates.
Their departure would orphan the data-analysis packages most R~users rely on daily---packages such as \rpkg{ggplot2} and \rpkg{dplyr}. 

Maintainer turnover, whenever a package's registered maintainer changes across releases, has affected \getfieldpercent{authors/pct-ever-changed-maintainer} of packages at least once.
The number of active maintainers has grown steadily through first-time contributors, yet the packages-per-maintainer ratio has also risen. The maintainer pool is therefore not expanding as fast as the package ecosystem.
A small long-tenured group sustains this activity, with \getfieldnum{authors/n-long-active-maintainers}~maintainers (\getfieldpercent{authors/pct-long-active-maintainers}) active for ten or more years against a median span of just \getfieldnum{authors/median-active-years}~years.
Packages list a median of \getfieldnum{authors/median-n-authors}~authors, and ORCID identifiers now appear on \getfieldpercent{authors/pct-orcid-latest} of current packages.

This concentration extends beyond the package maintainer pool to \cran{}'s own governance infrastructure.
R's Core Team, which holds write access to R's source, comprises \num{19}~members~\cite{ref:r-contributors}, yet its responsibilities are sharply partitioned, with individual members owning each platform part like the quality-assurance pipeline.
The \cran{} team itself lists \num{9}~members~\cite{ref:cran-team}, of which only \(3\)--\(4\) are responsible for processing all incoming submissions.
In practice the operational backbone of \cran{}, the submission gateway, source archive, and the bulk of cross-platform QA, rests on just a couple of volunteers~\cite{ref:cran-team}, whose departure would not merely orphan packages but orphan the platform the R~ecosystem relies upon.

\subsubsection{Organizational Composition}\label{sec:organizations}

Analyzing the e-mail domains of current-snapshot maintainers reveals that the \cran{} community is dominated by individual contributors using personal addresses, but with a clearly visible organizational layer.
A substantial fraction of maintainers register under organizational domains, concentrated in a handful of companies: the most prominent is \getfield{authors/top-org-name-1} with \getfieldnum{authors/n-pkgs-top-org-1}~packages, followed by \getfield{authors/top-org-name-2} with \getfieldnum{authors/n-pkgs-top-org-2}~packages.
\getfield{authors/top-org-name-1} accounts for a disproportionate share of the most heavily downloaded packages covering \getfieldpercent{authors/pct-dl-posit} of all downloads, with packages from the \rpkg{tidyverse}, as well as related staples of the data-analysis workflow maintained under corporate employment. This echoes the reliance on few core developers in the Rust ecosystem~\cite{ref:journals/pacmse/FanZSL25} and the company dominance in OpenStack~\cite{ref:conf/sigsoft/ZhangSLZ22}. These \getfieldnum{authors/truck-factor-50pct}~maintainers belong to \getfieldnum{authors/elephant-factor-50pct}~organizations (by e-mail domain) and \getfieldnum{authors/elephant-factor-n-personal}~personal addresses.

\subsubsection{Documentation and Discoverability}\label{sec:documentation}

The packages in the R ecosystem tend to be well documented.
Function-level documentation is mandated for every exported symbol and follows the standard \Rd{}~format~\cite{ref:cran-policy}. Moreover, packages with vignettes ship on average \getfieldnum{sizes-current/vignettes-count-mean} (median: \getfieldnum{sizes-current/vignettes-count-median}, cf.~\cref{sec:testing}) that contain long-form narrative documentation, guiding users through typical workflows and providing runnable examples.

To support the discoverability of packages, each package can additionally ship machine-readable citation metadata via \rfun{utils}{citation}{citation} that allows researchers to cite the package in publications. Next to these standardized citations, \getfieldnum{downloads/n-distinct-task-views}~volunteer-edited \textit{Task Views}\footurl{https://web.archive.org/web/20260415113320/https://cran.r-project.org/web/views/}{https://cran.r-project.org/web/views/}{2026-04-15} group packages by domain and help researchers find packages by topic, mapping \getfieldpercent{downloads/pct-pkgs-in-task-views} of all packages to at least one Task View. With the \href{https://journal.r-project.org/}{R~Journal}, the \href{https://www.r-consortium.org/}{R~Consortium}, and the \href{https://www.r-project.org/foundation/}{R~Foundation}, the ecosystem also has a broad set of community-maintained communication channels, including a dedicated peer-reviewed and open-access journal.

\begin{finding}\label{find:maintainer-concentration}
   Sustainability is at risk, as just \getfieldnum{authors/truck-factor-50pct}~maintainers account for half of all \cran{} downloads, with \positpbc{} dominating the most downloaded packages.
   At the infrastructure level this is even more acute. Despite \num{19}~R~Core members and \num{9}~\cran{} team members, submission processing and cross-platform QA effectively rest on just a couple of individuals.
   Discoverability, however, is well established. \getfieldpercentapprox{doc/pct-fully-documented} of packages are fully documented, the \Rd{} format is mandated for all exports, and \getfieldnum{downloads/n-distinct-task-views}~volunteer-curated Task Views provide an entry point for new users.
\end{finding}
 \section{Discussion}\label{sec:discussion}

Our findings address the three research questions across \cran{}'s \getfield{history/year-span}-year release history.
We find that \cran{}'s governance is effective at what it was designed for, yet misses the class of failures that determine whether data analyses built on top of the ecosystem remain secure and reproducible.
Breaking \api{} changes far outnumber disclosed ones, and just over half of the packages with a breaking change have no tests that would at least document them. Dependency graphs grow deeper while version constraints decline, and the maintenance backbone resolves to just a couple of individuals. We discussed the study and its results with members of R~Core and the \cran{} team, with developers at Posit, and at the useR! conference. Their feedback partially shaped our recommendations. 

\subsection{\texorpdfstring{\Cref{rq:change}}{RQ1}: How the R~Ecosystem Has Changed}\label{sec:discussion-rq1}

Over almost three decades, \cran{} has grown to \getfieldnumapprox{files-out/count:package-meta.json}~packages and \getfieldnumapprox{files-out/count:version-meta.json}~versions, with a steady stream of new packages and package updates. Among recently published packages, we find no evidence of any \llm{}-driven shifts or any significant increase in the syntactic or semantic complexity~(\cref{find:scale-stability}).
The one real structural shift is in the dependency graph.
Its mean transitive count climbs every year~(cf.~\cref{fig:dep-count-time}), and every added edge is another path along which a broken upstream release can cascade~(\cref{find:versioning-risk}).

The clearest improvement is in R's versioning discipline. A growing share of releases meets the syntactic \semver{} specification~(\(\getfieldpvalsig{semver/trend-strict-pval}, \getfieldrsq{semver/trend-strict-r2}\)), although \cran{} does not prescribe it.
Yet, version constraints are eroding. The share of releases constraining their declared dependencies falls steadily~(\(\getfieldpvalsig{semver/trend-constr-pval}, \getfieldrsq{semver/trend-constr-r2}\)), leaving more of the dependency graph unconstrained. An installation today may pull different transitive versions next month.

\begin{takeaway}\label{tk:deps}
\cran{} should warn about unconstrained dependencies at submission time~(\cref{find:versioning-risk}), for example with an \enquote{R CMD check} note. Even flagging them in the package index would make the risk visible without forcing a workflow change. This is compatible with \cran{}'s snapshot consistency, as it asks neither for pinning nor for semantic versioning. 
Still, users relying on \cran{} packages for reproducible analyses need to lock all dependencies. \end{takeaway}

Language feature adoption follows the same pattern of a slow, conservative change. Constructs from the earlier releases R~1.x and~2.x still dominate, and the native pipe~\texttt{|>}, introduced in~4.1.0, appears in far fewer packages than syntax that has had fifteen or more years to diffuse through the ecosystem~(\cref{find:feature-adoption}).
This also reflects a maturity of the R~language itself, where the core language has stabilized and new features are introduced to fill smaller and more specific gaps rather than to replace existing constructs.

\begin{takeaway}\label{tk:rcore}
R~Core should consider establishing more rigorous policies on reproducibility and security, for example by pairing a policy statement with an \enquote{R CMD check} note. The \triplecolon{} case shows how quickly deprecation can shift ecosystem behavior when the community is aligned~(\cref{find:feature-adoption}), as the policy discourages \triplecolon{}~\cite{ref:cran-policy} and \enquote{R CMD check} automatically reports it. The same mechanism could discourage unguarded security-sensitive calls in hub packages~(\cref{find:callgraph-concentration}).
\end{takeaway}

\subsection{\texorpdfstring{\Cref{rq:health}}{RQ2}: The Health of the R~Ecosystem}\label{sec:discussion-rq2}

Against the four criteria introduced in~\cref{sec:introduction}, \cran{} is strongest in discoverability while its weaknesses in sustainability, quality, and evolvability accumulate silently.

\begin{takeaway}\label{tk:rq2}
For sustainability, \cran{} could ask its most downloaded packages to name a second contact, as the departure of \getfieldnum{authors/truck-factor-50pct} maintainers would orphan half of all downloads~(\cref{find:maintainer-concentration,find:scale-stability}), while its policy requires only a single designated maintainer~\cite{ref:cran-policy}. For quality, it should surface untested breaking releases~(\cref{find:incremental-undisclosed,find:callgraph-concentration}), as \getfieldpercent{semantic/pct-pairs-breaking} of release pairs break the \api{} while only \getfieldpercent{changelog/pct-breaking} of releases report one. The reverse dependency checks that its policy already asks maintainers to perform~\cite{ref:cran-policy} could report removed or changed exported signatures. For evolvability, it should flag unconstrained dependencies~(\cref{find:versioning-risk}), as only \getfieldpercent{deps/guard-at-least-pct} of dependencies carry a version bound. A check note could prompt maintainers to add one. Discoverability is already the strongest dimension~(\cref{find:maintainer-concentration}).
\end{takeaway}

\subsubsection*{Sustainability}

\cran{}'s \getfieldnumapprox{authors/n-unique-maintainers}~maintainers carry its \getfieldnumapprox{authors/n-packages-snapshot}~packages very unequally.
By our download-weighted truck factor, the departure of just \getfieldnum{authors/truck-factor-50pct} of them would orphan packages accounting for half of all recorded \cran{} downloads~(\cref{find:maintainer-concentration}).
Corporate backing concentrates this risk further but also provides a potential lever for mitigation and financial support for maintainers~(\cref{find:maintainer-concentration}). 

\subsubsection*{Quality}

Over half of the packages with a breaking change have no test suite~(\cref{find:incremental-undisclosed}), leaving downstream users no automated signal to catch regressions.
This is, at least partially, a structural gap. Most maintainers are domain experts and consider themselves to be self-taught rather than trained software engineers~\cite{ref:conf/wcre/0001WD18}. That is precisely why a \cran{}-level check for untested breaking releases would have more impact than in ecosystems where testing culture already exists. This is also a genuine opportunity for SE~researchers to engage and support the R~community~\cite{ref:Vidoni021}.

\subsubsection*{Evolvability}

Undisclosed breaking changes far outnumber disclosed ones across patch and minor releases, while fewer releases constrain their dependencies~(\cref{find:incremental-undisclosed,find:versioning-risk}).
That gap drives silent breakage in an ecosystem where dependency graphs deepen and constraints erode.
The risk is amplified by coupling: deepening transitive dependency graphs mean a single undisclosed breaking change could cascade silently to transitive dependents, with no constraint to stop it~(\cref{find:callgraph-concentration}).

\subsubsection*{Discoverability}

Discoverability is \cran{}'s strongest dimension. The majority of packages are fully documented~(\cref{sec:documentation}), the median ships \getfieldnum{sizes-current/vignettes-count-median} vignettes, and volunteer-curated Task Views sort packages by topic.
\cran{} packages can also ship machine-readable citation metadata supporting reproducible scientific attribution in a way few other ecosystems offer.
Beyond the mandated \Rd{} documentation of exports, none of these signals are required, so niche or poorly maintained packages are the most likely to omit them.

\begin{takeaway}\label{tk:review}
\cran{}'s human review is a strength, but is also very expensive. Yet, the most damaging patterns stay silent (\cref{find:incremental-undisclosed,find:versioning-risk,find:callgraph-concentration}). \cran{} should provide transitive dependency overviews in the package index, such as transitive and reverse dependency counts, so users can see the risk of problems cascading through the graph.
\end{takeaway}
\subsection{\texorpdfstring{\Cref{rq:differ}}{RQ3}: How \texorpdfstring{\cran{}}{CRAN} Differs from Other Ecosystems}\label{sec:discussion-rq3}

\cran{} is different because it combines human review with strict archival policies at this scale, whereas \npm{}, \pypi{}, and many other ecosystems accept packages without a human review at submission. We see this as a different model of control and trust, and human review also misses problems~(\cref{find:versioning-risk,find:incremental-undisclosed,find:callgraph-concentration}).
Still, it raises the bar for overt manipulation. Malicious package campaigns, documented in \pypi{} and other self-service registries~\cite{ref:conf/kbse/GuoXLHFL23}, require fooling a human reviewer in \cran{} rather than just bypassing automated checks. Yet, with \cran{} tending to review established packages less intensively,\footurl{http://web.archive.org/web/20260113101631/https://llrs.dev/post/2021/01/31/cran-review/}{llrs.dev/post/2021/01/31/cran-review}{2026-01-13} problems cannot be ruled out. 

\cran{} is one of the smaller ecosystems~\cite{ref:journals/ese/DecanMG19}. The concentration in \cref{find:maintainer-concentration} resembles the reliance on few core developers in Rust~\cite{ref:journals/pacmse/FanZSL25} and on companies in OpenStack~\cite{ref:conf/sigsoft/ZhangSLZ22}.
Table~\ref{tab:related-findings} relates each finding of \cref{rq:change,rq:health} to prior work in R and in other ecosystems by trend, as prior studies used other metrics. The full table is in the research package~\cite{ref:rep-package}.

\begin{table}[t]
\caption{Our findings compared with prior work on R and other ecosystems.}
\label{tab:related-findings}
\centering\scriptsize\setlength\tabcolsep{2pt}\renewcommand\arraystretch{1.05}\aboverulesep1pt\belowrulesep1pt

\begin{tabular}{@{}>{\raggedright\arraybackslash}p{31pt}>{\raggedright\arraybackslash}p{40pt}>{\raggedright\arraybackslash}p{46pt}>{\raggedright\arraybackslash}p{123pt}@{}}
\toprule
\textbf{Finding} & \textbf{Confirms} & \textbf{New} & \textbf{Refutes or contextualizes}\\\midrule
      \cref{find:scale-stability} & growth~\cite{ref:conf/splc/PlakidasSSIZ16,ref:journals/ajs/Hornik12}; median size~\cite{ref:conf/csmr/GermanAH13}; rise of updates~\cite{ref:journals/smr/CantallopsSBA20}; update share~\cite{ref:journals/ese/DecanMG19} & linear growth since 2016, stable semantic complexity of packages & \textbf{R:} \emph{refutes} stable size of individual packages~\cite{ref:conf/csmr/GermanAH13} and forced updates~\cite{ref:journals/ese/DecanMG19}; growth slowed from exponential to linear~\cite{ref:journals/ese/DecanMG19,ref:journals/ajs/Hornik12}; code metrics of one snapshot~\cite{ref:conf/sew/VoulgaropoulouSA12}\par\textbf{Other:} one of the smallest, oldest of 7, update share fairly high, linear or exponential growth~\cite{ref:journals/ese/DecanMG19}\\\midrule
      \cref{find:versioning-risk} & dependency growth~\cite{ref:journals/ese/DecanMG19,ref:journals/smr/CantallopsSBA20,ref:journals/bioscience/DallasB25}; npm, Ruby~\cite{ref:conf/msr/KikasGDP17} & SemVer and bound trends, API-level break rates of minor and patch releases & \textbf{R:} network structure~\cite{ref:journals/jss/CantallopsAB20}; dependency versioning~\cite{ref:journals/rjour/Ooms13}; constraints~\cite{ref:conf/wcre/DecanMC17}; break policies~\cite{ref:conf/sigsoft/BogartKHT16}\par\textbf{Other:} SemVer in four ecosystems~\cite{ref:journals/tse/DecanM21}; constraints in 17 package managers~\cite{ref:conf/msr/0001PSTB19}; non-major breaks in Go, Maven~\cite{ref:conf/kbse/LiWFZ23,ref:journals/ese/OchoaDFV22,ref:journals/jss/RaemaekersDV17}\\\midrule
      \cref{find:incremental-undisclosed} & -- & API vs.\ changelog breaks, untested breaks, uncalled functions, code-smell trend & \textbf{R:} break values~\cite{ref:conf/sigsoft/BogartKHT16}; test quality~\cite{ref:conf/icse/Vidoni21}; style trends, idioms, research code~\cite{ref:journals/rjour/YenCC22,ref:conf/msr/SihlerPSTDD24,ref:journals/corr/abs-2103-12793}\par\textbf{Other:} Maven breaks beyond SemVer~\cite{ref:journals/ese/OchoaDFV22}; documented npm breaks~\cite{ref:journals/tosem/KongLBL25}; unused Maven dependencies~\cite{ref:journals/ese/Soto-ValeroHMB21}; Java code smells~\cite{ref:conf/iwpc/MarcilioBMCL019}\\\midrule
      \cref{find:feature-adoption} & -- & feature adoption since R~1.0, deprecated calls, \cran{} policy effect & \textbf{R:} uptake of \enquote{\texttt{=}}~\cite{ref:journals/rjour/YenCC22}; check workarounds~\cite{ref:conf/iwpc/KumarIV22}\par\textbf{Other:} Java feature adoption~\cite{ref:conf/icse/0001RNN14}; PyPI deprecation~\cite{ref:conf/icse/ZhongHWYYH25}\\\midrule
      \cref{find:callgraph-concentration} & \texttt{eval} share~\cite{ref:journals/pacmpl/GoelDKKV21} & call-graph hubs, trend of security-sensitive calls & \textbf{R:} scale-free network~\cite{ref:journals/jss/CantallopsAB20}; small old reuse core~\cite{ref:journals/jss/PlakidasSZ17}\par\textbf{Other:} npm, Ruby hubs~\cite{ref:conf/msr/KikasGDP17}; npm call-graph prototype~\cite{ref:conf/icse/HejderupDG18}; PyPI Bandit~\cite{ref:conf/pst/RuohonenHR21}\\\midrule
      \cref{find:maintainer-concentration} & small core, single-package majority~\cite{ref:conf/splc/PlakidasSSIZ16,ref:journals/jss/PlakidasSZ17} & download-weighted truck factor, Posit share of downloads & \textbf{Other:} Rust single core developers~\cite{ref:journals/pacmse/FanZSL25}; GitHub truck factors~\cite{ref:conf/iwpc/AvelinoPHV16}; OpenStack~\cite{ref:conf/sigsoft/ZhangSLZ22}\\
\bottomrule
\end{tabular}

\end{table}

The frequency of breaking changes in minor and patch releases~(\cref{find:versioning-risk}) is not a \cran{} peculiarity.
Maven~\cite{ref:journals/jss/RaemaekersDV17,ref:journals/jss/KeshaniVP23} and other ecosystems show the same pattern of undisclosed breaking changes in non-major releases~\cite{ref:journals/ese/JayasuriyaOHTDB25}.
What distinguishes \cran{} is that its human-review gate already requires human judgment at submission, so \api{} checks could be added there without any bigger change, giving it a degree of control self-service registries have not chosen to exercise.
\cran{} already archives packages over a failed \enquote{R CMD check}, and the same machinery could flag untested breaking releases or unconstrained dependencies. As most R~developers are domain experts rather than trained software engineers~\cite{ref:conf/wcre/0001WD18}, SE~researchers can help with testing and changelog discipline~\cite{ref:Vidoni021}.

\begin{takeaway}\label{tk:operators}
Package-registry operators should flag unconstrained dependencies at publication, require a minimal test file, and surface breaking-change statistics in their indexes~(\cref{find:versioning-risk,find:incremental-undisclosed}), as all three close the gap between what breaks and what gets declared without requiring central human review or expensive volunteer infrastructure.
\end{takeaway}

\needspace{3.5\baselineskip}
\subsection{Threats to Validity}\label{sec:threats}

Concerning \emph{construct validity}, our metrics are static proxies, so R's dynamic features like dynamic scoping, lazy evaluation, and run-time function manipulation~\cite{ref:conf/ecoop/MorandatHOV12} keep our language-feature, call-graph, and uncalled-function figures conservative.
Our download counts come from a single \cran{} mirror. Even though it is considered the largest mirror, we are still approximating adoption rather than the total usage.

Both our security-sensitive call classification~\cite{ref:conf/pst/RuohonenHR21,ref:journals/ese/AlfadelCS23} and our deprecated-call detection rely on manually curated lists. Equivalent functionality in native code or via unlisted mechanisms falls outside our static analysis, making both figures~(\cref{sec:security-calls,sec:deprecated-calls}) conservative lower bounds. Likewise, some \oop{} systems like \ooSseven{} register methods through a functional interface, making their dispatch harder to resolve statically. The adoption figures~(\cref{sec:oop-attributes}) may therefore be underestimates which we compensated for by manual spot-checks. With regard to \emph{internal validity}, our longitudinal claims rest on per-release snapshots, and all reported trends reflect correlation rather than causation. Concerning \emph{external validity}, we analyze only \cran{} and not other packages which are, for example, only available on GitHub. Hence, our findings will likely not transfer to other R~channels or to ecosystems with different governance, such as \npm{} or \pypi{}.
Finally, for \emph{reliability}, we release our pipeline and all derived datasets~\cite{ref:rep-package}. 

 \section{Conclusion}\label{sec:conclusion}

We present a longitudinal analysis of the entire \cran{} ecosystem across its \getfield{history/year-span}-year history.
While prior metadata studies found a skewed concentration of maintenance and shallow dependency networks, our dataflow and call-graph analysis extends these results and reveals that breaking \api{} changes outnumber self-reported ones by more than \(8\times\), over half of the packages with breaking changes lack tests, and a small collection of hub packages concentrates security-sensitive calls. Overall, \cran{} is mostly stable in median package size and complexity, and well discoverable. Yet sustainability, quality, and evolvability are at least partially fragile, as few maintainers dominate and version constraints erode. 

\cran{}'s review could flag unconstrained dependencies and encourage tests for breaking releases without new infrastructure.

We see this analysis as a first step towards understanding the health of data science ecosystems. As a next step, we plan to extend our analysis to include research artifacts that depend on the \cran{} ecosystem, such as R~scripts and notebooks, to understand how the ecosystem's health affects the reproducibility and validity of research results.
Beyond this, we intend to integrate our findings into \cran{}'s package review process, and a cross-check against \pypi{} would indicate how much of what we observe is \cran{}-specific.
 \section*{Acknowledgment}
This work was supported by the German Research Foundation~(DFG), projects \href{https://gepris.dfg.de/gepris/projekt/504226141}{504226141} and \href{https://gepris.dfg.de/gepris/projekt/592763516}{592763516}. We thank Uwe Ligges for \cran{} database access, R~Core, the \cran{} team, and members of Posit for their feedback, and the reviewers.
 
\RemoveFromHook{para/begin}[tight]
\IEEEtriggeratref{62}
\bibliographystyle{IEEEtran}

\begin{thebibliography}{10}
\providecommand{\url}[1]{#1}
\csname url@samestyle\endcsname
\providecommand{\newblock}{\relax}
\providecommand{\bibinfo}[2]{#2}
\providecommand{\BIBentrySTDinterwordspacing}{\spaceskip=0pt\relax}
\providecommand{\BIBentryALTinterwordstretchfactor}{4}
\providecommand{\BIBentryALTinterwordspacing}{\spaceskip=\fontdimen2\font plus
\BIBentryALTinterwordstretchfactor\fontdimen3\font minus
  \fontdimen4\font\relax}
\providecommand{\BIBforeignlanguage}[2]{{\expandafter\ifx\csname l@#1\endcsname\relax
\typeout{** WARNING: IEEEtran.bst: No hyphenation pattern has been}\typeout{** loaded for the language `#1'. Using the pattern for}\typeout{** the default language instead.}\else
\language=\csname l@#1\endcsname
\fi
#2}}
\providecommand{\BIBdecl}{\relax}
\BIBdecl

\bibitem{ref:GiorgiCM022}
F.~M. Giorgi, C.~Ceraolo, and D.~Mercatelli, ``{The {R} Language: An Engine for
  Bioinformatics and Data Science},'' \emph{{Life}}, 2022, doi:
  \href{https://doi.org/10.3390/life12050648}{10.3390/life12050648}.

\bibitem{ref:conf/wcre/0001WD18}
G.~Pinto, I.~Wiese, and L.~F. Dias, ``{How Do Scientists Develop Scientific
  Software? An External Replication},'' in \emph{SANER}, 2018, pp. 582--591,
  doi:
  \href{https://doi.org/10.1109/SANER.2018.8330263}{10.1109/SANER.2018.8330263}.

\bibitem{ref:journals/smr/CantallopsSBA20}
M.~M. Cantallops, M.~Sicilia, E.~Garc{\'{\i}}a{-}Barriocanal, and
  S.~S{\'{a}}nchez{-}Alonso, ``{Evolution and Prospects of the Comprehensive
  {R} Archive Network ({CRAN}) Package Ecosystem},'' \emph{J. Softw.: Evol.
  Process}, vol.~32, 2020, doi:
  \href{https://doi.org/10.1002/SMR.2270}{10.1002/SMR.2270}.

\bibitem{ref:journals/infsof/Jansen14}
S.~Jansen, ``{Measuring the Health of Open Source Software Ecosystems: Beyond
  the Scope of Project Health},'' \emph{Inf. Softw. Technol.}, vol.~56, no.~11,
  pp. 1508--1519, 2014, doi:
  \href{https://doi.org/10.1016/J.INFSOF.2014.04.006}{10.1016/J.INFSOF.2014.04.006}.

\bibitem{ref:conf/sbes/AmorimNMAC17}
S.~da~Silva~Amorim, F.~S. D.~S. Neto, J.~D. McGregor, E.~S. de~Almeida, and
  C.~von Flach G.~Chavez, ``{How Has the Health of Software Ecosystems Been
  Evaluated?: {A} Systematic Review},'' in \emph{{SBES}}.\hskip 1em plus 0.5em
  minus 0.4em\relax {ACM}, 2017, pp. 14--23, doi:
  \href{https://doi.org/10.1145/3131151.3131174}{10.1145/3131151.3131174}.

\bibitem{ref:conf/ecsa/AmorimMAC16}
S.~da~Silva~Amorim, J.~D. McGregor, E.~S. de~Almeida, and C.~von Flach
  G.~Chavez, ``{Software Ecosystems Architectural Health: Challenges x
  Practices},'' in \emph{{ECSA} Workshops}.\hskip 1em plus 0.5em minus
  0.4em\relax {ACM}, 2016, p.~4, doi:
  \href{https://doi.org/10.1145/2993412.3011881}{10.1145/2993412.3011881}.

\bibitem{ref:conf/ecsa/SerebrenikM15}
A.~Serebrenik and T.~Mens, ``{Challenges in Software Ecosystems Research},'' in
  \emph{ECSA}, 2015, pp. 40:1--40:6, doi:
  \href{https://doi.org/10.1145/2797433.2797475}{10.1145/2797433.2797475}.

\bibitem{ref:journals/jss/Manikas16}
K.~Manikas, ``{Revisiting Software Ecosystems Research: A Longitudinal
  Literature Study},'' \emph{JSS}, vol. 117, pp. 84--103, 2016, doi:
  \href{https://doi.org/10.1016/J.JSS.2016.02.003}{10.1016/J.JSS.2016.02.003}.

\bibitem{ref:cran-policy}
{CRAN Team}, ``{CRAN Repository Policy},'' 2026,
  \href{https://web.archive.org/web/20260328040347/https://cran.r-project.org/web/packages/policies.html}{https://cran.r-project.org/web/packages/policies.html
  (archived, accessed 2026-03-28)}.

\bibitem{9772383}
B.~Kitchenham, L.~Madeyski, and D.~Budgen, ``{SEGRESS}: Software engineering
  guidelines for {REporting} secondary studies,'' \emph{TSE}, vol.~49, no.~3,
  pp. 1273--1298, 2023, doi:
  \href{https://doi.org/10.1109/TSE.2022.3174092}{10.1109/TSE.2022.3174092}.

\bibitem{keele2007guidelines}
B.~Kitchenham and S.~Charters, ``Guidelines for performing systematic
  literature reviews in software engineering,'' Keele University and Durham
  University, Tech. Rep. EBSE-2007-01, 2007.

\bibitem{ref:rep-package}
\BIBentryALTinterwordspacing
F.~Sihler, O.~Gerstl, T.~Sch{\"o}ller, J.~Schubert, B.~Hermann, and M.~Tichy,
  ``Research package,'' 2026, (Link will change after the ICSE 2027 AE).
  [Online]. Available:
  \url{https://osf.io/gkumc/overview?view_only=5072e237c8954fae950bb55140950a22}
\BIBentrySTDinterwordspacing

\bibitem{ref:conf/csmr/GermanAH13}
D.~M. Germ{\'{a}}n, B.~Adams, and A.~E. Hassan, ``{The Evolution of the {R}
  Software Ecosystem},'' in \emph{CSMR}, 2013, pp. 243--252, doi:
  \href{https://doi.org/10.1109/CSMR.2013.33}{10.1109/CSMR.2013.33}.

\bibitem{ref:conf/csmr/ClaesMG14}
M.~Claes, T.~Mens, and P.~Grosjean, ``{On the Maintainability of {CRAN}
  Packages},'' in \emph{CSMR-WCRE}, 2014, pp. 308--312, doi:
  \href{https://doi.org/10.1109/CSMR-WCRE.2014.6747183}{10.1109/CSMR-WCRE.2014.6747183}.

\bibitem{ref:conf/splc/PlakidasSSIZ16}
K.~Plakidas, S.~Stevanetic, D.~Schall, T.~B. Ionescu, and U.~Zdun, ``{How Do
  Software Ecosystems Evolve? A Quantitative Assessment of the {R}
  Ecosystem},'' in \emph{SPLC}, 2016, pp. 89--98, doi:
  \href{https://doi.org/10.1145/2934466.2934488}{10.1145/2934466.2934488}.

\bibitem{ref:journals/jss/PlakidasSZ17}
K.~Plakidas, D.~Schall, and U.~Zdun, ``{Evolution of the {R} Software
  Ecosystem: Metrics, Relationships, and Their Impact on Qualities},''
  \emph{JSS}, vol. 132, pp. 119--146, 2017, doi:
  \href{https://doi.org/10.1016/J.JSS.2017.06.095}{10.1016/J.JSS.2017.06.095}.

\bibitem{ref:journals/jss/CantallopsAB20}
M.~M. Cantallops, S.~S{\'{a}}nchez{-}Alonso, and
  E.~Garc{\'{\i}}a{-}Barriocanal, ``{A Complex Network Analysis of the
  Comprehensive {R} Archive Network ({CRAN}) Package Ecosystem},'' \emph{JSS},
  vol. 170, 2020, doi:
  \href{https://doi.org/10.1016/J.JSS.2020.110744}{10.1016/J.JSS.2020.110744}.

\bibitem{ref:journals/pone/HuangL26}
T.-Y. Huang and Z.~Lou, ``{An Empirical Exploration of the Diversified {R}
  Ecosystem},'' \emph{{PLOS} {ONE}}, vol.~21, 2026, doi:
  \href{https://doi.org/10.1371/journal.pone.0346017}{10.1371/journal.pone.0346017}.

\bibitem{ref:journals/rjour/Fox09}
J.~Fox, ``{Aspects of the Social Organization and Trajectory of the {R}
  Project},'' \emph{The {R} Journal}, vol.~1, no.~2, p.~5, 2009, doi:
  \href{https://doi.org/10.32614/RJ-2009-014}{10.32614/RJ-2009-014}.

\bibitem{ref:journals/software/LanovazA19}
M.~J. Lanovaz and B.~Adams, ``{Comparing the Communication Tone and Responses
  of Users and Developers in Two {R} Mailing Lists: Measuring Positive and
  Negative Emails},'' \emph{IEEE Software}, vol.~36, no.~5, pp. 46--50, 2019,
  doi: \href{https://doi.org/10.1109/MS.2019.2922949}{10.1109/MS.2019.2922949}.

\bibitem{ref:conf/esem/MalviyaThakurMZBB23}
A.~Malviya{-}Thakur, A.~Mockus, R.~Zaretzki, B.~C. Bichescu, and R.~V. Bradley,
  ``{How {R} Developers Explain Their Package Choice: {A} Survey},'' in
  \emph{ESEM}, 2023, pp. 1--12, doi:
  \href{https://doi.org/10.1109/ESEM56168.2023.10304869}{10.1109/ESEM56168.2023.10304869}.

\bibitem{DBLP:conf/icse/QiuZYWMFDV23}
H.~S. Qiu, Z.~H. Zhao, T.~K. Yu, J.~Wang, A.~Ma, H.~Fang, L.~Dabbish, and
  B.~Vasilescu, ``Gender representation among contributors to open-source
  infrastructure: An analysis of 20 package manager ecosystems,'' in
  \emph{ICSE-SEIS}, 2023, pp. 180--187, doi:
  \href{https://doi.org/10.1109/ICSE-SEIS58686.2023.00025}{10.1109/ICSE-SEIS58686.2023.00025}.

\bibitem{ref:conf/ecsa/DecanMCG15}
A.~Decan, T.~Mens, M.~Claes, and P.~Grosjean, ``{On the Development and
  Distribution of {R} Packages: An Empirical Analysis of the {R} Ecosystem},''
  in \emph{ECSA}, I.~Crnkovic, Ed., 2015, pp. 41:1--41:6, doi:
  \href{https://doi.org/10.1145/2797433.2797476}{10.1145/2797433.2797476}.

\bibitem{ref:conf/wcre/DecanMCG16}
------, ``{When {GitHub} Meets {CRAN:} An Analysis of Inter-Repository Package
  Dependency Problems},'' in \emph{SANER}, 2016, pp. 493--504, doi:
  \href{https://doi.org/10.1109/SANER.2016.12}{10.1109/SANER.2016.12}.

\bibitem{ref:conf/ecsa/DecanMC16}
A.~Decan, T.~Mens, and M.~Claes, ``{On the Topology of Package Dependency
  Networks: A Comparison of Three Programming Language Ecosystems},'' in
  \emph{ECSA}, 2016, p.~21, doi:
  \href{https://doi.org/10.1145/2993412.3003382}{10.1145/2993412.3003382}.

\bibitem{ref:conf/wcre/DecanMC17}
------, ``{An Empirical Comparison of Dependency Issues in {OSS} Packaging
  Ecosystems},'' in \emph{SANER}, 2017, pp. 2--12, doi:
  \href{https://doi.org/10.1109/SANER.2017.7884604}{10.1109/SANER.2017.7884604}.

\bibitem{ref:journals/ese/DecanMG19}
A.~Decan, T.~Mens, and P.~Grosjean, ``{An Empirical Comparison of Dependency
  Network Evolution in Seven Software Packaging Ecosystems},'' \emph{EMSE},
  vol.~24, pp. 381--416, 2018, doi:
  \href{https://doi.org/10.1007/S10664-017-9589-Y}{10.1007/S10664-017-9589-Y}.

\bibitem{ref:conf/sigsoft/BogartKHT16}
C.~Bogart, C.~K{\"{a}}stner, J.~D. Herbsleb, and F.~Thung, ``{How to Break an
  {API}: Cost Negotiation and Community Values in Three Software Ecosystems},''
  in \emph{FSE}, 2016, pp. 109--120, doi:
  \href{https://doi.org/10.1145/2950290.2950325}{10.1145/2950290.2950325}.

\bibitem{ref:conf/msr/SihlerPSTDD24}
F.~Sihler, L.~Pietzschmann, R.~Straub, M.~Tichy, A.~Diera, and A.~H. Dahou,
  ``{On the Anatomy of Real-World {R} Code for Static Analysis},'' in
  \emph{MSR}, 2024, pp. 619--630, doi:
  \href{https://doi.org/10.1145/3643991.3644911}{10.1145/3643991.3644911}.

\bibitem{ref:conf/ecoop/MorandatHOV12}
F.~Morandat, B.~Hill, L.~Osvald, and J.~Vitek, ``{Evaluating the Design of the
  {R} Language - Objects and Functions for Data Analysis},'' in \emph{ECOOP},
  J.~Noble, Ed., 2012, pp. 104--131, doi:
  \href{https://doi.org/10.1007/978-3-642-31057-7_6}{10.1007/978-3-642-31057-7\_6}.

\bibitem{ref:journals/pacmpl/GoelDKKV21}
A.~Goel, P.~Donat{-}Bouillud, F.~Krikava, C.~M. Kirsch, and J.~Vitek, ``{What
  We Eval in the Shadows: A Large-Scale Study of Eval in {R} Programs},''
  \emph{OOPSLA}, pp. 1--23, 2021, doi:
  \href{https://doi.org/10.1145/3485502}{10.1145/3485502}.

\bibitem{ref:conf/iwsc/ClaesMTG15}
M.~Claes, T.~Mens, N.~Tabout, and P.~Grosjean, ``{An Empirical Study of
  Identical Function Clones in {CRAN}},'' in \emph{IWSC}, 2015, pp. 19--25,
  doi:
  \href{https://doi.org/10.1109/IWSC.2015.7069885}{10.1109/IWSC.2015.7069885}.

\bibitem{ref:journals/rjour/YenCC22}
C.~Yen, M.~H. Chang, and C.~Chan, ``{A Computational Analysis of the Dynamics
  of {R} Style Based on 108 Million Lines of Code from All {CRAN} Packages in
  the Past 21 Years},'' \emph{The {R} Journal}, vol.~14, pp. 6--21, 2022, doi:
  \href{https://doi.org/10.32614/RJ-2022-006}{10.32614/RJ-2022-006}.

\bibitem{ref:journals/corr/abs-2103-12793}
A.~Trisovic, M.~K. Lau, T.~F.~J. Pasquier, and M.~Crosas, ``{A Large-Scale
  Study on Research Code Quality and Execution},'' \emph{Scientific Data},
  vol.~9, p.~60, 2022, doi:
  \href{https://doi.org/10.1038/s41597-022-01143-6}{10.1038/s41597-022-01143-6}.

\bibitem{ref:journals/jss/ManikasH13}
K.~Manikas and K.~M. Hansen, ``{Software Ecosystems - A Systematic Literature
  Review},'' \emph{JSS}, vol.~86, pp. 1294--1306, 2013, doi:
  \href{https://doi.org/10.1016/J.JSS.2012.12.026}{10.1016/J.JSS.2012.12.026}.

\bibitem{ref:conf/msr/KikasGDP17}
R.~Kikas, G.~Gousios, M.~Dumas, and D.~Pfahl, ``{Structure and Evolution of
  Package Dependency Networks},'' in \emph{MSR}, 2017, pp. 102--112, doi:
  \href{https://doi.org/10.1109/MSR.2017.55}{10.1109/MSR.2017.55}.

\bibitem{ref:conf/msr/WitternSR16}
E.~Wittern, P.~Suter, and S.~Rajagopalan, ``{A Look at the Dynamics of the
  {JavaScript} Package Ecosystem},'' in \emph{MSR}, 2016, pp. 351--361, doi:
  \href{https://doi.org/10.1145/2901739.2901743}{10.1145/2901739.2901743}.

\bibitem{ref:conf/msr/0001PSTB19}
J.~Dietrich, D.~J. Pearce, J.~Stringer, A.~Tahir, and K.~Blincoe, ``{Dependency
  Versioning in the Wild},'' in \emph{MSR}, 2019, pp. 349--359, doi:
  \href{https://doi.org/10.1109/MSR.2019.00061}{10.1109/MSR.2019.00061}.

\bibitem{ref:journals/tse/DecanM21}
A.~Decan and T.~Mens, ``{What Do Package Dependencies Tell Us About Semantic
  Versioning?}'' \emph{TSE}, vol.~47, pp. 1226--1240, 2021, doi:
  \href{https://doi.org/10.1109/TSE.2019.2918315}{10.1109/TSE.2019.2918315}.

\bibitem{ref:conf/msr/PinckneyCGB23}
D.~Pinckney, F.~Cassano, A.~Guha, and J.~Bell, ``{A Large Scale Analysis of
  Semantic Versioning in {NPM}},'' in \emph{MSR}, 2023, pp. 485--497, doi:
  \href{https://doi.org/10.1109/MSR59073.2023.00073}{10.1109/MSR59073.2023.00073}.

\bibitem{ref:conf/kbse/LiWFZ23}
W.~Li, F.~Wu, C.~Fu, and F.~Zhou, ``{A Large-Scale Empirical Study on Semantic
  Versioning in {Golang} Ecosystem},'' in \emph{ASE}, 2023, pp. 1604--1614,
  doi:
  \href{https://doi.org/10.1109/ASE56229.2023.00140}{10.1109/ASE56229.2023.00140}.

\bibitem{ref:journals/ese/OchoaDFV22}
L.~Ochoa, T.~Degueule, J.~Falleri, and J.~J. Vinju, ``{Breaking Bad? Semantic
  Versioning and Impact of Breaking Changes in {Maven Central}},'' \emph{EMSE},
  vol.~27, 2022, doi:
  \href{https://doi.org/10.1007/S10664-021-10052-Y}{10.1007/S10664-021-10052-Y}.

\bibitem{ref:journals/jss/RaemaekersDV17}
S.~Raemaekers, A.~van Deursen, and J.~Visser, ``{Semantic Versioning and Impact
  of Breaking Changes in the {Maven} Repository},'' \emph{JSS}, vol. 129, pp.
  140--158, 2017, doi:
  \href{https://doi.org/10.1016/J.JSS.2016.04.008}{10.1016/J.JSS.2016.04.008}.

\bibitem{ref:journals/ese/JayasuriyaOHTDB25}
D.~Jayasuriya, S.~Ou, S.~Hegde, V.~Terragni, J.~Dietrich, and K.~Blincoe, ``{An
  Extended Study of Syntactic Breaking Changes in the Wild},'' \emph{EMSE},
  vol.~30, 2025, doi:
  \href{https://doi.org/10.1007/S10664-024-10563-4}{10.1007/S10664-024-10563-4}.

\bibitem{ref:journals/jss/KeshaniVP23}
M.~Keshani, S.~Vos, and S.~Proksch, ``{On the Relation of Method Popularity to
  Breaking Changes in the {Maven} Ecosystem},'' \emph{JSS}, vol. 203, 2023,
  doi:
  \href{https://doi.org/10.1016/J.JSS.2023.111738}{10.1016/J.JSS.2023.111738}.

\bibitem{ref:conf/icse/0001RNN14}
R.~Dyer, H.~Rajan, H.~A. Nguyen, and T.~N. Nguyen, ``{Mining Billions of {AST}
  Nodes to Study Actual and Potential Usage of {Java} Language Features},'' in
  \emph{ICSE}, 2014, pp. 779--790, doi:
  \href{https://doi.org/10.1145/2568225.2568295}{10.1145/2568225.2568295}.

\bibitem{ref:conf/iwpc/MarcilioBMCL019}
D.~Marcilio, R.~Bonif{\'{a}}cio, E.~Monteiro, E.~D. Canedo, W.~P. Luz, and
  G.~Pinto, ``{Are Static Analysis Violations Really Fixed? A Closer Look at
  Realistic Usage of {SonarQube}},'' in \emph{ICPC}, 2019, pp. 209--219, doi:
  \href{https://doi.org/10.1109/ICPC.2019.00040}{10.1109/ICPC.2019.00040}.

\bibitem{ref:conf/icse/HejderupDG18}
J.~Hejderup, A.~van Deursen, and G.~Gousios, ``{Software Ecosystem Call Graph
  for Dependency Management},'' in \emph{ICSE-NIER}, 2018, pp. 101--104, doi:
  \href{https://doi.org/10.1145/3183399.3183417}{10.1145/3183399.3183417}.

\bibitem{ref:conf/icse/ZhongHWYYH25}
Z.~Zhong, S.~He, H.~Wang, B.~Yu, H.~Yang, and P.~He, ``{An Empirical Study on
  Package-Level Deprecation in {Python} Ecosystem},'' in \emph{ICSE}, 2025, pp.
  66--77, doi:
  \href{https://doi.org/10.1109/ICSE55347.2025.00046}{10.1109/ICSE55347.2025.00046}.

\bibitem{ref:journals/ese/AlfadelCS23}
M.~Alfadel, D.~E. Costa, and E.~Shihab, ``{Empirical Analysis of Security
  Vulnerabilities in {Python} Packages},'' \emph{EMSE}, vol.~28, 2023, doi:
  \href{https://doi.org/10.1007/S10664-022-10278-4}{10.1007/S10664-022-10278-4}.

\bibitem{ref:conf/kbse/GuoXLHFL23}
W.~Guo, Z.~Xu, C.~Liu, C.~Huang, Y.~Fang, and Y.~Liu, ``{An Empirical Study of
  Malicious Code In {PyPI} Ecosystem},'' in \emph{ASE}, 2023, pp. 166--177,
  doi:
  \href{https://doi.org/10.1109/ASE56229.2023.00135}{10.1109/ASE56229.2023.00135}.

\bibitem{ref:conf/pst/RuohonenHR21}
J.~Ruohonen, K.~Hjerppe, and K.~Rindell, ``{A Large-Scale Security-Oriented
  Static Analysis of {Python} Packages in {PyPI}},'' in \emph{PST}, 2021, pp.
  1--10, doi:
  \href{https://doi.org/10.1109/PST52912.2021.9647791}{10.1109/PST52912.2021.9647791}.

\bibitem{ref:journals/ajs/Hornik12}
K.~Hornik, ``{Are There Too Many {R} Packages?}'' \emph{Austrian Journal of
  Statistics}, vol.~41, no.~1, pp. 59--66, 2012, doi:
  \href{https://doi.org/10.17713/ajs.v41i1.188}{10.17713/ajs.v41i1.188}.

\bibitem{ref:journals/rjour/Ooms13}
J.~Ooms, ``{Possible Directions for Improving Dependency Versioning in {R}},''
  \emph{The {R} Journal}, vol.~5, 2013, doi:
  \href{https://doi.org/10.32614/RJ-2013-019}{10.32614/RJ-2013-019}.

\bibitem{ref:Vidoni021}
M.~Vidoni, ``{Software Engineering and {R} Programming: A Call for Research},''
  \emph{The {R} Journal}, pp. 6--14, 2021, doi:
  \href{https://doi.org/10.32614/RJ-2021-108}{10.32614/RJ-2021-108}.

\bibitem{ref:Vidoni022}
------, ``A systematic process for {{Mining Software Repositories}}:
  {{Results}} from a systematic literature review,'' \emph{Inf. Softw.
  Technol.}, vol. 144, p. 106791, 2022, doi:
  \href{https://doi.org/10.1016/j.infsof.2021.106791}{10.1016/j.infsof.2021.106791}.

\bibitem{ref:10.1145/3763087}
F.~Sihler and M.~Tichy, ``{Statically Analyzing the Dataflow of {R}
  Programs},'' \emph{OOPSLA}, 2025, doi:
  \href{https://doi.org/10.1145/3763087}{10.1145/3763087}.

\bibitem{ref:jarl25}
\BIBentryALTinterwordspacing
{\'{E}}.~Bacher, ``{jarl: Just Another {R} Linter},'' 2025. [Online].
  Available: \url{https://jarl.etiennebacher.com/}
\BIBentrySTDinterwordspacing

\bibitem{ref:journals/tse/KitchenhamPPJHER02}
B.~A. Kitchenham, S.~L. Pfleeger, L.~Pickard, P.~W. Jones, D.~C. Hoaglin, K.~E.
  Emam, and J.~Rosenberg, ``Preliminary guidelines for empirical research in
  software engineering,'' \emph{{IEEE} Trans. Software Eng.}, vol.~28, no.~8,
  pp. 721--734, 2002, doi:
  \href{https://doi.org/10.1109/TSE.2002.1027796}{10.1109/TSE.2002.1027796}.

\bibitem{ref:cran-stages}
E.~Ruiz, ``{CRAN Analysis},'' 2018,
  \href{https://web.archive.org/web/20260427094206/https://github.com/edgararuiz-zz/cran-stages}{https://github.com/edgararuiz-zz/cran-stages
  (archived, accessed 2026-04-27)}.

\bibitem{ref:journals/cstat/TheusslLH11}
S.~Theu{\ss}l, U.~Ligges, and K.~Hornik, ``{Prospects and Challenges in {R}
  Package Development},'' \emph{Computational Statistics}, vol.~26, no.~3, pp.
  395--404, 2011, doi:
  \href{https://doi.org/10.1007/s00180-010-0205-5}{10.1007/s00180-010-0205-5}.

\bibitem{DBLP:conf/icse/RahmanD13}
F.~Rahman and P.~T. Devanbu, ``How, and why, process metrics are better,'' in
  \emph{ICSE}, 2013, pp. 432--441, doi:
  \href{https://doi.org/10.1109/ICSE.2013.6606589}{10.1109/ICSE.2013.6606589}.

\bibitem{DBLP:conf/msr/DAmbrosLR10}
M.~D'Ambros, M.~Lanza, and R.~Robbes, ``An extensive comparison of bug
  prediction approaches,'' in \emph{MSR}, 2010, pp. 31--41, doi:
  \href{https://doi.org/10.1109/MSR.2010.5463279}{10.1109/MSR.2010.5463279}.

\bibitem{ref:rexts}
\BIBentryALTinterwordspacing
{R Core Team}, \emph{{Writing {R} Extensions}}, 2025. [Online]. Available:
  \url{https://cran.r-project.org/doc/manuals/r-release/R-exts.html}
\BIBentrySTDinterwordspacing

\bibitem{ref:conf/icse/Vidoni21}
M.~Vidoni, ``{Evaluating Unit Testing Practices in {R} Packages},'' in
  \emph{ICSE}, 2021, pp. 1523--1534, doi:
  \href{https://doi.org/10.1109/ICSE43902.2021.00136}{10.1109/ICSE43902.2021.00136}.

\bibitem{ref:magrittr22}
\BIBentryALTinterwordspacing
S.~M. Bache, H.~Wickham, and L.~Henry, \emph{{{magrittr}: A Forward-Pipe
  Operator for {R}}}, 2022. [Online]. Available:
  \url{https://cran.r-project.org/package=magrittr}
\BIBentrySTDinterwordspacing

\bibitem{ref:Wickham2019AdvancedR}
\BIBentryALTinterwordspacing
H.~Wickham, \emph{Advanced {R}}, 2nd~ed.\hskip 1em plus 0.5em minus 0.4em\relax
  Chapman and Hall/CRC, 2019, doi:
  \href{https://doi.org/10.1201/9781351201315}{10.1201/9781351201315}.
  [Online]. Available: \url{https://adv-r.hadley.nz/}
\BIBentrySTDinterwordspacing

\bibitem{ref:journals/pacmse/FanZSL25}
M.~Fan, Y.~Zhang, K.~Stol, and H.~Liu, ``{Core Developer Turnover in the {Rust}
  Package Ecosystem: Prevalence, Impact, and Awareness},'' \emph{PACMSE},
  vol.~2, pp. 2759--2781, 2025, doi:
  \href{https://doi.org/10.1145/3729392}{10.1145/3729392}.

\bibitem{ref:conf/iwpc/AvelinoPHV16}
G.~Avelino, L.~Passos, A.~Hora, and M.~T. Valente, ``{A Novel Approach for
  Estimating Truck Factors},'' in \emph{ICPC}, 2016, pp. 1--10, doi:
  \href{https://doi.org/10.1109/ICPC.2016.7503718}{10.1109/ICPC.2016.7503718}.

\bibitem{ref:r-contributors}
{R Foundation}, ``{R Contributors},'' 2026,
  \href{https://www.r-project.org/contributors.html}{https://www.r-project.org/contributors.html
  (accessed 2026-06-18)}.

\bibitem{ref:cran-team}
{CRAN Team}, ``{The CRAN Team},'' 2026,
  \href{https://web.archive.org/web/20260311131322/https://cran.r-project.org/CRAN_team.htm}{https://cran.r-project.org/CRAN\_team.htm
  (archived, accessed 2026-06-18)}.

\bibitem{ref:conf/sigsoft/ZhangSLZ22}
Y.~Zhang, K.~Stol, H.~Liu, and M.~Zhou, ``{Corporate Dominance in Open Source
  Ecosystems: A Case Study of {OpenStack}},'' in \emph{{ESEC/FSE}}.\hskip 1em
  plus 0.5em minus 0.4em\relax {ACM}, 2022, pp. 1048--1060, doi:
  \href{https://doi.org/10.1145/3540250.3549117}{10.1145/3540250.3549117}.

\bibitem{ref:conf/sew/VoulgaropoulouSA12}
S.~Voulgaropoulou, G.~Spanos, and L.~Angelis, ``{Analyzing Measurements of the
  {R} Statistical Open Source Software},'' in \emph{Annual IEEE Software
  Engineering Workshop (SEW)}, 2012, pp. 1--10, doi:
  \href{https://doi.org/10.1109/SEW.2012.7}{10.1109/SEW.2012.7}.

\bibitem{ref:journals/bioscience/DallasB25}
T.~A. Dallas and M.~K. Borregaard, ``{Dependencies, Archivals, and Package
  Development in the {R} Ecosystem},'' \emph{BioScience}, vol.~75, no.~12, pp.
  1096--1100, 2025, doi:
  \href{https://doi.org/10.1093/biosci/biaf148}{10.1093/biosci/biaf148}.

\bibitem{ref:journals/tosem/KongLBL25}
D.~Kong, J.~Liu, L.~Bao, and D.~Lo, ``{Toward Better Comprehension of Breaking
  Changes in the {NPM} Ecosystem},'' \emph{TOSEM}, 2025, doi:
  \href{https://doi.org/10.1145/3702991}{10.1145/3702991}.

\bibitem{ref:journals/ese/Soto-ValeroHMB21}
C.~Soto{-}Valero, N.~Harrand, M.~Monperrus, and B.~Baudry, ``{A Comprehensive
  Study of Bloated Dependencies in the {Maven} Ecosystem},'' \emph{EMSE},
  vol.~26, no.~3, 2021, doi:
  \href{https://doi.org/10.1007/s10664-020-09914-8}{10.1007/s10664-020-09914-8}.

\bibitem{ref:conf/iwpc/KumarIV22}
P.~Kumar, D.~Ie, and M.~Vidoni, ``{On the Developers' Attitude Towards {CRAN}
  Checks},'' in \emph{ICPC}, 2022, pp. 570--574, doi:
  \href{https://doi.org/10.1145/3524610.3528389}{10.1145/3524610.3528389}.

\end{thebibliography}

\end{document}